\documentclass[onecolumn,authoryear]{els-mrw} 

\usepackage{amsmath,amssymb,amsfonts,amsthm,makeidx,graphicx}
\usepackage{txfonts}
\usepackage{helvet}
\usepackage[dvipsnames,table]{xcolor}
\usepackage{pifont}
\usepackage{xspace}
\usepackage{braket}

\usepackage[normalem]{ulem}

\usepackage{hyperref}
\hypersetup{
    colorlinks = true,
    citecolor  = blue,
    linkcolor  = blue,
    urlcolor  = blue
}

\newcommand{\zbb}{$0\nu\beta\beta$\xspace}

\newcommand{\nme}{$M^{0\nu}$\xspace}

\newcommand{\MeV}{\,\text{MeV}}

\newcommand{\boldsigma}{\mbox{\boldmath $\sigma$}}

\renewcommand{\vec}[1]{\boldsymbol{#1}}

\usepackage[most]{tcolorbox}
\newtcolorbox{keypoint}{
  colback=gray!15,   
  colframe=gray!60,  
  boxrule=0pt,       
  left=6pt,
  right=6pt,
  top=6pt,
  bottom=6pt
}

\usepackage{slashed}

\newcommand{\cmark}{{\color{darkgreen}\ding{51}}}%
\newcommand{\xmark}{{\color{darkred}\ding{55}}}%

\definecolor{darkgreen}{rgb}{0,0.5,0}
\definecolor{darkblue}{rgb}{0,0,0.5}
\definecolor{darkred}{rgb}{0.5,0,0}
\definecolor{beige}{rgb}{0.7,0.4,0.3}

\begin{document}

\chapter{Neutrinoless Double Beta Decay: an Effective Field Theory Perspective}\label{chap1}

\author[1,2]{Luigi Coraggio}%
\author[3,4]{Jordy de Vries}%

\author[5,6]{Heiko Hergert}%

\author[7]{Emanuele Mereghetti}%

\author[8,9]{Saori Pastore}%

\address[1]{\orgname{Universit\`a degli Studi della Campania}, \orgdiv{Dipartimento di Matematica e Fisica}, \orgaddress{viale Abramo Lincoln 5, Caserta, Italy
}}

\address[2]{
\orgname{Istituto Nazionale di Fisica Nucleare}, 
\orgdiv{
Sezione di Napoli},
\orgaddress{
Complesso Universitario di Monte S. Angelo,
Via Cintia - 80126 Napoli, Italy
}
}

\address[3]{\orgname{University of Amsterdam}, \orgdiv{Institute for Theoretical Physics}, \orgaddress{ Science Park 904, 1098 XH Amsterdam, The Netherlands}}
\address[4]{\orgname{Nikhef}, \orgdiv{Theory department}, \orgaddress{Science Park 105, 1098 XG, Amsterdam, The Netherlands}}

\address[5]{\orgname{Facility for Rare Isotope Beams, Michigan State University}, \orgaddress{East Lansing, Michigan 48824, USA}}
\address[6]{\orgname{Department of Physics \& Astronomy, Michigan State University}, \orgaddress{East Lansing, Michigan 48824, USA}}

\address[7]{\orgname{Theoretical Division}, \orgdiv{Los Alamos National Laboratory}, \orgaddress{Los Alamos, NM 87545, USA}}

\address[8]{\orgname{Washington University in St. Louis}, \orgdiv{Department of Physics}, \orgaddress{Saint Louis, MO 63130, USA}}

\address[9]{
\orgname{Washington University in St. Louis},
\orgdiv{McDonnell Center for the Space Sciences},
\orgaddress{Saint Louis, MO 63130, USA}
}


\maketitle

\begin{abstract}[Abstract]
Neutrinoless double beta ($0\nu\beta\beta$) decay is one of the most sensitive probes of lepton number violation (LNV), and the only probe that could test the Majorana nature of the light neutrinos in the foreseeable future. Its observation would shed light on the origin of neutrino masses, on the baryon asymmetry of the Universe, and on physics beyond the Standard Model (BSM). With next-generation experiments aiming at half-life sensitivities of $10^{28}$ yr, the interpretation of $0\nu\beta\beta$ searches requires a framework that accommodates generic LNV mechanisms and yields decay rates with controlled hadronic and nuclear uncertainties. In this chapter we show how a tower of effective field theories (EFTs) provides such a framework. We organize BSM sources of LNV in the Standard Model EFT and match them onto chiral EFT to construct the hadronic LNV interactions and the $0\nu\beta\beta$ transition operators. We discuss
how non-perturbative descriptions of QCD, such as lattice QCD, are needed to determine the short-distance coupling constants in the transition operators, and review the status of such determinations. We then discuss the progress of \emph{ab initio} nuclear many-body methods towards nuclear matrix elements with quantified uncertainties. Finally, we describe how this end-to-end description connects $0\nu\beta\beta$ experiments to other probes of neutrino and BSM physics, and how combining isotopes and observables can help disentangle the underlying LNV mechanism.

\end{abstract}
\vspace{3cm}

\
\begin{glossary}[Acronyms]
\begin{tabular}{@{}lp{34pc}@{}}
$0\nu\beta\beta$ & 
neutrinoless double beta \\
$2\nu\beta\beta$ & 
two-neutrino double beta \\
BSM & beyond the Standard Model\\
CC & coupled cluster\\
$\chi$PT & chiral perturbation theory \\
$\chi$EFT & chiral effective field theory \\
CL & confidence level\\
CMB & Cosmic Microwave Background \\
CP & charge conjugation and parity\\
DESI & Dark Energy Spectroscopic Instrument \\
DFT & Density Functional Theory \\
EDF & Energy Density Functional \\
EFT & Effective Field Theory\\
GCM & Generator Coordinate Method\\
GFMC & Green's function Monte Carlo \\
HO & harmonic oscillator \\
IMSRG & in-medium similarity renormalization group \\
IR & infrared \\
ISM & Interacting Shell Model \\
L & lepton number\\
LEC & low-energy constant\\
LEFT & low-energy effective field theory \\
LHC & Large Hadron Collider \\
LNC & lepton number conserving \\
LNV & lepton number violation\\
LO & leading order \\
LQCD & lattice QCD\\
mLRSM & minimal Left-Right Symmetric Model \\
$\overline{\text{MS}}$ & modified minimal subtraction \\
NCSM & No-Core Shell Model \\
NDA & naive dimensional analysis \\
NLO & next-to-leading order\\
NMEs & nuclear matrix elements\\
N$^2$LO & next-to-next-to-leading order\\
$\nu$SMEFT & sterile neutrino extended Standard Model Effective Field Theory \\
OPE & one pion exchange \\
PMNS & Pontecorvo-Maki-Nakagawa-Sakata\\
RG & renormalization group\\
QCD & Quantum Chromodynamics \\
QMC & Quantum Monte Carlo \\
QRPA & Quasiparticle Random Phase Approximation \\
SM & Standard Model\\
SMEFT & Standard Model Effective Field Theory \\
SRC & short range correlations \\
SRG & similarity renormalization group \\
UV & ultraviolet\\
VEV & vacuum expectation value \\
VMC & variational Monte Carlo \\
VS & valence space \\
WPC & Weinberg's power counting 
\end{tabular}
\end{glossary}

\begin{keypoint}
\begin{itemize}
\item  Neutrinoless double beta decay is one of the most sensitive probes of lepton number violation, and its observation would shed light on the nature and origin of neutrino masses, on the baryon asymmetry in the Universe and on physics beyond the Standard Model.

\item The interpretation of the present and future generation of neutrinoless double beta decay experiments requires a general theoretical framework which accommodates different lepton-number-violating mechanisms and allows for the robust calculation of neutrinoless double beta decay rates.

\item Effective Field Theories provide a powerful tool to organize lepton number violating mechanisms arising from physics beyond the Standard Model, to catalogue the  lepton-number-violating interactions between electrons, nucleons and pions, and to derive the transition operators that mediate neutrinoless double beta decay.

\item The transition operators depend on pion, pion-nucleon and nucleon-nucleon lepton-number-violating couplings, that parameterize the transition from quark and gluon to hadronic degrees of freedom. Nonperturbative descriptions of QCD, such as lattice QCD, are needed to determine these couplings. In the absence of such calculations, large-$N_c$ arguments and a generalized Cottingham approach have recently provided first determinations, but for several mechanisms they remain an important source of theoretical uncertainty.

\item Nuclear many-body methods are then needed to calculate the matrix elements of double beta transition operators for the isotopes relevant to the experimental program. 
These calculations have used a variety of methods with different degrees of freedom and energy resolution.
Ab initio methods, based on nuclear interactions and transition operators derived from chiral effective field theory, have recently become applicable to $0\nu\beta\beta$ isotopes and promise to deliver matrix elements with quantified uncertainties.

\item An end-to-end description with reliable uncertainties requires further work on the matching between quark and nucleon degrees of freedom, on higher-order corrections to the transition operators, and on the consistent renormalization of interactions and operators in nuclear many-body calculations.

\item This description is crucial to extract fundamental parameters, such as the effective Majorana neutrino mass, from neutrinoless double beta decay experiments, to disentangle different lepton-number-violating mechanisms by combining isotopes and observables, and to compare with other probes of neutrino physics, high-energy physics, and cosmology.

\end{itemize}
\end{keypoint}

\newpage

\section{Introduction}\label{chap1:sec1}

Neutrinoless double beta ($0\nu\beta\beta$) decay is one of the most sensitive probes of physics beyond the Standard Model (SM). Its observation would immediately establish the violation of total lepton number ($L$)  and demonstrate that neutrinos are Majorana fermions (\cite{Furry:1939qr,Schechter:1981bd}). A measured decay rate, together with information on the nuclear matrix elements, would provide unique constraints on the absolute neutrino mass scale and on the mechanism that generates neutrino masses, while the observation of lepton-number-violation (LNV) might shed light on the problem of the origin of a net baryon number in the early Universe  (\cite{Agostini:2022zub}).
In this sense, $0\nu\beta\beta$ decay plays a central role in the broader effort to understand what lies beyond our current understanding of fundamental particles and their interactions.

While it
provides a robust description of most particle and nuclear processes observed up to now, 
there is substantial evidence that the SM of particle physics~(\cite{Glashow:1961tr,Weinberg:1967tq,Salam:1968rm}) is only a low-energy effective field theory (EFT) of a more comprehensive theory.
Cosmological and astrophysical observations indicate the existence of non-baryonic `dark' matter. 
Furthermore, the visible Universe is predominantly composed of matter rather than antimatter, an asymmetry that the SM cannot account for by
several orders of magnitude~(\cite{Gavela:1993ts,Gavela:1994ds,Gavela:1994dt,Huet:1994jb}).
Closer to home, the observation of neutrino oscillations~(\cite{SNO:2001kpb,KamLAND:2002uet}) 
provided the first direct `laboratory' evidence of physics beyond the SM (BSM).
Assuming the existence of three light neutrino states, the neutrino sector is described by three masses and a 3$\times$3 unitary mixing matrix, the Pontecorvo-Maki-Nakagawa-Sakata (PMNS) matrix. The matrix elements $U_{\alpha i}$, where $\alpha = e,\, \mu,\, \tau$ and $i=1,\,2,\,3$ denote flavor and mass states, are parameterized in terms of three mixing angles, a CP-violating Dirac phase and two Majorana phases. Oscillation experiments have determined the mixing angles and the  mass splittings with few-percent uncertainties~(\cite{ParticleDataGroup:2024cfk}). The present and next generation of oscillation experiments aim to probe the Dirac phase, to determine the neutrino mass ordering and, by overconstraining the PMNS matrix, to test the three-neutrino paradigm. However, oscillation experiments cannot determine the absolute neutrino mass scale or the Majorana phases. 

The measurement of the electron spectrum around the kinematic endpoint of the tritium $\beta$ decay 
constrains the electron neutrino mass $m_{\beta}$ -- related to the neutrino masses $m_{i}$ via $m^2_{\beta} =\sum m^2_i  |U_{ei}|^2 $ -- to be $m_{\beta} < 0.45$ eV (90\% CL) (\cite{KATRIN:2021uub,KATRIN:2024cdt}), a million times smaller than the electron mass.
Additionally, cosmological observations, combining the Cosmic Microwave Background (CMB) with Baryon Acoustic Oscillations measured by the Dark Energy Spectroscopic Instrument (DESI), constrain the sum of neutrino masses to $\Sigma = \sum m_i < 0.072$~eV (95\% CL)~(\cite{DESI:2024mwx}).
Oscillation data set a lower bound on $\Sigma$, obtained for a vanishing lightest neutrino mass:
$\Sigma \gtrsim 0.06$~eV in the normal ordering and
$\Sigma \gtrsim 0.10$~eV in the inverted ordering.
Taken at face value, the cosmological bound therefore disfavors the inverted ordering and leaves little room even for the normal ordering.
This conclusion, however, relies on the validity of the standard $\Lambda$CDM cosmological model. The bound is relaxed, for instance, when dark energy is allowed to evolve in time, a scenario mildly favored by the same DESI data~(\cite{DESI:2025zgx}).
Moreover, when the analysis is extended to an effective $\Sigma < 0$, the posterior peaks at $\Sigma \simeq -0.16 \pm 0.09$~eV~(\cite{Craig:2024tky}). The tight upper limit thus partly reflects this preference rather than the experimental sensitivity alone~(\cite{Green:2024xbb}). Whether this tension with oscillation data points to unaccounted systematic effects, to physics beyond $\Lambda$CDM, or to non-standard neutrino properties is currently an open question~(\cite{Craig:2024tky,Green:2024xbb}).

The SM in its original form predicts neutrinos to be exactly massless. Muon and $\beta$ decay experiments revealed that only left-handed neutrinos participate in the weak interactions (\cite{Goldhaber:1958nb}).
Majorana taught us how to give mass to two-component neutral fermions  (\cite{Majorana:1937vz}), 
but a Majorana mass term for the left-handed neutrino field, in its simplest form,
would clash with the gauge symmetries of the SM. Weinberg realized that a gauge-invariant Majorana mass term can be written as a dimension-five operator (\cite{Weinberg:1979sa}).
For dimensional reasons, this operator needs to be
suppressed by one power of an energy scale $\Lambda$, which denotes the mass scale of degrees of freedom not explicitly included in the SM. The smallness of neutrino masses could thus naturally emerge 
if the new physics responsible for the Weinberg operator is much larger than the electroweak scale, 
and a measurement of the neutrino Majorana mass would be equivalent to a measurement of the scale of BSM physics.
This, however, is not the only possibility. One could extend the SM with  right-handed neutrino fields $\nu_R$, and 
generate neutrino masses via the Higgs mechanism, as with all other elementary SM fermions. 
Being $\nu_R$ neutral under all SM groups, in this case  nothing forbids to introduce, together with the Dirac mass, a right-handed Majorana mass term, whose size is not connected to the electroweak scale. 
For small values below the electroweak scale, the
 $\nu_R$ Majorana mass would lead to the appearance of additional light Majorana neutrinos and to the non-unitarity of the PMNS matrix. 
Measuring the absolute neutrino mass scale, understanding the mechanism of neutrino mass generation and the nature of neutrino masses, and searching for additional neutrino states are thus directly connected to the existence and shape of BSM physics.

Neutrinoless double beta decay plays a fundamental role in addressing these  questions.
An important implication of a neutrino Majorana mass term is that $L$ is not a good quantum number, and reactions in which $L$ is not conserved are possible. $0\nu\beta\beta$ is the most sensitive of these reactions.
Double beta decays are rare nuclear processes in which two neutrons inside a nucleus turn into two protons with the emission of two electrons. Such decays  are measurable  in a handful of nuclei for which single $\beta$ transitions are energetically forbidden.  
In the two-neutrino mode ($2\nu\beta\beta$), the two electrons are accompanied by the emission of two antineutrinos, and lepton number is conserved. 
While extremely rare, $2\nu\beta\beta$ is allowed in the SM, and it has been observed 
(\cite{Elliott:1987kp,GERDA:2020xhi, Majorana:2022udl,Augier:2022znx,CUORE:2021mvw,EXO-200:2019rkq,KamLAND-Zen:2024eml}).
If $L$ is not conserved, the zero-neutrino mode, in which the final state contains no neutrinos and a net number of leptons is created, becomes possible. 
A vigorous experimental program is in place to look for $0\nu\beta\beta$ in a variety of isotopes. The present generation of experiments has already obtained impressive limits, between $10^{24}$ yr and $10^{26}$ yr for different isotopes (\cite{GERDA:2020xhi, Majorana:2022udl,LEGEND:2025jwu,Augier:2022znx,CUORE:2021mvw,EXO-200:2019rkq,KamLAND-Zen:2024eml}).
These half-lives are four/five orders of magnitude longer than the $2\nu\beta\beta$ half-lives.

\begin{figure}
    \centering
    \includegraphics[width=\linewidth]{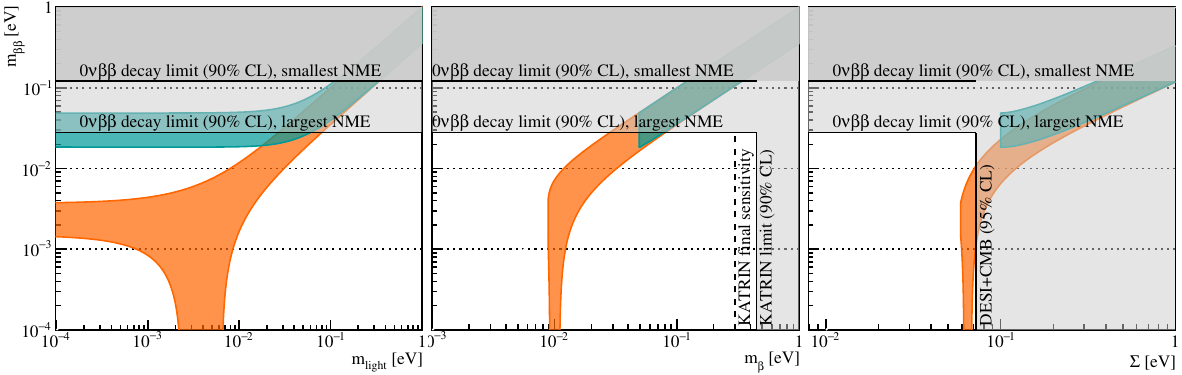}
    \caption{Combinations of neutrino masses and mixings probed in neutrinoless double beta decay ($m_{\beta\beta}$)
versus the mass of the lightest neutrino, $m_{\text{light}}$, and the combinations of masses probed in $\beta$ decays ($m_\beta$) and in cosmology ($\Sigma$).
Figure adapted from \cite{Agostini:2022zub}, with the experimental bounds updated: the $0\nu\beta\beta$ limits correspond to $T^{0\nu}_{1/2}(^{136}\mathrm{Xe}) > 3.8\times 10^{26}$~yr, i.e.\ $m_{\beta\beta} < 28$--$122$~meV for the range of phenomenological NMEs (\cite{KamLAND-Zen:2024eml}), the KATRIN limit is $m_\beta < 0.45$~eV (90\% CL), with an expected final sensitivity of 0.3~eV (\cite{KATRIN:2024cdt}), and the cosmological bound is $\Sigma < 0.072$~eV (95\% CL) from DESI and CMB data (\cite{DESI:2024mwx}).}
    \label{fig:1}
\end{figure}

The goal of the next generation of experiments is to reach half-lives of $10^{28}$ yr. 
In the minimal scenario, in which $0\nu\beta\beta$ is driven by the light neutrino Majorana masses, this is equivalent to probing $m_{\beta\beta} = \sum m_i U_{ei}^2$ down to about $0.01$ eV (\cite{0nubbEXP}).
The interplay between $0\nu\beta\beta$ and other measures of the neutrino absolute mass scale 
in this ``standard'' mechanism
is illustrated in Fig. \ref{fig:1}, adapted from Ref. (\cite{Agostini:2022zub}).
The three panels of the figure show $m_{\beta\beta}$
versus the mass of the lightest neutrino, $m_{\text{light}}$, 
the combination $m_\beta$ probed in direct neutrino mass searches, and $\Sigma$, the relevant parameter in cosmology.
The teal and orange bands correspond to the parameter space allowed in inverted and normal ordering, respectively. 
The gray horizontal bands show the current limits from $0\nu\beta\beta$, using two different values for the nuclear matrix elements (NMEs), 
which connect the experimental half-lives to $m_{\beta\beta}$.
The vertical bands in the second and third panels show the existing and projected limits from KATRIN (\cite{KATRIN:2024cdt}) and DESI (\cite{DESI:2024mwx}).
As discussed above, the DESI constraints 
are starting to show some tensions with oscillation data (\cite{DESI:2025zgx}). 
Fig.~\ref{fig:1} illustrates how complementary observations can overconstrain the neutrino sector, lead to the identification of the neutrino mass mechanism, or, in the case of conflicting signals,  reveal our incomplete knowledge of particle physics or cosmology. 
The figure also illustrates the importance of assessing the uncertainty of nuclear matrix elements, as the spread in current results implies 
a factor of two difference on  $m_{\beta\beta}$.

The ``standard'' light neutrino exchange mechanism
is  only one of the possibilities, and $0\nu\beta\beta$ is sensitive to a variety of LNV mechanisms. 
Disentangling these possibilities will first of all require to establish a general framework in which to explore how LNV can manifest at low energy and possible correlations of  $0\nu\beta\beta$ to other LNV signals, for instance those appearing in particle colliders, rare meson decays or muon-to-electron conversion. Secondly, interpreting $0\nu\beta\beta$ in terms of parameters in high-energy theories requires a quantitative understanding of how different LNV mechanisms manifest in low-energy experiments.
Interestingly, both problems can be addressed systematically through the use of EFTs. $0\nu\beta\beta$ decay experiments involve, from the particle physics point of view, very low energies and large distance scales. The process therefore does not depend on high-energy, small-distance details. It is this separation of scales that allows for a systematic and model-independent description of $0\nu\beta\beta$ mechanisms.

The goal of this chapter is to present a coherent picture of $0\nu\beta\beta$ decay from high-energy to nuclear physics.  We focus on how high-scale LNV is encoded in effective operators, how these operators are matched and evolved to hadronic and nuclear scales, and how to make progress on the calculation of their effects in nuclear environments. We also discuss the phenomenological implications of current and future $0\nu\beta\beta$ searches and the possibility to discriminate among different underlying LNV mechanisms.
The structure of the chapter is as follows. In Sec.~\ref{sec:tower} we outline the EFT description of $0\nu\beta\beta$ decay, from SMEFT to LEFT and chiral EFT. 
In Sec.~\ref{Sec:3}, we discuss the construction of the 
$0\nu\beta\beta$ transition operator in standard and non-standard mechanisms. 
In Sec.~\ref{Sec:parameters} we discuss the determination of the nucleon-level couplings in the EFT.
In Sec.~\ref{Sec:NMEs} we summarize the status  of nuclear matrix element calculations and the prospects for their improvements, while in Sec.~\ref{Sec:pheno} we discuss the phenomenological implications of present and future $0\nu\beta\beta$ experiments.

\section{The tower of Effective Field Theories}\label{sec:tower}

The problem of calculating $0\nu\beta\beta$ rates involves a wide range of energy scales. Roughly, the source of LNV is associated to BSM particle physics which, in most cases, originates at scales well above the electroweak scale. Hadronic physics, associated to energy scales around the proton mass, is required to translate LNV interactions among elementary fields to LNV interactions among hadrons. Nuclear calculations, associated to momenta around the pion mass, then connect the hadronic LNV interactions to $0\nu\beta\beta$ transitions. Atomic physics, linked to even lower energy scales, is involved in the phase space distribution of the outgoing electrons.  
This structure is exemplified by the expression of the $0\nu\beta\beta$ rate in the minimal scenario:
\begin{equation}\label{eq:halflife}
\left[ T^{0\nu}_{1/2}\right]^{-1} = G_{0\nu} g_A^4 \left| M^{0\nu} \right|^2
\left|\frac{  m_{\beta\beta}}{m_e}\right|^2~.
\end{equation}
Here $m_{\beta\beta}$ is the LNV parameter we want to measure, which contains information on the neutrino mass mechanism and, as we will discuss shortly, might arise from physics at very high energy. $g_A$ is the nucleon axial charge, which encodes information on the transition between quark and nucleon degrees of freedom at the QCD scale. $M^{0\nu}$ is the nuclear matrix element of the ``neutrino potential'', a two-body operator that mediates the $nn \rightarrow pp e^- e^-$ transition. Finally, $G_{0\nu}$
is the leptonic phase space, which  depends on the form of the leptonic charged-current interaction  and on low-energy interactions of the outgoing electrons with photons.
The factorization between energy scales that is apparent in Eq. 
\eqref{eq:halflife} suggests to organize $0\nu\beta\beta$ calculations for standard and non-standard mechanisms in separate steps by the use of EFTs. 
\begin{figure}[t]
\begin{center}
\includegraphics[trim= {2.8cm 1.8cm 9.2cm 1.2cm}, clip, width=14 cm]{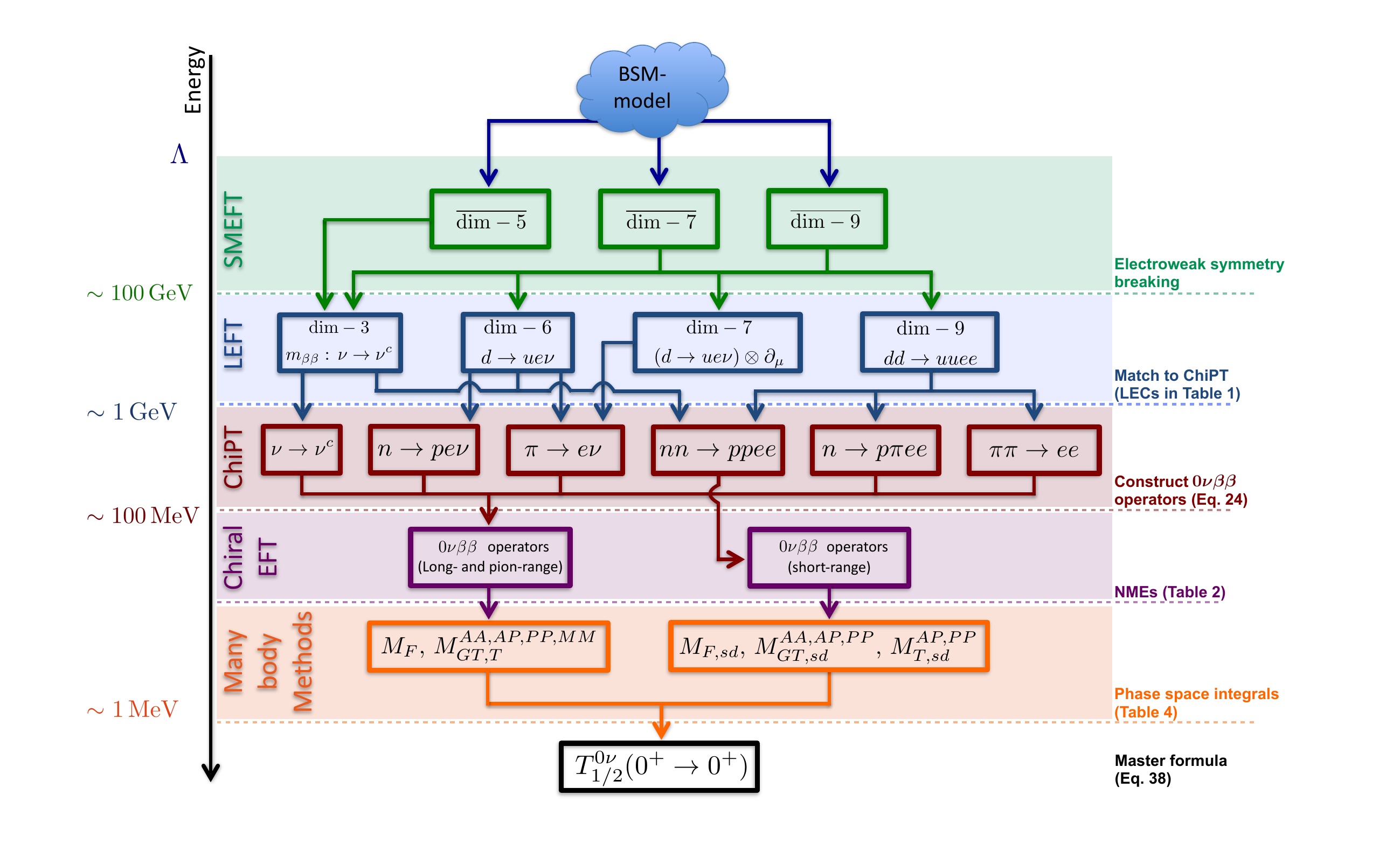}
\end{center}
\caption{A schematic overview of the EFT approach to the calculation of the $0\nu \beta \beta$ decay rate. Different colors represent various EFTs that are applicable at their respective scales. Figure adapted from Ref.~(\cite{Cirigliano:2018yza}). }
\label{landscape}
\end{figure}
The EFT philosophy is perhaps best illustrated by Fig.~\ref{landscape}, which is adapted from Ref. (\cite{Cirigliano:2018yza}). At some high-energy scale $\Lambda$, LNV arises in an unspecified BSM theory. Below $\Lambda$, but well above the electroweak scale $v$, LNV is described by local gauge-invariant operators (green), encoded in the Standard Model EFT (SMEFT) Lagrangian. After electroweak symmetry breaking, SU(2)$_L$ gauge invariance is hidden and LNV is described by operators that respect electromagnetic and color gauge invariance
(blue) in a low-energy EFT (LEFT). Chiral perturbation theory ($\chi$PT) and lattice QCD (LQCD) can be used to match LEFT to a hadronic theory including LNV interactions (maroon), which lead to LNV multi-nucleon processes (purple). Nuclear many-body calculations are used to calculate nuclear matrix elements which are then combined with atomic phase space integrals to finally determine $0\nu\beta\beta$ decay rates. Some of the steps in this figure can be carried out in perturbation theory, while other require extensive numerical simulations of 
QCD or nuclear interactions.
The final result of this approach is to replace Eq. \eqref{eq:halflife} with a more general expression which captures a variety of BSM mechanisms (\citep{Pas:1999fc,Pas:2000vn,Cirigliano:2018yza,Graf:2018ozy,Dekens:2020ttz, Deppisch:2020ztt}).
Schematically, the $0\nu\beta\beta$ rate is given by  
\begin{equation}\label{eq:halflifegeneral}
    \left[T^{0\nu}_{1/2}\right]^{-1} \approx  \sum_{j} G_{0j}\, \sum_{K, L}  C_K C^*_L \sum_{\alpha \beta} g_{K \alpha} g^*_{L \beta} \, \langle f | V_{K \alpha,  j} | i \rangle  \, \langle f | V_{L \beta, \, j} | i \rangle^* .
\end{equation}
$C_K$  denote LNV Wilson coefficients in the SMEFT or LEFT,
which encode all information on BSM physics and provide a generalization of $m_{\beta\beta}$.  
$g_{K \alpha}$ are couplings between nucleons, pions and leptons arising in the transition between LEFT and $\chi$PT. The subscript $K$ captures the connection to a given SMEFT or LEFT Wilson coefficient, while $\alpha$ denotes the fact that a given quark level operator can induce contributions of different range, e.g. long-, pion- or short-range. 
$V_{K \alpha, j}$ are the two-body (or higher-body) transition operators that can be derived in chiral EFT ($\chi$EFT), and whose matrix elements are computed with nuclear many-body methods. Differently from the strong interaction potentials, the $0\nu\beta\beta$ transition operators are associated to a leptonic structure, denoted by the additional label $j$.  
Finally, $G_{0j}$ are leptonic phase space factors that go beyond the case of pure left-handed weak interactions.\\
\\
\noindent Some attractive features of the EFT approach are that:
\begin{itemize}
\item Under minimal assumptions it can be used to derive a general description of high-scale LNV sources.  
Even in case of low-scale LNV sources, EFT techniques can be used to describe interactions of new states with SM fields, once their transformation properties under the SM gauge group are chosen. 
It is straightforward to compare $0\nu\beta\beta$ constraints on the fundamental LNV sources to  other experimental probes (e.g. LNV kaon decays or collider observables) because different observables are expressed in terms of the same effective operators. 
\item There exists a smooth transition between the LNV interactions at the quark  and the hadronic level by a combination of $\chi$EFT and LQCD techniques. The $\chi$EFT power counting identifies the most important hadronic LNV operators and the resulting LNV interactions are consistent with the symmetries of QCD (chiral, isospin, C, P, T) and their spontaneous and explicit breaking. Each hadronic interaction is associated to a low-energy constant (LEC), which can be fitted to data, calculated with LQCD, or estimated in QCD models. 
\item It is possible to derive a consistent power counting to determine the hierarchy of different contributions to nuclear LNV processes. Wave functions and currents are calculated in a systematic fashion and observables are independent of applied regulators. Calculations on light nuclei form a bridge between direct LQCD calculations  and many-body calculations for heavier nuclei. 
\item The dynamics of the outgoing electrons ultimately depend on the original LNV source. Using state-of-the-art atomic phase space calculations (\cite{Kotila:2012zza,Stoica:2013lka,Stefanik:2015twa,Neacsu:2015uja}), the angular and energy dependence of the differential cross section can be connected to the fundamental LNV mechanism.  
\item The main advantage perhaps is that the EFT framework allows for a systematic expansion of the $0\nu\beta\beta$ (differential) decay rate in terms of various EFT expansion parameters.  The expansion allows for a quantitative assessment of the theoretical uncertainty due to missing higher-order effects, something which is absent in more phenomenological calculations.
\end{itemize}
\vspace{4mm}
\noindent Of course, the EFT approach also comes with downsides, obstacles, and challenges. 
First of all, the number of higher-dimensional LNV operators quickly grows with the operator dimension. From the EFT point of view each operator is equally likely and thus each operator at a given dimension should be included in an analysis. The relatively small number of highly-sensitive LNV observables, however,  makes it impossible to 
fully constrain a large parameter space.
In addition, there is a subtlety in the power counting of the SMEFT LNV operators. In principle, the dimension-5 Weinberg operator should dominate low-energy LNV phenomenology as contributions from higher-orders are suppressed by powers of $v/\Lambda \ll 1$. However, small dimensionless numbers can modify this power counting and this is exactly what happens in various explicit BSM models. The Weinberg operator can be suppressed by small Yukawa couplings or loop factors such that higher-dimensional LNV operators can become competitive or even dominant. This failure of the power counting  is closely connected to our lack of understanding of the hierarchy of Yukawa couplings in the SM. 
These two issues can be addressed by connecting SMEFT operators 
to explicit BSM models via ``UV dictionaries'' (\cite{Graf:2022lhj,Fridell:2024pmw,Esser:2026ehc}), which classify possible UV completions of SMEFT operators and tie higher-dimensional LNV operators to neutrino mass mechanisms.
Arguably the biggest obstacle to the program sketched in Fig. \ref{landscape} is the size of nuclei of experimental interest. EFT calculations of $0\nu\beta\beta$ require a coherent development of nuclear forces and LNV currents combined with ab initio many-body calculations of nuclear observables. At the time of previous reviews, ab initio calculations had mainly focused on relatively light nuclei but, as reviewed here, tremendous progress has been made in recent years to extend this to heavier systems. 
In this chapter we will discuss the main development of EFTs for $0\nu\beta\beta$ at the various scales and refer  interested readers to the original publications for the technical details. 

\subsection{Lepton number violation in the Standard Model EFT. }

Neutrino masses are one indication of the need for BSM physics and could lead to identifying possible SM extensions. 
In the minimal SM with left-handed neutrinos, it is impossible to write down a renormalizable, gauge invariant neutrino mass term.
The two-component $\nu_L$ field could be used to write a Majorana mass term of the form 
\begin{equation}\label{eq:MLnu}
    \mathcal L_{m_\nu} = - \frac{1}{2}  \bar{\nu}_L^c M_L \nu_L,
\end{equation}
where $\nu^c_L = C \bar\nu_L^T$, $C$ is the charge-conjugation matrix and $M_L$ would in general be a symmetric $3 \times 3$ matrix in neutrino flavor space.
Eq. \eqref{eq:MLnu}, however, is not invariant under the SM gauge symmetry and thus it is forbidden. 
Weinberg noticed that the
SM Lagrangian can be enlarged to include a single gauge-invariant dimension-5  operator   
(\cite{Weinberg:1979sa})
\begin{equation}\label{eq:L5}
 \mathcal L^{(5)}_{\nu_L} = \epsilon_{kl}\epsilon_{mn}(L_k^T\, C^{( 5)}\,CL_m )H_l H_n + {\rm h.c.}\,,
\end{equation}
where $L = (\nu_L, e_L)^T$ and $H$ are the left-handed lepton and the Higgs doublets, and $\epsilon$ is the two-dimensional Levi-Civita tensor, $\epsilon^{12}=1$. 
This non-renormalizable operator would be induced by integrating out heavy BSM physics, and dimensional analysis imposes the operator to be suppressed by one power of $\Lambda$, $C^{(5)} \sim \Lambda^{-1}$, where $\Lambda$ is the scale at which BSM degrees of freedom can be resolved.  
The Weinberg operator respects all SM symmetries with the exception of lepton number conservation, thus revealing that $L$ is an accidental symmetry of the SM. After electroweak symmetry breaking, Eq. \eqref{eq:L5} induces a neutrino Majorana mass
\begin{equation}
    M_L = - v^2 C^{(5)}.
\end{equation}
If $C^{(5)}$ does not contain small couplings, $C^{(5)} \approx 1/\Lambda$, a scale $\Lambda \approx 10^{14}$ GeV would explain neutrino masses smaller than about 1 eV. 
However, the size of $C^{(5)}$ depends on the underlying BSM model and the effective scale can be much lower (\cite{Babu:1989fg,Babu:2001ex}).

Another avenue for neutrino mass generation is to include new light degrees of freedom. We can for example add $n$ sterile neutrino fields $\nu_R$, which transform as  singlets under the SM gauge group. At the renormalizable level, gauge invariance  then allows one 
to introduce a Dirac mass term {\it and} a Majorana mass term for the sterile neutrinos
\begin{equation}\label{eq:MRnu}
    \mathcal L_{m_\nu} = - \frac{1}{v}\bar L \tilde H  M_D \nu_R  - \frac{1}{2}\bar \nu_R^c M_R \nu_R,\end{equation}
where $\tilde H_i = \epsilon_{ij} H_j^*$.
Eq. \eqref{eq:MRnu} in general results in $3+n$ massive Majorana states, with masses below the electroweak scale.
In the presence of light SM singlets {\it and} heavy BSM physics, the most general mass Lagrangian is a combination of Eq. \eqref{eq:MLnu} 
and \eqref{eq:MRnu}, which we can write as
\begin{equation}\label{eq:Mtot}
\mathcal L_{m_\nu} = - \frac{1}{2} \bar N^c M_\nu N,   \qquad M_\nu =\left( \begin{array}{cc}
M_L  & M_D^* \\
M_D^\dagger & M_R^\dagger  
\end{array}  \right)
\end{equation}
with $N = (\nu_L, \nu_R^c)^T$.
Eq. \eqref{eq:Mtot} can be diagonalized by 
rotating the fields
as $N = U N_m$, where $U$
is a 
$(3+n)\times (3+n)$ unitary matrix
\begin{equation*}
    U^T M_\nu U = m_\nu = \textrm{diag} (m_{\nu_1}, \ldots, m_{\nu_{3+n}}).
\end{equation*}
In this setup, the
neutrino sector is parameterized by $3+n$ masses, $3(n+1)$ phases 
and $(3+n)(2+n)/2$ rotation angles. 
The most constrained scenario, which we will call ``minimal'', is the one in which all new physics is heavy, $n=0$ and $M_L \neq 0$. 
Then $U$ is just the PMNS matrix and  $0\nu\beta\beta$ is proportional to $m_{\beta\beta}$
\begin{equation}\label{eq:mbetabeta}
m_{\beta\beta} \equiv \sum_{i=1}^3 U_{ei}^2 m_i = m_{\nu_1} c_{12}^2 c_{13}^2 +m_{\nu_2} e^{2i \lambda_1}s_{12}^2 c_{13}^2 +m_{\nu_3} e^{2i (\lambda_2-\delta_{13})}s_{13}^2\, \qquad s_{ij} = \sin\theta_{ij}, \quad c_{ij} =\cos\theta_{ij}  \,.
\end{equation}
The mixing angles $\theta_{12}$ and $\theta_{13}$ and mass splittings entering Eq. \eqref{eq:mbetabeta} are well determined by neutrino oscillation experiments (see
\cite{ParticleDataGroup:2024cfk,Esteban:2024eli,Capozzi:2025wyn}).
The unknowns in Eq. \eqref{eq:mbetabeta} are the mass of the lightest neutrino, the Majorana phases $\lambda_{1,2}$ and the neutrino mass ordering.
Varying these parameters leads to the orange and teal bands shown in Fig. \ref{fig:1}. 
An equally interesting scenario is the case of purely light new physics, $M_L = 0$ and $m_{\nu_i} \ll k_F$.
In this particular case $0\nu\beta\beta$ would be proportional to
\begin{equation}\label{SterileCancellation}
    m_{\beta\beta} \equiv \sum_{i=1}^{3+n} U_{ei}^2 m_i = (M_L)_{ee} =0,
\end{equation}
up to corrections that scale as powers $m_\nu/k_F$, and thus the $0\nu\beta\beta$ rate would be very suppressed for light sterile masses. 
We thus see that understanding the origin of neutrino masses could 
have profound implications for identifying BSM mechanisms, pointing, for example, to light versus heavy BSM physics, and that $0\nu\beta\beta$ experiments can play a crucial role in addressing this question. 

From this discussion it is clear how to extend Eqs. \eqref{eq:L5} and \eqref{eq:MRnu}
to include additional mechanisms. Once we 
admit the existence of a family of light singlets and of higher-dimensional operators, the SM Lagrangian can be extended by including all possible gauge-invariant interactions, with operator of higher and higher dimension (most likely) becoming  less and less important:
\begin{equation}\label{eq:SMEFT}
    \mathcal L_{\text{SMEFT}} = \mathcal L_{\rm SM}  + \bar \nu_R i \slashed\partial \nu_R  - \frac{1}{v}\bar L \tilde H  M_D \nu_R  - \frac{1}{2}\bar \nu_R^c M_R \nu_R  
    +  \sum^{\infty}_{n=3} \left(\mathcal L^{(2n - 1)}_{\text{LNV}} +  \mathcal L^{(2n)}_{\text{LNC}}\right). 
\end{equation}
Eq. \eqref{eq:SMEFT} contains the SMEFT 
(\cite{Weinberg:1978kz, Buchmuller:1985jz,Grzadkowski:2010es,Brivio:2017vri}) and the sterile-neutrino-extended SMEFT ($\nu$SMEFT) (\cite{delAguila:2008ir,Liao:2016qyd}).  
Eq. \eqref{eq:SMEFT} has 
one dimension-3 source of LNV, $M_R$. New $\Delta L =2$ interactions then appear in terms of odd dimension (\cite{Kobach:2016ami}), starting with $C^{(5)}$ 
and a sterile neutrino Majorana magnetic moment
at dimension 5 and continuing at dimension 7, 9, $\ldots$. 
$\mathcal L_{\text{LNC}}$ contains lepton-number-conserving (LNC) interactions, starting at dimension 6. These could affect $0\nu\beta\beta$ decay in conjunction with lower-dimensional LNV sources.
For example, $\mathcal L_{\text{LNC}}$ contains non-standard $\beta$ decay operators with the emission of sterile neutrinos, which induce contributions to $0\nu\beta\beta$ via an insertion of $M_R$.

The full LNV dim-7 and dim-9 Lagrangians have been constructed in Refs. (\cite{Lehman:2014jma,Liao:2016hru,Graesser:2016bpz,Li:2020xlh})
and their implications for $0\nu\beta\beta$ have been discussed in Refs. (\cite{deGouvea:2007qla,Cirigliano:2018yza,Scholer:2023bnn,Dekens:2020ttz}).
To illustrate the kind of LNV operators that arise in these Lagrangians, we consider here the subset of operators that are induced at tree level in the minimal Left-Right Symmetric Model  (mLRSM) (\cite{Cirigliano:2018yza}). 
In addition to the dimension-5 Weinberg operator, the mLRSM induces dimension-7 and -9 operators. Their gauge invariant form is
\begin{eqnarray}\label{eq:dim79}
    \mathcal L_{\text{LNV}} &\supset&  \epsilon_{ij} L_i^T C \gamma^\mu e_R \, H_j \left[ C^{(7)}_{Leu\bar d H}\bar d_R \gamma_\mu u_R + C^{(7)}_{L H D e} \epsilon_{mn} H_m (D_\mu H)_n\right]  \nonumber\\
    &&+ \bar e_R  C \bar e_R^T \left[ C^{(9)}_{eeud} \bar u_R \gamma^\mu d_R \bar u_R \gamma_\mu d_R + C^{(9)}_{eeHud} \bar u_R \gamma^\mu d_R  (i D_\mu H)^\dagger \tilde H + C^{(9)}_{eeH D} ((i D_\mu H)^\dagger \tilde H)^2\right], 
\end{eqnarray}
with $C^{(7)} \propto \Lambda^{-3}$ and $C^{(9)} \propto \Lambda^{-5}$. $e_R$, $u_{R}$ and $d_R$ are right-handed electron and quark fields.
After electroweak symmetry breaking, the operator $C^{(7)}_{Leu\bar d H}$ mediates a charged-current interaction in which a right-handed $u$ quark turns into a $d$ quark, a positron and an antineutrino, $u \rightarrow d e^+ \bar\nu$, violating $L$ by two units. $C^{(7)}_{LHDe}$, on the other hand, induces a coupling of the $W$ to a positron and an antineutrino,  $W^+ \rightarrow e^+ \bar \nu$, which, at low-energy, will mediate the same $u \rightarrow d e^+ \bar\nu$ transition, but for left-handed quarks. 
At dimension-9, $C^{(9)}_{eeud}$, $C^{(9)}_{eeHud}$ and $C^{(9)}_{eeHD}$ yield couplings of the form $d d \rightarrow u u e^- e^-$,
$d W^- \rightarrow u  e^- e^-$ and $W^- W^- \rightarrow e^- e^-$. 

After integrating out the $W$ and Higgs boson, the SMEFT Lagrangian can be matched onto the $SU(3) \times U(1)$ invariant  LEFT Lagrangian (\cite{Jenkins:2017jig}). For $0\nu\beta\beta$ decay, the most important LNV LEFT operators are dimension-6 and -9 operators. The former mediate LNV $\beta$ decays and their most general form is ( \cite{Dekens:2020ttz})
\begin{align}
\mathcal L^{(6)}_{\Delta L = 2}& = \frac{2 G_F}{\sqrt{2}} \Bigg\{ 
  \bar u_L \gamma^\mu d_L \left[  \bar e_{R}  \gamma_\mu C^{(6)}_{\textrm{VL}} \,  \nu^c_{L}+ \bar e_{L}  \gamma_\mu \bar C^{(6)}_{\textrm{VL}} \,  \nu^c_{R} \right]+
  \bar u_R \gamma^\mu d_R \left[\bar e_{R}\,  \gamma_\mu  C^{(6)}_{\textrm{VR}} \,\nu_{L}^c+\bar e_{L}\,  \gamma_\mu  \bar C^{(6)}_{\textrm{VR}} \,\nu^c_{R}  \right]
 +
  \bar u_L  d_R \left[ \bar e_{L}\, C^{(6)}_{ \textrm{SR}}  \nu^c_{L} +\bar e_{R}\, \bar C^{(6)}_{ \textrm{SR}}  \nu^c_{R} \right]
   \nonumber \\
& + 
  \bar u_R  d_L \left[ \bar e_{L} \, C^{(6)}_{ \textrm{SL}}    \nu_{L}^c + \bar e_{R} \, \bar C^{(6)}_{ \textrm{SL}}    \nu_{R}^c \right]+  \bar u_L \sigma^{\mu\nu} d_R\,  \bar e_{L}  \sigma_{\mu\nu} C^{(6)}_{ \textrm{T}} \, \nu_{L}^c+  \bar u_R \sigma^{\mu\nu} d_L\,  \bar e_{R}  \sigma_{\mu\nu} \bar C^{(6)}_{ \textrm{T}} \, \nu_{R}^c
\Bigg\}  +{\rm h.c.}\label{lowenergy6_l2}
\end{align}
The other important class is given by dimension-9 operators
\begin{eqnarray}\label{eq:Lag9}
\mathcal L^{(9)}_{\Delta L =2} = \frac{1}{v^5}\sum_i\bigg[\left( C^{(9)}_{i\, \rm R}\, \bar e_R C \bar e^T_{R} + C^{(9)}_{i\, \rm L}\, \bar e_L C \bar e^T_{L} \right)  \, O_i +  C^{(9)}_i\bar e\gamma_\mu\gamma_5  C \bar e^T\, O_i^\mu\bigg]\,.
\end{eqnarray}
Here $O_i$ and  $O_i^\mu$ are Lorentz scalars and vectors, respectively. For concreteness, we show the scalar operators, which can be written as
\begin{align}\label{LagSca}
O_ 1  &=  \bar{q}_L^\alpha  \gamma_\mu \tau^+ q_L^\alpha \ \bar{q}_L^\beta  \gamma^\mu \tau^+ q_L^\beta\,,  &\qquad O^\prime_ 1  &=  \bar{q}_R^\alpha  \gamma_\mu \tau^+ q_R^\alpha \ \bar{q}_R^\beta  \gamma^\mu \tau^+ q_R^\beta      
\,\,, &\qquad 
O_ 2  &= \bar{q}_R^\alpha  \tau^+ q_L^\alpha \  \bar{q}_R^\beta  \tau^+ q_L^\beta\,, &\qquad     O^\prime_ 2  &=  \bar{q}_L^\alpha  \tau^+ q_R^\alpha \  \bar{q}_L^\beta  \tau^+ q_R^\beta
\,\,,\nonumber\\
O_ 3  &=  \bar{q}_R^\alpha  \tau^+ q_L^\beta \  \bar{q}_R^\beta  \tau^+ q_L^\alpha\,, &\qquad     O^\prime_ 3  &=  \bar{q}_L^\alpha  \tau^+ q_R^\beta \  \bar{q}_L^\beta  \tau^+ q_R^\alpha
\,\,, & \qquad 
O_ 4  &=  \bar{q}_L^\alpha  \gamma_\mu \tau^+ q_L^\alpha \  \bar{q}_R^\beta  \gamma^\mu \tau^+ q_R^\beta \,, &\qquad 
O_ 5  &=  \bar{q}_L^\alpha  \gamma_\mu \tau^+ q_L^\beta \  \bar{q}_R^\beta  \gamma^\mu \tau^+ q_R^\alpha\,.
\end{align}
The vector operators are given in Refs. (\cite{Graesser:2016bpz,Cirigliano:2018yza}). 
The matching between the SMEFT operators in Eq. \eqref{eq:dim79} and the LEFT Lagrangians is given by
\begin{eqnarray}
    \label{eq:LRmatchmw7}
C_{\rm VL}^{(6)}=-iV_{ud }\frac{v^3}{\sqrt{2}} \left(\mathcal C^{(7)}_{LH De}\right)^* ,\quad C_{\rm VR}^{(6)}=\frac{v^3}{\sqrt{2}} \left(\mathcal C^{(7)}_{Leu\bar d H}\right)^*, \quad
C_{\rm 1R}^{(9)\,\prime} = v^5\,\mathcal C_{eeud}^{(9)}, \quad
C_{\rm 4R}^{(9)} = -v^5\,V_{ud}\mathcal C_{ee H u d}^{(9)},\quad 
C_{\rm 1R}^{(9)} =  v^5\,\left(V_{ud}\right)^2 C_{ee H  D}^{(9)},
\end{eqnarray}
where the matching coefficients are given at a renormalization scale $\mu \sim m_W$, and, for $0\nu\beta\beta$ applications, need to be evolved from the electroweak scale to scales of about 1 or 2 GeV. Eq.~\eqref{eq:LRmatchmw7} provides one example of matching to low-energy and it  clarifies that the LEFT dimension-6 $\Delta L =2$ operators are really dimension-7 operators in disguise.  The general tree-level matching between SMEFT at dimension up to 9 and the LNV LEFT Lagrangian is provided in Ref.~(\cite{Cirigliano:2018yza,Dekens:2020ttz}) and it has been implemented in the \texttt{python} package \texttt{$\nu$DoBe} in Ref.~(\cite{Scholer:2023bnn}) which can be used for automatized calculations.

\subsection{Matching to UV models}\label{sec:UV}

With the inclusion of operators up to dimension 9, $\mathcal L_{\text{LNV}}$ provides a general, model-independent description of LNV. 
The model information is encoded in the SMEFT matching coefficients, which, given a specific BSM model, can be computed once and for all. In the literature, there is a long history of matching specific models, such as the mLRSM or R-parity violating supersymmetry, to low-energy LNV Lagrangians (\cite{Doi:1985dx,Pas:2000vn,Prezeau:2003xn,Faessler:2007nz}). 
More recently,
(\cite{Graf:2022lhj,Fridell:2024pmw,Esser:2026ehc}) identified all possible tree-level UV completions of the dimension-7 and dimension-9 SMEFT Lagrangians, providing a concrete dictionary between SMEFT operators and BSM models. 

To illustrate the matching, we consider the case of the mLRSM (\cite{Pati:1974yy, Mohapatra:1974hk, Senjanovic:1975rk}),  which is interesting because 
it provides an elegant explanation of P- or C-violation through spontaneous symmetry breaking and 
it allows for the generation of neutrino masses at a relatively low scale,  within reach of the LHC or possible future colliders. The $0\nu\beta\beta$ implications of this model have been studied in great detail in Ref.~(\cite{Prezeau:2003xn,Bambhaniya:2015ipg,Dev:2014xea,Tello:2010am,Nemevsek:2011aa,Barry:2013xxa,deVries:2022nyh}). 
The model is based on the gauge group  $SU(3)_c\times SU(2)_L \times SU(2)_R \times U(1)_{B-L}$ and we discuss the version in which charge conjugation is conserved at high energies.
Right-handed quarks are included in a $SU(2)_R$ doublet. Left-right symmetry requires the inclusion of right-handed neutrinos, which join the electron $e_R$ in a right-handed lepton doublet.
The mLRSM involves several scalar fields, namely a bidoublet $\phi$, which contains the SM Higgs, as well as two triplet fields, $\Delta_{L,R}$.
In the first step of symmetry breaking the vacuum expectation value (VEV) of the right-handed triplet, $v_R$, breaks the charge-conjugation symmetry or parity and $SU(2)_L \times SU(2)_R \times U(1)_{B-L}$ down to $SU(2)_L \times U(1)_{Y}$. This VEV  defines the high scale of the model 
and gives the main contribution to the masses of the
right-handed gauge bosons, the right-handed neutrinos, and the heavy Higgs fields. The VEVs of the bidoublet, $\kappa$ and $\kappa' e^{i\alpha}$,  break $SU(2)_L \times U(1)_{Y}$ to $U(1)_{\text{em}}$, and are of the order of the electroweak scale. The VEV of the left-handed triplet, $v_L$, contributes to the masses of the light neutrinos and is therefore required to be much smaller than the other VEVs. 

In the mLRSM, the Weinberg operator is given by
\begin{eqnarray}
    \label{eq:LRdim5}
 C^{(5)}& =&\frac{1}{v^2}\left({\frac{1}{2}} M_D^T M_{R}^{-1}M_D-M_L \right)\,,
\end{eqnarray}
where  $M_{R}$ and $M_L$ are Majorana mass matrices for the right and left-handed neutrinos, and $M_D$ is the Dirac mass. $M_R$, $M_L$ and $M_D$ are proportional to the VEVs  $v_R$, $v_L$ and $\kappa$, $\kappa^\prime$, respectively. In the mLRSM, $C^{(5)}$ thus gets both a type-I and type-II see-saw contributions, which arise from integrating out the $\nu_R$ and $\Delta_L$ fields.

The dimension-7 operators are induced by combining the right-handed neutrino Majorana mass term with the right-handed charged-current interaction. The $W_R$ boson can either couple to right-handed quarks or can mix with the SM $W$.  One obtains (\cite{Cirigliano:2018yza})
\begin{eqnarray}
    \label{dim7match}
C^{(7)}_{Leu\bar d H}  ={\frac{1}{v_R^2}} \left(V^R_{ud}\right)^* \left( M_D^TM_{R}^{-1} \right)_{ee} ,\qquad C^{(7)}_{L H De}  =\frac{2i\xi e^{i\alpha}}{1+\xi^2}\frac{ C^{(7)}_{Leu\bar d H}}{\left(V^R_{ud}\right)^*}\,,
\end{eqnarray}
where $V^R$ is the right-handed CKM matrix, and $\xi = \kappa^\prime/\kappa$.
The dimension-9 operators result from diagrams in which either $\nu_R$ or $\Delta^{++}_R$ couples to two right-handed electrons and two $W_R$ bosons. Again, the $W_R$ bosons can couple to right-handed quarks, or mix with the $W$ boson and we obtain
\begin{equation} \label{dim9match}
C^{(9)}_{eeud} =-\frac{1}{2 v_R^4} \left(V^{R}_{ud}\right)^2\left[\left(M_{R}^\dagger\right)^{-1}+\frac{2}{m_{\Delta_R}^2} M_{R}\right]_{ee},\quad 
C^{(9)}_{ee H u d}=-4\frac{\xi e^{-i\alpha}}{1+\xi^2}\frac{C^{(9)}_{eeud}}{(V^{R})_{ud}}\,,\qquad 
C_{ee H D}^{(9)}=4\frac{\xi^2 e^{-2i\alpha}}{(1+\xi^2)^2}\frac{C^{(9)}_{eeud}}{\left(V^{R}_{ud}\right)^2}\,.
\end{equation}
The matching conditions \eqref{eq:LRdim5}, \eqref{dim7match}
and \eqref{dim9match} clearly illustrate a point we raised earlier. 
The  dimension-7 and -9 operators are  suppressed by $(v/v_R)^2$ and $(v/v_R)^4$ compared to $C^{(5)}$. However,  the small masses of the SM neutrinos imply that the Dirac neutrino couplings, $Y_D = M_D/v$, should be small $Y_D \sim m_e/v\simeq 10^{-6}$ for a right-handed scale in the $1$-$10$ TeV range. This implies that the dimension-7 and -9 operators actually scale as $Y_D^{-1}(v/v_R)^2$ and $Y_D^{-2}(v/v_R)^4$, with respect to the Weinberg operator. The smallness of $Y_D$ can therefore compensate for the powers of $(v/v_R)^2$ and  higher-dimensional operators cannot be neglected for right-handed scales within reach of collider experiments.

\subsection{Matching to hadronic EFTs}\label{sec:matchtochi}

For the calculation of $0\nu\beta\beta$ nuclear matrix elements and lifetimes,  the quark level operators 
introduced in the previous sections
need to be translated into interactions between nucleons (and possibly $\Delta$ baryons), pions, electrons and neutrinos. These interactions constitute the basic building blocks for the construction of the ``neutrino potential'' induced by light Majorana neutrino exchange, and the more general $0\nu\beta\beta$ transition operators  stemming from higher-dimensional operators in the SMEFT. For the standard mechanism, the topic has a long history, starting with the seminal papers of Furry (\cite{Furry:1939qr}). The standard construction of the two-body neutrino potential is reviewed, for example, in Refs.~(\cite{Haxton:1984ggj,Doi:1985dx,Engel:2016xgb}), while some corrections induced by weak magnetism and by the induced pseudoscalar form factor were first added in Ref. (\cite{Simkovic:1999re}). 
More recently, a systematic effort has been undertaken to construct the neutrino potential in $\chi$EFT, at both the two- and three-body level (\cite{Menendez:2011qq,Cirigliano:2017tvr,Pastore:2017ofx,Wang:2018htk,Cirigliano:2018hja,Cirigliano:2019vdj,Chambers-Wall:2025zfw}). While complementary to the traditional derivations, the EFT approach has the advantage of organizing different contributions to the neutrino potential in a systematic expansion in $\epsilon_\chi = p/\Lambda_\chi$, where $p \sim k_F$ represents the typical momentum scales in the process and $\Lambda_\chi \gtrsim 500$ MeV is the breakdown scale of the EFT (\cite{Melendez:2019izc}). This allows one to assess the importance of subleading corrections and missing orders in the expansion. In addition, the self-consistency of the EFT power counting can be checked in simpler systems, such as nucleon-nucleon scattering amplitudes, which led to the promotion of short-range operators naively expected to be suppressed (\cite{Cirigliano:2018hja,Cirigliano:2019vdj}). 

For non-standard mechanisms, the early literature focused on ultraviolet complete models. In (\cite{Pas:1999fc,Pas:2000vn}), BSM contributions 
are model-independently organized in terms of $SU(3)\times U(1)_{\rm em}$-invariant quark-level EFT operators, on the same line of Eqs. \eqref{lowenergy6_l2} and \eqref{eq:Lag9}.  While for mechanisms with a leading-order long-range component the hadronization is driven by single-nucleon currents, and thus largely agrees in different approaches, the treatment of four-quark operators 
is more delicate and the EFT constraints are more important. The first construction of the transition operators in $\chi$PT was carried out by Ref.~(\cite{Prezeau:2003xn}),
which pointed out the importance of pionic contributions that can dominate over the ``factorization'' (i.e. the assumption that the matrix element of four-quark operators is given by the product of two matrix elements of quark bilinears)  estimates by two orders of magnitude. Similar contributions were constructed in (\cite{Faessler:1996ph,Faessler:2007nz}) in the context of R-parity violating supersymmetric models.
Ref.~(\cite{Cirigliano:2017djv,Cirigliano:2018yza}) further discussed the power-counting for nucleon-nucleon interactions, while (\cite{Dekens:2020ttz}) applied the $\chi$EFT framework to $0\nu\beta\beta$ in the presence of light sterile neutrinos.

The main tools for these analyses are 
$\chi$PT (\cite{Weinberg:1978kz,Gasser:1983yg,Jenkins:1990jv})
and $\chi$EFT (\cite{Weinberg:1991um,Weinberg:1990rz}),  its generalization to many nucleon systems. $\chi$PT and $\chi$EFT are low-energy EFTs that encode the constraints of the approximate chiral symmetry of QCD and its spontaneous breaking to the isospin subgroup. In particular, 
the pseudo-Goldstone nature of the pions implies that they interact weakly between themselves and with nucleons, leading to a derivative  expansion of one-body amplitudes and two- and higher-body potentials and currents. For $p\sim m_\pi$ only a finite number of interactions need to be considered at a given level of accuracy. Each interaction is proportional to a LEC, whose value cannot be obtained from symmetry considerations alone. The LECs can be fitted to experimental data, calculated using nonperturbative QCD methods such as lattice QCD, or estimated based on the power-counting scheme with naive dimensional analysis (NDA) (\cite{Manohar:1983md}). 
The standard mesonic, nucleon, and nucleon-nucleon Lagrangians have been discussed in great detail in the literature, see Ref.~ (\cite{Scherer:2012xha}) for a comprehensive summary.
Here we will briefly sketch the form of the most important LNV interactions, which are needed for the derivation of the $0\nu\beta\beta$ transition operators.

We begin with the mesonic sector. The Weinberg operator induces a LNV coupling between pions and electrons at next-to-next-to leading order (N$^2$LO) in the chiral expansion. This operator results from the exchange of virtual neutrinos, which are not resolved in the EFT, and takes the form
\begin{eqnarray}\label{Lpipishort2}
 \mathcal L^{}_{\pi\pi}  =  \frac{5}{3} G_F^2  V_{ud}^2 m_{\beta\beta} \frac{g_\nu^{\pi\pi} }{(4\pi)^2}\partial_\mu \pi^- \partial^\mu \pi^- 
 \bar e_L C \bar e_L\,.
\end{eqnarray}
The LEC $g_\nu^{\pi\pi}$ cannot be straightforwardly  extracted from data, but it has been the target of recent lattice QCD computations (\cite{Feng:2018pdq,Tuo:2019bue,Detmold:2020jqv}).

The dimension-6 operators in Eq. \eqref{lowenergy6_l2} induce LNV pion decays. For the construction of the $0\nu\beta\beta$  transition operators, the most relevant interactions have a single pion  
\begin{equation}\label{piVA}
 \mathcal L_\pi = - G_F F_\pi
 \left\{ 
 \left[  \left(C^{(6)}_{\rm VL} - C^{(6)}_{\rm VR} \right) \bar e_R \gamma_\mu \nu_L^c
 + \left(\bar C^{(6)}_{\rm VL} - \bar C^{(6)}_{\rm VR} \right) \bar e_L \gamma_\mu \nu_R^c
 \right]
    \partial^\mu \pi^-  +  \left[\left(C^{(6)}_{\rm SL} - C^{(6)}_{\rm SR} \right) \bar e_L  \nu^c_L + 
    \left(\bar C^{(6)}_{\rm SL} - \bar C^{(6)}_{\rm SR} \right) \bar e_R  \nu^c_R \right] B \pi^-
    \right\} + \ldots
\end{equation}
where $\ldots$ denotes terms with more than one pion. The interactions in Eq. \eqref{piVA} induce $0\nu\beta\beta$ once the neutrino is absorbed via a LNC SM or SMEFT vertex.

Dimension-9 operators induce couplings of pions to two electrons. 
According to their chiral transformation properties, scalar dim-9 operators 
can generate non-derivative couplings to two-pions that are not suppressed by powers of $\epsilon_\chi$ (\cite{Prezeau:2003xn}).
The most general structures needed to derive the leading order (LO) transition operator for all dimension-9 operators are (\cite{Prezeau:2003xn,Cirigliano:2017tvr,Cirigliano:2018yza,Dekens:2020ttz}): 
\begin{eqnarray}\label{eq:dim9pipi}
\mathcal L^{\rm scalar}_{\pi\pi} &=&\frac{F_\pi^2}{2}\left[
\frac{5}{3}g^{\pi\pi}_{1} C^{(9)}_{\rm 1 L}  \,  \partial_\mu \pi^- \partial^\mu \pi^-   
+ \left( g^{\pi\pi}_{4} C^{(9)}_{\rm 4 L}  + g^{\pi\pi}_{5}  C^{(9)}_{\rm 5 L}-g^{\pi\pi}_{2} C^{(9)}_{\rm 2 L}  - g^{\pi\pi}_{3} C^{(9)}_{\rm 3 L}\right)  \pi^- \pi^- 
\right] \,
\frac{\bar e_L  C\bar e^T_L}{v^5}+(L\leftrightarrow R)\,.
\end{eqnarray}
The LECs $g^{\pi\pi}_{i}$ are a priori unknown. By naive dimensional analysis they scale as $g^{\pi\pi}_{1} = \mathcal O(1)$ while  $g^{\pi\pi}_{2,3,4,5} = \mathcal O(\Lambda_\chi^2)$.
This scaling implies that the transition operator induced by operators with both left- and right-handed quarks is much larger than the one induced by the purely left-handed operator $O_1$.
The interest in $0\nu\beta\beta$ processes from non-standard mechanism has led to lattice QCD calculations of the LECs (\cite{Nicholson:2018mwc,Detmold:2022jwu,Boyle:2025vwt}). As these are purely mesonic processes, the individual calculations
have very good accuracy. There are however systematic differences between the three available results, which need to be clarified.
Notice that the operator $g^{\pi\pi}_{1}$ has the same structure as $g_\nu^{\pi\pi}$ in Eq. \eqref{Lpipishort2} as expected since neutrino exchange in the SM is mediated by purely left-handed currents. This is a generic feature, and, at some order in $\chi$PT, LNV contact interactions such as those in Eq.
\eqref{eq:dim9pipi}, usually associated to short-distance LNV mechanisms, also receive contributions from ``long-distance" mechanisms, via 
the exchange of neutrinos with high virtuality. Similarly, sterile neutrino exchanges can also induce short-range operators of the same form as $g^{\pi\pi}_{2}$-$g^{\pi\pi}_{5}$ in Eq. \eqref{eq:dim9pipi}, but with LECs that now depend on the sterile mass (\cite{Dekens:2020ttz,Tuo:2022hft}).

In the single nucleon sector, the dimension-6 operators in Eq. \eqref{lowenergy6_l2} induce the most general correction to the one-body weak current, including vector, axial, scalar, pseudoscalar and tensor currents with active and sterile neutrinos. Short-range LNV couplings of two electrons to two nucleons and a pion (\cite{Cirigliano:2017tvr,Prezeau:2003xn}) (or to two Deltas (\cite{Chambers-Wall:2025zfw})) are also induced, but, with few exceptions, they contribute at higher orders. 
Finally, in the two-nucleon sector we can generate contact interactions between 
four nucleons and two electrons. The most important are
\begin{equation}\label{gnuNN}
\mathcal L_{NN} =  (2 G_F^2 V_{ud}^2)\,m_{\beta\beta}\, g_{\nu}^{NN} \, (\bar p n) (\bar p n)\, \bar e_L C \, \bar e_L^T + \left[\frac{1}{v^5} C_{L}^{NN}\bar p n\, \bar p n\, \bar e_L C \bar e_L^T+(L\leftrightarrow R)\right]\,,
\end{equation}
where $g_{\nu}^{NN}$ appears in the standard mechanism, while $C^{NN}_{L,R}$
stem from dimension-9 operators 
\begin{equation}
 C_{\{\rm{L,R}\}}^{NN} = g_1^{\rm NN} C^{(9)}_{1\{\rm{L,R}\}} +g_2^{\rm NN} C^{(9)}_{2\{\rm{L,R}\}} +g_3^{\rm NN} C^{(9)}_{3\{\rm{L,R}\}} + 
 g_4^{\rm NN} C^{(9)}_{4\{\rm{L,R}\}} + g_5^{\rm NN} C^{(9)}_{5\{\rm{L,R}\}}.
 \end{equation}
In a power counting based on naive dimensional analysis, $g_{\nu}^{\text{NN}}$
and $g^{\text{NN}}_{2}$-$g^{\text{NN}}_{5}$ would be subleading with respect to long-range neutrino exchange and pion exchange, respectively. As we will discuss next, renormalization changes this naive expectation.

\section{The $0\nu\beta\beta$ transition operator  } \label{Sec:3}

\subsection{Neutrinoless double beta decay potentials from chiral EFTs}\label{neutpot}

In the previous section, we have sketched the LNV hadronic interactions induced by the exchange of light Majorana neutrinos and by LNV mechanisms involving degrees of freedom not resolved at the QCD scale. To calculate LNV observables with hadrons and nuclei, we further need to discuss the strong interactions between hadrons. 
In the mesonic and single baryon sector, the pseudo-Goldstone nature of pions and kaons guarantees that they couple weakly to themselves and to nucleons, so that
scattering amplitudes can be computed in an expansion in $\epsilon_\chi$. 
A power counting can be established, in which loop diagrams and diagrams with insertions of operators with more derivatives or more powers of the pion mass are suppressed, so that, for a given accuracy goal, only a finite number of diagrams need to be computed 
(\cite{Weinberg:1978kz,Gasser:1983yg,Gasser:1984gg,Jenkins:1990jv}).  
Recent applications include the calculations of LNV  decays 
of kaons (\cite{Liao:2019gex,Liao:2020roy}), hyperons (\cite{Zhao:2026klv})
and $\Delta$ baryons (\cite{He:2026ylu}).

\begin{figure}
 \includegraphics[width=0.9\textwidth]{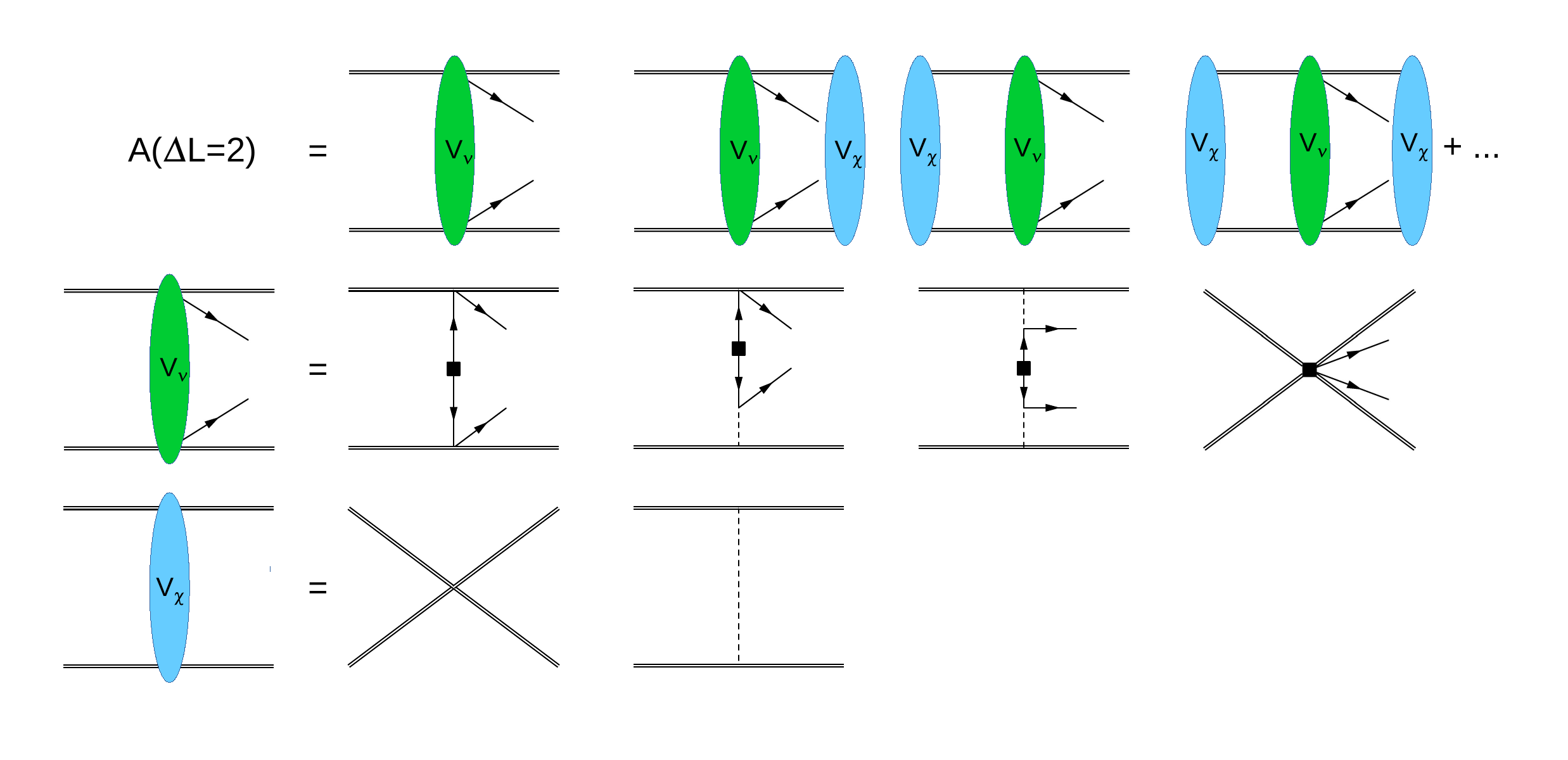}
 \caption{Schematic representation of a $\Delta L=2$ nuclear amplitude induced by light Majorana neutrino exchange. Double and dashed lines denote nucleons and pions, while single lines with arrows electrons and neutrinos. A black square is an insertion of $m_{\beta\beta}$. The green blob denotes the leading order neutrino potential $V_\nu$, while the light blue blob the leading order chiral potential, $V_\chi$. $V_{\chi}$ needs to be iterated at all orders, indicated by $\ldots$ in the first line of the figure.}\label{fig:NN1}
\end{figure}

Systems with two or  more nucleons are qualitatively different, as the scale of the energy, $E \approx p^2/m_N$, becomes relevant and enhances certain classes of diagrams. This implies that the perturbative expansion of interactions does not
guarantee a perturbative expansion of the amplitudes (\cite{Weinberg:1990rz,Weinberg:1991um}). ``Reducible'' diagrams, in which 
the intermediate state consists purely of propagating nucleons, are enhanced
by factors of $m_N/p$ with respect to the $\chi$PT power counting and need to be resummed at all orders. ``Irreducible'' loop diagrams, whose intermediate states contain interacting nucleons and pions, on the other hand follow the $\chi$PT power counting. Reducible diagrams are then obtained
by patching together irreducible diagrams with intermediate states consisting of $A$ free-nucleon
propagators. This is equivalent to solving the Schr\"odinger equation with a potential $V_\chi$ defined
by the sum of irreducible diagrams. 
In $\chi$EFT, the strong interaction potential $V_\chi$ is given, at leading order in Weinberg's power counting (WPC), by the one-pion-exchange (OPE) potential and by two $S$-wave short-distance interactions (\cite{Weinberg:1990rz,Weinberg:1991um,Ordonez:1992xp,Ordonez:1993tn}). To guarantee the renormalizability of the theory, the singular behavior of the OPE requires the promotion of additional contact interactions to leading order 
(\cite{Nogga:2005hy}).

For external perturbations, such as electromagnetic or weak currents, time-reversal violating interactions or
LNV interactions, one can similarly identify irreducible contributions, that admit an expansion in $\epsilon_\chi$.
The schematic calculation of $\Delta L = 2$ nuclear amplitudes is shown in Fig. \ref{fig:NN1}. 
The $\Delta L=2$ interaction is mediated by a $nn \rightarrow pp ee$ $0\nu\beta\beta$ transition operator, indicated by a green blob, which is built using the LNV interactions discussed in Sec.~\ref{sec:matchtochi}. Before and after the $\Delta L = 2$ interaction, the incoming and outgoing nucleons can rescatter by interacting an arbitrary number of times via the strong interaction potential. In the case of light Majorana exchange, the $0\nu\beta\beta$ transition operator, or ``neutrino potential'' $V_{\nu}$, is given at leading order by the four diagrams in the second line of Fig. \ref{fig:NN1}. Three of them are long distance, with  neutrinos and electrons coupling to nucleons and pions via the weak current.
The last diagram encodes the contribution of high-momentum neutrino exchanges, not resolved in $\chi$EFT. As we will discuss, this diagram is naively subleading, but it is needed to make the calculation independent of arbitrary regulators.

Ideally, for any LNV mechanism, the derivation of the transition operator and the calculation of NMEs in $\chi$EFT would follow the standard recipe:
\begin{itemize}
    \item[1.] identify the irreducible diagrams contributing to $0\nu\beta\beta$ at a given order in $\epsilon_\chi$ and derive the $0\nu\beta\beta$ transition operator;
    \item[2.] using the chiral potential $V_\chi$ at the same order, check the self-consistency of $0\nu\beta\beta$ amplitudes in simple few-nucleon systems;
    \item[3.] adjust the power counting of contact interactions needed to absorb eventual regulator dependence;
    \item[4.] calculate the NMEs for realistic $0\nu\beta\beta$ candidates and exploit the expansion in $\epsilon_\chi$ to estimate the theoretical error.  
\end{itemize}
The actual status of $\chi$EFT calculations is a bit murkier, as it is not clear whether the LO interaction in renormalized $\chi$EFT provides a good starting point for perturbation theory (\cite{Yang:2021vxa,Hammer:2019poc}), so that
interactions that are not fully renormalizable are used  and observables are not expanded in $\epsilon_\chi$, but computed iterating also subleading potentials.  
In the rest of this Section, we will review the construction of the $0\nu\beta\beta$ transition operator for standard and non-standard mechanisms, with particular focus on the issue of renormalization. 

\subsection{Light Majorana neutrino exchange, short-distance effects and renormalization.}\label{sec:LOrenorm}

By applying the power counting rules of $\chi$EFT, one can identify the LO neutrino potential as
\begin{eqnarray}
V^{\rm LO}_{\nu}(\vec q\,) = V_{\nu L}(\vec q\,) + V_{\nu S}(\vec q\,) = \frac{1}{\vec{q}^{\, 2}} 
\left[
1- \frac{2g_A^2}{3} \boldsigma^{(1)} \cdot \boldsigma^{(2)} 
\left(1 + \frac{m_\pi^4}{2(\vec{q}^2 + m_\pi^2)^2}\right)  
- \frac{g_A^2 }{3} S^{(12)} \left(1 - \frac{m_\pi^4}{(\vec{q}^2 + m_\pi^2)^2}
\right)
\right] - 2 g^{\rm NN}_\nu\,,
 \label{eq:Vnu0}
\end{eqnarray}
where $\vec q$ is the momentum of the exchanged neutrino and we have defined the tensor operator 
\begin{equation}
    \label{spintensor}
S^{(12)} =  \boldsigma^{(1)} \cdot \boldsigma^{(2)} - 3\, \boldsigma^{(1)} \cdot \hat {{\bf q}}\,\boldsigma^{(2)} \cdot \hat  {\bf q}\,.
\end{equation}
The first three diagrams in the second line of Fig. \ref{fig:NN1} induce a well-known long-range Coulomb-like component, $V_{\nu L}$, with additional pion-range contributions arising from the  
induced pseudoscalar form factor (\cite{Simkovic:1999re}).
The last diagram yields a short-range component, $V_{\nu S}$, parameterized by the LEC $g_\nu^{\rm NN}$, defined in Eq.~\eqref{gnuNN}. By NDA, $g_{\nu}^{\text{NN}} =\mathcal O(\Lambda_\chi^{-2})$, so that this term could be neglected at LO. Before dropping this term, one should however make sure that $0\nu\beta\beta$ observables are well defined.

The full $nn \rightarrow p p e^- e^-$ LNV scattering amplitude sketched in Fig. \ref{fig:NN1}
can be written as
the matrix element of $V_\nu$ between scattering states:
\begin{equation}\label{eq:Mnu}
 \mathcal M_\nu(E,E^\prime) = - 2 G_F^2 V_{ud}^2 m_{\beta\beta} \, \langle \Psi_{pp}(E^\prime) | V_\nu | \Psi_{nn}(E) \rangle\times ( \bar e_L C \, \bar e_L^T)\,.
\end{equation}
Here $\langle \psi_{pp}(E^\prime)|$
and $|\psi_{nn}(E)  \rangle$
are solutions of the Schr\"odinger equation for a given strong nucleon-nucleon potential. From now on we define the hadronic amplitude 
\begin{equation}\label{eq:Anu}
 \mathcal A_\nu(E,E^\prime) =  \langle \Psi_{pp}(E^\prime) | V_\nu | \Psi_{nn}(E) \rangle\,.
\end{equation}
Nuclear matrix elements for realistic $0\nu\beta\beta$ candidates are defined in the same way, with the scattering wavefunctions replaced by the bound state wavefunctions of the nuclei of interest.
While practically impossible to observe, the scattering amplitude \eqref{eq:Mnu} is simple to calculate and allows one to check the consistency of the LO neutrino potential.   
As illustrated in Fig. \ref{fig:NN1}, the LO strong interaction nuclear potential has a $S$-wave short-range component, with, in particular, a $^1S_0$ coupling  $C_{^1S_0}$ (\cite{Weinberg:1991um}).
Not long after Weinberg's proposal for the construction of chiral forces,
it was realized that the presence of LO short-range interactions and the singular behavior of the OPE potential caused observables computed in WPC to depend on the UV regulators that are introduced in intermediate steps of the calculation. Unlike calculations in perturbative quantum field theory, this dependence is only seen numerically but it is equally problematic. In WPC there are no counterterms at the same order in the theory that can absorb the regulator dependence (\cite{Kaplan:1996xu,Nogga:2005hy}). Thus, internal consistency requires the promotion of certain classes of short-range operators. We refer to Refs. (\cite{Hammer:2019poc,vanKolck:2020llt}) for excellent reviews of the renormalization of chiral EFT, while counter arguments to this point of view are presented in Refs.  (\cite{Epelbaum:2018zli,Epelbaum:2020maf}). 
Electroweak observables with external currents can suffer from a similar cut-off dependence (\cite{PavonValderrama:2014zeq}). This implies that NDA  power counting for external currents can be misleading, and needs to be checked with explicit calculations.

\begin{figure}
\includegraphics[width=.45\textwidth]{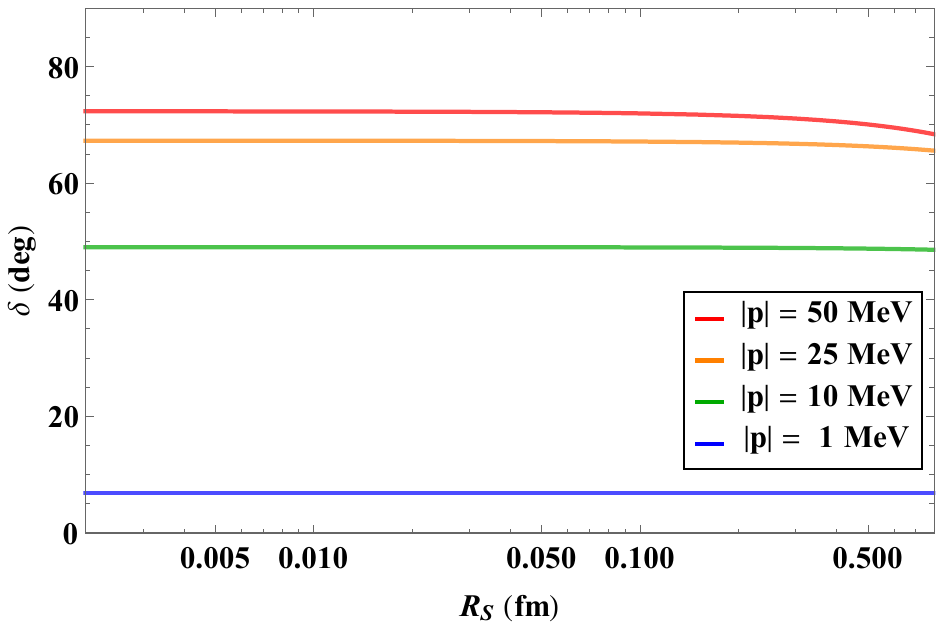}
\hfill
\includegraphics[width=.45\textwidth]{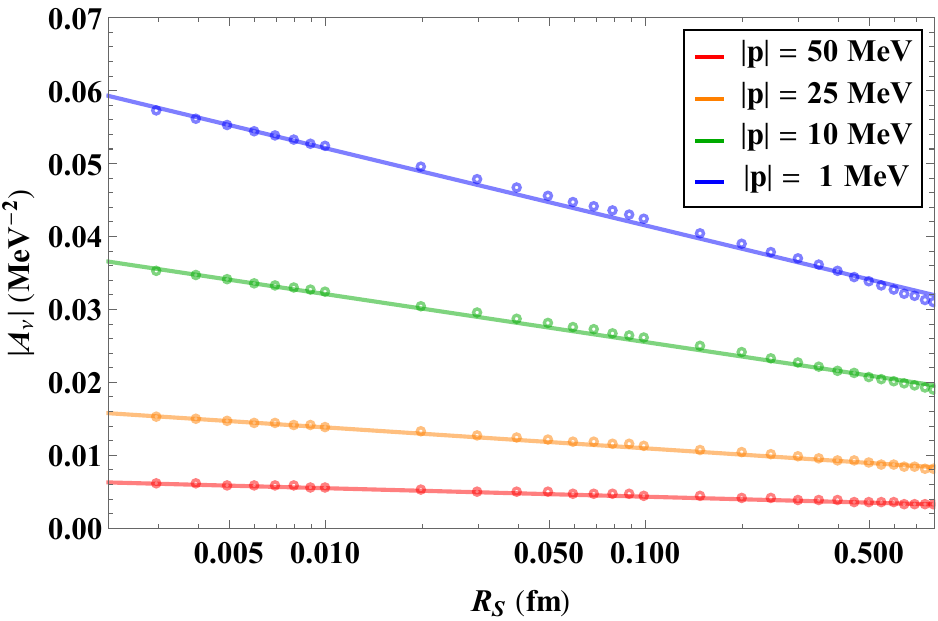}	
\caption{The left panel shows the phase shifts in the $^1S_0$ channel for 
several momenta $|\vec p|$
as functions of the cutoff, $R_S$. The right panel shows the 
$0\nu\beta\beta$ amplitude of Eq.\ \eqref{eq:Anu}, calculated only with the long-range potential $V_{\nu L}$.
The dots result from explicitly evaluating 
Eq. \eqref{eq:Anu}, while the straight lines are due to a fit of the form 
$\mathcal A_\nu = a+b\ln R_S$. Figure taken from Ref.~(\cite{Cirigliano:2019vdj}).
}
\label{fig:sec2plots}
\end{figure}

The initial- and final-state wavefunctions are obtained by solving 
the Lippmann-Schwinger or Schr{\"o}dinger equation involving the strong $N\!N$ potential at LO in $\chi$EFT, for given $E$ and $E^\prime$. For simplicity, we assume the electrons to be at rest so that $E' = E + 2(m_n-m_p - m_e)$ and the amplitude only depends on $E$.  
Because of the short-range pieces in the potential, the solution of the Schr{\"o}dinger equation necessitates the introduction of an ultraviolet regulator. Here we will use a 
coordinate-space cutoff $R_S$, defined, for example, in Ref. (\cite{Piarulli:2016vel}), but the same conclusions apply to other regulators (\cite{Cirigliano:2019vdj}). For each choice of $R_S$, the 
coupling
$C_{^1S_0}(R_S)$ is chosen to reproduce the ${}^1S_0$ scattering length.
After fixing $C_{^1S_0}(R_S)$, one can compute the ${}^1S_0$ phase shifts at other energies as a function of $R_S$. As shown in the left panel of 
Fig.~\ref{fig:sec2plots},  these observables become independent of
the cut-off, for small enough values of $R_S$,
$R_S \sim 0.2$ fm, implying that the $N\!N$
interaction is properly renormalized.

Having obtained the wavefunctions $\Psi_{nn}$ and $\Psi_{pp}$, 
we can then compute $\mathcal A_\nu$, 
which depends on the nucleon axial coupling $g_A$, the $^1S_0$ scattering lengths, via $C_{^1S_0}(R_S)$, and the neutrino Majorana mass, $m_{\beta\beta}$. Since the LNV cross section  for the process $nn \rightarrow pp e^- e^-$
is proportional to $|\mathcal A_\nu(E)|^2$, $\mathcal A_\nu$ needs to be independent of the regulator $R_S$.
$\mathcal A_\nu(E)$ computed with only the long-range potential $V_{\nu L}$ is shown as a function of the 
regulator $R_S$ in the right panel of  Fig.~\ref{fig:sec2plots}. 
The amplitude is clearly not regulator independent. At small $R_S$, 
it shows a logarithmic dependence on $R_S$, as expected  from the behavior of the wavefunctions at small $r$ (\cite{Cirigliano:2019vdj}),
while at larger $R_S$, power corrections induce a 
deviation from this simple behavior.
In an EFT setting an observable that depends on the regulator simply
indicates that there exists a counterterm with a corresponding LEC that absorbs
the divergence. In the context of $0\nu\beta\beta$ the counterterm is provided 
by the short-range  $nn \rightarrow pp$ interaction $g_\nu^{\rm NN}$ in Eq. \eqref{eq:Vnu0}. 
The existence of such short-range interactions, induced by the exchange of hard Majorana neutrinos, is expected in $\chi$EFT.   
In WPC,
such an interaction 
appears at N$^2$LO (\cite{Cirigliano:2017djv}).
Renormalization, however, requires its promotion to LO.
This is in agreement with what was already anticipated on general grounds in 
Ref.~(\cite{PavonValderrama:2014zeq}) for other weak currents acting in the $^1S_0$ 
channel.
The LEC $g^{\rm NN}_\nu(R_S)$ 
can be tuned in such a way
as to make $\mathcal A_\nu(E)$ regulator independent.   
A similar analysis can be performed in the remaining partial waves. 
Ref. (\cite{Cirigliano:2019vdj}) showed that, after the renormalization of the strong interactions, which is non trivial in the $^3P_0$ and $^3P_2-^3F_2$ channels, no LO LNV counterterm is required in $P$ and higher waves.

The analysis of the cut-off independence of the LO amplitude has been critiqued by, for example, Ref. (\cite{Epelbaum:2018zli,Epelbaum:2020maf}), which take the viewpoint that cut-offs should not be taken beyond the chiral EFT breakdown scale. We take a pragmatic point of view in which the renormalization-group arguments discussed in this section are used as a diagnostic tool to find out if all relevant pieces of the neutrino potential are included. At this point, the task is then to determine the relative impact of the short-distance contribution $g_\nu^{\rm NN}$. Because existing determinations, reviewed in Sec. \ref{Sec:parameters}, find that the contact term gives large corrections to the amplitude, this justifies \textit{a posteriori} its inclusion in the LO potential. In addition, the same renormalization group arguments have been performed for electromagnetic corrections to the nucleon-nucleon potential. In this case, fits to data show that certain nucleon-nucleon operators must be promoted over NDA expectations (\cite{Cirigliano:2019vdj}). 

More recently it has been argued that a relativistic treatment of the nucleon propagator softens the UV behavior of scattering amplitudes and makes $g_{\nu}^{\text{NN}}$ unnecessary at LO (\cite{Yang:2023ynp,Yang:2025tdw}). 
In these calculations, the nucleon mass acts as a UV regulator and it is thus not surprising that logarithms of the cut-off are replaced by logarithms of the nucleon mass, hiding the divergence. This fact does not resolve the issue that $\mathcal A_\nu$ is logarithmically sensitive to UV physics, and to all possible contributions arising from physics between the pion and nucleon masses which is not explicitly accounted for in $\chi$EFT. This can be seen by the fact that different forms of the relativistic nucleon propagator, which are all equivalent at low-energy, yield values of $\mathcal A_\nu$ that differ by finite amounts. It might coincidentally happen that a specific choice of propagator results in a small LEC, 
and the analysis of isospin breaking in Ref. (\cite{Yang:2025tdw})  points to this interesting possibility. Nonetheless, the inclusion of a LO LEC is more consistent from the EFT point of view, and first principle calculations of $\mathcal A_\nu$ will settle its actual size. In practice many-body $0\nu\beta\beta$ calculations use a non-relativistic framework and thus require the inclusion of the contact term, although relativistic nuclear calculations have recently appeared for the first time in Ref.~(\cite{Wang:2026kje}).

\subsubsection{Higher-order corrections to the neutrino potential }\label{HigherOrder}

\begin{figure}
\includegraphics[width=0.9\textwidth]{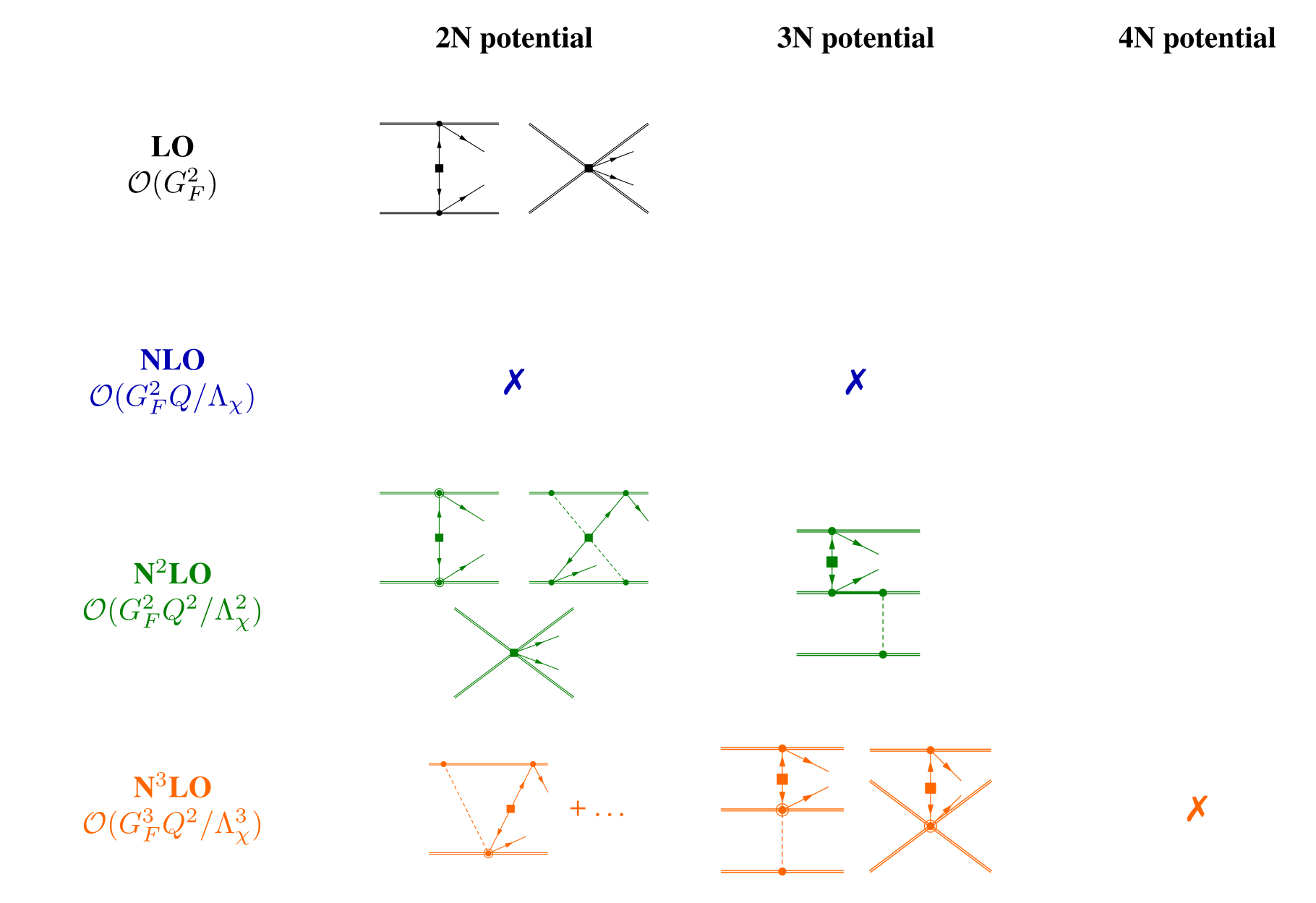}\caption{Contributions to the neutrino potential. The LO and NLO entries take into account the requirements of renormalization.  The remaining entries are based on WPC, and need to be explicitly checked. Figure inspired by the analogous figure for the strong interaction potential in Ref. (\cite{Machleidt:2011zz}).}\label{fig:expansion}
\end{figure}

One of main advantages of the  $\chi$EFT approach is that it is possible to systematically compute higher-order corrections to the potential. Fig. \ref{fig:expansion} schematically illustrates the organization of the neutrino potential at subleading orders, which parallels the organization of the nuclear force (\cite{Machleidt:2011zz}).
Ref. (\cite{Cirigliano:2019vdj})
explicitly checked that no corrections arise at $\mathcal O(\epsilon_
\chi)$.
At $\mathcal O(\epsilon_\chi^2)$ one finds several corrections,
arising, for example, from the single nucleon axial and vector form factors (\cite{Simkovic:1999re,Menendez:2008jp,Barea:2009zza,Engel:2016xgb}), 
from pion-neutrino loops (\cite{Cirigliano:2017tvr,Wang:2018htk}) and from new short-distance couplings (\cite{Cirigliano:2017tvr,Cirigliano:2019vdj}).
The pion-neutrino loops present some interesting features.
The diagrams are both UV and infrared (IR) divergent. 
The UV divergences are absorbed by the counterterm  $g_\nu^{\pi\pi}$, introduced in Eq. \eqref{Lpipishort2}, by the nucleon-nucleon counterterm $g_\nu^{\rm NN}$, and by a pion-nucleon-electron coupling $g_\nu^{\pi \rm N}$.
The IR divergence is canceled by long-range neutrino exchanges in the low-energy EFT obtained after integrating out potential modes. The pion-neutrino loop potential thus depends on a ``ultra soft'' subtraction scale $\mu_{\text{usoft}}$. As we will discuss below, the $\mu_{\text{usoft}}$ dependence cancels once ultrasoft neutrino exchange between nuclei are included. 
At N$^3$LO, additional pion-neutrino loops appear (\cite{Wang:2018htk}). They are proportional to the same LECs that appear in the two-body axial current and thus they could be numerically larger than their power counting expectation. A complete calculation of these diagrams has not been done yet.
At N$^2$LO and N$^3$LO in WPC, one has finally to consider three-nucleon contributions. These have been constructed in Refs. (\cite{Menendez:2011qq,Chambers-Wall:2025zfw}). Their contribution in light nuclei is small. A full investigation in heavy nuclei and the connection to the issue of the ``quenching'' of the axial coupling have to be performed (\cite{Menendez:2011qq,Wang:2018htk}).

Being (nearly) a massless field, the neutrino can never fully be integrated out of the theory. After collecting the contributions of potential modes into $V_\nu$, nuclei can still exchange ultrasoft neutrinos, i.e. neutrinos with momentum of order of the reaction $\mathcal Q$ value, between them. 
The ultrasoft contribution to the nuclear matrix elements, $T_{\rm usoft}$, arises from double insertions of the weak interaction, with the exchange of neutrinos with 
four-momenta scaling as $k^0 \sim |\vec{k}| \ll k_F$.  
At these momenta, the neutrino sees not the individual nucleons, but rather the whole system, and $T_{\rm usoft}$ can be written as
\begin{equation}
T_{\rm usoft} =  -\frac{T_{\rm lept}}{4}  \  \sum_n \   \int  \frac{d^{d-1}k}{(2 \pi)^{d-1}} 
\frac{1}{|\vec{k}|}  \, \left[
\frac{\langle f | J_\mu | n\rangle \langle n | J^\mu | i \rangle  }{|\vec{k}|   + E_2 + E_n - E_i - i \eta}  + 
\frac{\langle f | J_\mu | n\rangle \langle n | J^\mu | i \rangle  }{|\vec{k}|   + E_1 + E_n - E_i - i \eta}  
\right]~.
\label{eq:Tusoft1}
\end{equation}
Here   $J_\mu \equiv V_\mu (\vec{x} =0)  - A_\mu (\vec{x}=0)
=  \sum_i  \, \tau^{(i)+}  \,  (\delta_{\mu 0} - g_A  \delta_{\mu k} \sigma^{(i)}_k) \, \delta^{(3)}  (\vec{x}_i)$
is the lowest-order nuclear weak current and 
$| n \rangle $ represent a complete set of nuclear states 
with three-momentum $\pm \vec{k} + (1/2) (\vec{p}_i + \vec{p}_f)$ (the $\pm$ refer 
to the first and second term in  Eq.~\eqref{eq:Tusoft1}, respectively).   
The current $J_\mu$ 
causes the $0^+$ even-even initial and final states
to transition to states 
$|n \rangle $ that span the set of 
eigenstates of the intermediate odd-odd nucleus.
In the ultrasoft regime, the dependence of $\langle f | J_\mu | n\rangle \langle n | J^\mu | i \rangle$  on the neutrino three-momentum $\vec{k}$  can be dropped,   noting  that retaining  finite momentum terms would induce contributions suppressed by  powers of $E_{1,2} + E_n - E_i$.
Evaluating the loop integral in dimensional regularization with $\overline{\rm MS}$ subtraction gives
\begin{equation}
T_{\rm usoft} (\mu_{\rm us}) =  T_{\rm lept}   \times \frac{1}{8 \pi^2}   \ 
\sum_n    \langle f | J_\mu | n\rangle \langle n | J^\mu | i \rangle  
\   \Bigg\{  
  (E_2   + E_n  - E_i)     \left(  \log \frac{\mu_{\rm us}}{ 2( E_2 + E_n - E_i)}    + 1 \right)
+ (E_1   + E_n  - E_i)     \left(  \log \frac{\mu_{\rm us}}{ 2( E_1 + E_n - E_i)}    + 1 \right)
\Bigg\} ~.
\label{eq:Tusoft}
\end{equation}
By using the completeness relation for the eigenstates of the strong Hamiltonian, it is possible to write 
the term proportional to $\log \mu_{\rm us}$ in  Eq. \eqref{eq:Tusoft}  as the matrix element of a double commutator of the Hamiltonian and two weak currents (\cite{Cirigliano:2017djv,Pineda:1997ie}).
Using  
the lowest order  chiral potential in $H_0$, one can then verify that Eq. \eqref{eq:Tusoft} leads to exactly the correct form to cancel the $\log \mu_{\rm us}$ dependence of the potential.

The ultrasoft contributions that appear in Eq. 
\eqref{eq:Tusoft} are nothing but the $\chi$EFT manifestation of the ``closure corrections'' that have a long history in the $0\nu\beta\beta$ literature, as we will discuss in Sec.~\ref{Sec:NMEs}. The $\chi$EFT analysis has two important messages. First of all, these corrections are expected to be small, as they scale as
\begin{equation}\label{usoftscaling}
 \frac{T_{\rm usoft}}{T_0} \sim \frac{E_{1,\,2} + E_n - E_i }{4 \pi k_F} \sim \epsilon_\chi^2.
\end{equation}
Secondly, at the same order of the closure corrections one should include the N$^2$LO contributions to the neutrino potential, as the dependence on the separation between usoft and potential modes  cancel in these two contributions. 

\subsection{The transition operator for non-standard mechanisms}

\begin{figure}
\includegraphics[width=\textwidth]{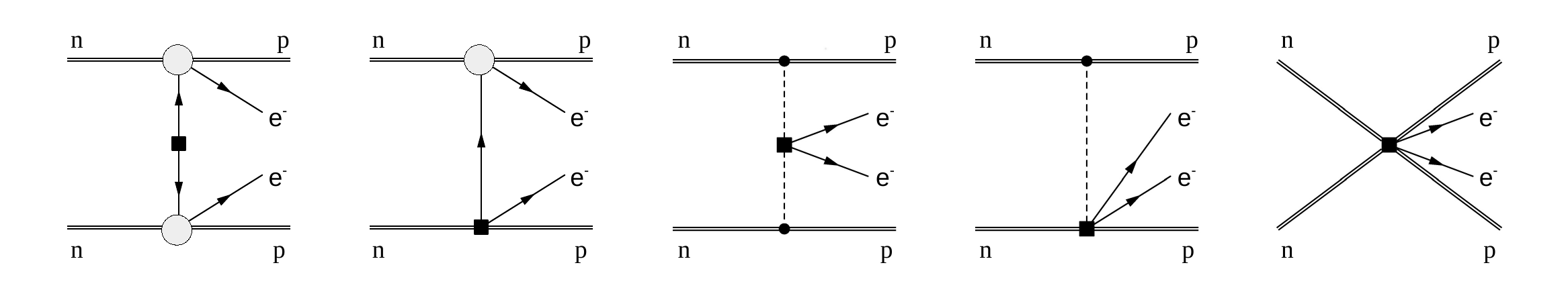} 
\caption{Subset of diagrams contributing to the $0\nu\beta\beta$ transition operator from dimension-5, -7 and -9 sources of LNV, and/or from light sterile neutrinos. Double, dashed and plain lines denote nucleons, pions and leptons, respectively. A square denotes a LNV source, the active or sterile Majorana mass (first diagram), dimension-6 LEFT operators (second diagram) or dimension-9 LEFT operators.
Dotted vertices denote SM interactions. The gray blob in the first diagram signifies the possibility of inserting non-standard SMEFT currents in the nucleon-lepton interaction. }\label{fig:nonstandard}
\end{figure}

The basic rules used for constructing the neutrino potential induced by light Majorana neutrinos can be followed for non-standard mechanisms, including the exchange of light right-handed neutrinos or the contribution of new dimension-7 and dimension-9 LNV sources.
A comprehensive survey of the LO $0\nu\beta\beta$ transition operators induced by these mechanisms is given in Refs. (\cite{Dekens:2020ttz,Cirigliano:2018yza,Deppisch:2020ztt}). Here we limit ourselves to showing some representative diagrams in Fig.~\ref{fig:nonstandard}.
This figure illustrates a few possibilities. 
In the first diagram, LNV arises from the active or sterile neutrino Majorana mass. 
In the presence of heavy new physics, the lepton-nucleon interactions can be modified by LNC dimension-6 operators, denoted by the gray blobs in Fig. \ref{fig:nonstandard}. The second possibility is that LNV is encoded in the nucleon-lepton charged-current interaction. This is the case for most of the dimension-7 SMEFT and $\nu$SMEFT operators. The leading contribution to the $0\nu\beta\beta$ operator then is still mediated by neutrino exchange, but it is not proportional to the neutrino mass. The neutrino is emitted by a nucleon via a LNV current and then reabsorbed via a SM or SMEFT LNC current. Finally, heavy new physics can induce local dimension-9 four-quark two-electron operators. In this case the $0\nu\beta\beta$ transition operator typically has a pion-range and a short-range component. 
For illustration, the scalar dimension-9 operators with left-handed leptons, $C^{(9)}_{iL}$ given in Eq.~\eqref{eq:Lag9}, induce the potential
\begin{eqnarray}
    \label{scalar}
V_{9}(\vec q\, ) &\propto&  \tau^{(1) +} \tau^{(2) + } \, g_A^2 \,  \frac{4 G_F^2}{v} \, 
\left[ -  
    \left(  \, \boldsigma^{(1)} \cdot \boldsigma^{(2)}-  \, S^{(12)}  \right) \left( \frac{C^{(9)}_{\pi \pi\,\rm L}}{6}   \frac{\vec q^{\, 2}}{(\vec q^{\,2} + m_\pi^2)^2}  -  \frac{ C^{(9)}_{\pi N\,\rm L}}{3} \frac{\vec q^{\, 2}}{\vec q^{\,2} + m_\pi^2} \right)
+ \frac{2}{g_A^2} C_{NN\, \rm L}^{(9)}  \right] + \ldots\, \,. 
\end{eqnarray}
Here the combinations $C^{(9)}_{\pi\pi,\, \pi N,\, NN}$ of scalar couplings are defined as 
\begin{eqnarray}
C^{(9)}_{\pi \pi\, \rm L} & = &  g^{\pi\pi}_{2} \left(C_{\rm 2L}^{(9)} + C_{\rm 2L}^{(9)\, \prime}\right) +    g^{\pi\pi}_{3}\left(C_{\rm 3L}^{(9)} + C_{\rm 3L}^{(9)\, \prime}\right) 
- g^{\pi\pi}_{4} C^{(9)}_{\rm 4L} -  g^{\pi\pi}_{5} C^{(9)}_{\rm 5L}    - \frac{5}{3} g^{\pi\pi}_{1} m_\pi^2  \left(C_{\rm 1L}^{(9)} + C_{\rm 1L}^{(9)\, \prime}\right)\,, \nonumber \\
C^{(9)}_{\pi N\, \rm L} &=& \left(g_{1}^{\pi N} - \frac{5}{6}g^{\pi\pi}_{1}  \right)  \left(C_{\rm 1L}^{(9)} + C_{\rm 1L}^{(9)\, \prime}\right)\,, \nonumber \\
C_{NN\, \rm L }^{(9)} &=&   g_{1}^{NN}\, \left(C_{\rm 1L}^{(9)} + C_{\rm 1L}^{(9)\, \prime}\right) +   g_{2}^{NN} \, \left(C_{\rm 2L}^{(9)} + C_{\rm 2L}^{(9)\, \prime}\right)  + g_{3}^{NN} \left(C_{\rm 3L}^{(9)} + C_{\rm 3L}^{(9)\prime}\right)   +   g_{4}^{NN} C_{\rm 4L}^{(9)} +  g_{5}^{NN} C_{\rm 5L}^{(9)}  \,.
\end{eqnarray}
In the case of $C^{(9)}_{1\rm L}$, the three contributions in Eq. \eqref{scalar} are expected to be of the same size (\cite{Prezeau:2003xn}). In the case of $C^{(9)}_{2\rm L}$-$C^{(9)}_{5\rm L}$, in WPC the $\pi\pi$ couplings would be leading, leaving only the term proportional to $C^{(9)}_{\pi\pi\, \rm L}$. However, it is easy to see that for large $\vec q^{\, 2}$ this term behaves as $1/\vec q^{\,2}$, leading to the same UV divergence as for light Majorana exchange. The short-range component proportional to $C^{(9)}_{NN\, \rm L}$ is therefore always required.

\subsection{Summary}

Notwithstanding the large number of possible LNV SMEFT operators, at LO in $\chi$EFT all mechanisms depend on a limited number of two-body transition operators, with Coulomb, pion- or short-range (\cite{Dekens:2020ttz,Cirigliano:2018yza}). All operators 
involve two isospin raising matrices $\tau^{+}$, while they can have Fermi ($F$), Gamow-Teller ($GT$) and tensor ($T$) spin components. 
The long- and pion-range operators can be expressed in terms of the momentum-space potentials
\begin{equation}\label{eq:Vlong}
    V_F(q^2,m_i) = \sum_{j\neq k} \tau^{+ (j)} \tau^{+ (k)} \frac{h_{F}(q^2)}{{q^2} + m_i^2}, \qquad
        V^{ab}_{GT}(q^2,m_i) = \sum_{j\neq k} \tau^{+ (j)} \tau^{+ (k)} \boldsymbol{\sigma}^{(j)} \cdot \boldsymbol{\sigma}^{(k)}  \frac{h^{ab}_{GT}(q^2)}{{q^2} + m_i^2}, \qquad         V^{ab}_{T}(q^2,m_i) = \sum_{j\neq k} \tau^{+ (j)} \tau^{+ (k)} S^{(jk)}  \frac{h^{ab}_{T}({q^2})}{ q^2 + m_i^2}, 
\end{equation}
where here we denote $q^2 = {\bf q}^2$.
$m_i$ is the mass of the exchanged neutrino, which can be set to zero for active neutrinos.
The short-range operators have a similar structure, without the neutrino propagator
\begin{equation}\label{eq:Vshort}
    V_{F, sd}(q^2) = \sum_{j\neq k} \tau^{+ (j)} \tau^{+ (k)}\, h_{F}(q^2), \qquad
        V^{ab}_{GT, sd}(q^2) = \sum_{j\neq k} \tau^{+ (j)} \tau^{+ (k)} \boldsymbol{\sigma}^{(j)} \cdot \boldsymbol{\sigma}^{(k)} \, {h^{ab}_{GT}(q^2)}, \qquad         V^{ab}_{T, sd}(q^2) = \sum_{j\neq k} \tau^{+ (j)} \tau^{+ (k)} S^{(jk)} \, {h^{ab}_{T}({q^2})}. 
\end{equation}
For the GT and T operators, the indices $ab$ can take the values $AA$, $AP$, $PP$ and $MM$, specified by the functions
\begin{align}\label{smff}
h_F(q^2) &= 1\,,\quad
h^{AA}_{GT}(q^2) = 1\,, \quad \, h_{GT}^{AP}(q^2) = -h_T^{AP}(q^2) = -\frac{2}{3} \frac{q^2}{q^2 + m_\pi^2}\,, \quad h_{GT}^{PP}( q^2) = -h_T^{PP}(q^2) = \frac{1}{3}\frac{q^4}{(q^2 + m_\pi^2)^2}\,, \\ 
h^{MM}_{GT}(q^2) &= 2 h_T^{MM}(q^2)= \frac{ g_M^2 q^2}{6 g^2_A m_N^2}.\,\label{smff2}
\end{align}
In the case of short-distance operators, at LO in $\chi$EFT Ref.~(\cite{Cirigliano:2018yza}) did not find contributions from the Gamow-Teller $MM$  and tensor $AA$ and $MM$ components. 
The potentials in Eqs.~\eqref{eq:Vlong}
 and ~\eqref{eq:Vshort} contribute to the $0\nu\beta\beta$ half-life weighted by  combinations of LECs specific to the BSM mechanism. For example, the transition operator induced by the exchange of light Majorana neutrinos contains $V_F(q^2,0)$, $V_{GT}^{AA, AP, PP, MM}(q^2,0)$, $V_T^{AP, PP, MM}(q^2,0)$ and the short-distance potential $V_{F, sd}$, where the weak-magnetism terms are formally of N$^2$LO but are kept because they are enhanced by the large isovector magnetic moment of the nucleon (\cite{Cirigliano:2017djv}).
The long-range pieces are accompanied by powers of $g^2_V\approx 1$ or $g_A^2$, while the short-range piece is multiplied by the LEC $g_{\nu}^{NN}$. Similarly,
Eq.~\eqref{scalar} can be re-expressed in terms of $V^{AA, AP, PP}_{GT, sd}$, weighted by combinations of the LECs $C^{(9)}_{\pi\pi\, \text{L}}$, $C^{(9)}_{\pi N\, \text{L}}$ and $C^{(9)}_{NN\, \text{L}}$. 
Eqs.~\eqref{eq:Vlong}
 and ~\eqref{eq:Vshort} define 15 operators, whose NMEs are sufficient to describe a large class of BSM mechanisms. The set is actually over-complete, as, for example, Fierz identities relate $V_{F, sd}$ and  
$V^{AA}_{GT, sd}$, while $V_{GT}^{MM}$ can be re-expressed in terms of $V^{AA}_{GT, sd}$. These relations can provide a  useful check on the results of nuclear many-body methods. 
In Sec.~\ref{Sec:NMEs} we will discuss the status and prospects for the calculation of the nuclear matrix elements of the $0\nu\beta\beta$ transition operators in Eqs.~\eqref{eq:Vlong} and \eqref{eq:Vshort}, while we devote Sec.~\ref{Sec:parameters} to review the determination of the LECs that accompany  these operators.

\section{Determination of LNV nucleon-nucleon couplings}\label{Sec:parameters}

The discussion in the previous section makes it clear that in order to interpret experimental data on $0\nu\beta\beta$ decay, we must determine the contributions from short-distance $nn \rightarrow pp e^- e^-$ couplings.
This is true even in the case of light Majorana neutrino exchanges, due to the enhanced sensitivity to short-distance physics caused by the nuclear interaction.   
We will review here some work on the estimate of the coupling
$g^{\rm NN}_\nu$, which appears at LO in the standard mechanism.  It is first of all important to remember that  $g^{\rm NN}_\nu$ is only defined within a specific regularization scheme. That is, depending on the regulator applied in the solution of the few-body nuclear equations, the definition of short-distance contribution varies. As such, only the matrix element of the entire LO neutrino potential, $V^{\rm LO}_{\nu}$ in Eq.~\eqref{eq:Vnu0}, is a physical quantity. 
In principle, unknown LECs in $\chi$EFT are extracted by  fitting observables as a function of the applied regulator. Fitting to  
LNV data is at present impossible. Furthermore, even if there had been measured a nonzero $0\nu\beta\beta$ rate, we want to use this to infer the value of the neutrino Majorana mass. As such, theoretical methods must be developed to calculate, or at least estimate, the short-distance contributions. We discuss three recent proposals in the literature.

\subsection{Lattice QCD}

Lattice QCD offers the most direct avenue for the determination of $g_\nu^{\rm NN}$ and of other low-energy constants induced by  standard and non-standard LNV mechanisms with controlled theoretical uncertainties.
The importance of lattice QCD calculations in the meson, one-nucleon and two-nucleon sectors for $0\nu\beta\beta$ matrix elements has emerged relatively recently (\cite{Nicholson:2018mwc}), but has already developed into a rich research field, as reviewed in detail in Refs. 
(\cite{Drischler:2019xuo,Cirigliano:2020yhp}). 

As we already mentioned, great progress has been achieved in the calculation of LNV couplings in the meson sector, first of all with the extraction of the $\pi\pi$ couplings induced by dimension-9 SMEFT operators (\cite{Nicholson:2018mwc,Detmold:2022jwu,Boyle:2025vwt}),
and then with the calculation of the $\pi^+ \rightarrow \pi^- \ell^+ \ell^+$ amplitude induced by the exchange of  light Majorana neutrinos  (\cite{Feng:2018pdq,Tuo:2019bue,Detmold:2020jqv})
and sterile neutrinos (\cite{Tuo:2022hft}).
The next step in this program will be the calculation of nucleon-nucleon matrix elements. 
The extension of mesonic calculations of $0\nu\beta\beta$ matrix elements to the nucleon-nucleon case first of all necessitates the 
reliable calculation of the energy spectra for two nucleons in a box, which can then be translated into phase shifts via, for example, the formalism developed by L\"uscher  (\cite{Luscher:1985dn,Luscher:1986pf,Luscher:1990ux,Lellouch:2000pv}). Already in the case of purely strong interactions and even for large pion masses, this is a highly non-trivial problem. We refer to the discussion in Ref. (\cite{Drischler:2019xuo}), and the successive developments in Refs. (\cite{Amarasinghe:2021lqa,Horz:2020zvv,NPLQCD:2020lxg,Wagman:2021spu,Nicholson:2021zwi,BaryonScattering:2025ziz,Detmold:2026vjx}). 

The second problem is to develop a matching between Euclidean, finite volume correlation functions
that can be computed on the lattice and the physical infinite volume Minkowski scattering amplitudes needed to determine the $0\nu\beta\beta$ transition operator. 
While for hadron-hadron scattering and for one-to-two 
and two-to-two hadronic transitions mediated by a local current a 
general model-independent formalisms  exist (\cite{Lellouch:2000pv,Briceno:2014uqa,Briceno:2015csa,Briceno:2015tza}),
the case of light Majorana neutrino exchange involves two insertions of local currents at different space-time points,
convoluted with a neutrino propagator.
Due to the long-range nature of the light-neutrino propagation between nuclear states, the separation of short- and long-distance effects necessary to achieve a general model-independent mapping is obscured. 
While at the moment a model-independent formalism does not exist, the matching  can be developed within an  EFT. 
Following similar developments for two-neutrino $\beta\beta$ decay matrix elements (\cite{Shanahan:2017bgi,Tiburzi:2017iux,Davoudi:2020xdv}),
Ref. (\cite{Davoudi:2020gxs}) developed the formalism for matching at leading-order in pionless EFT, providing the path to constraining $g_\nu^{\rm NN}$.
In particular, Ref. (\cite{Davoudi:2020gxs})  
pointed out that potentially dangerous  on-shell intermediate states with energy lower than the initial 
or final state energy do not contribute to the
$nn \to pp$ process at accessible volumes in future LQCD calculations, provided that the neutrino propagation is properly regulated in the infrared.
In a subsequent work (\cite{Davoudi:2021noh}), the same authors carried out an analysis of the sensitivity of lattice QCD calculations to $g_{\nu}^{\rm NN}$,
concluding that future LQCD computations of the $nn \to pp$ matrix element at physical values of the quark masses need to reach  about 10$\%$ total uncertainty to provide a first-principle determination of  $g_\nu^{\rm NN}$ LEC with smaller uncertainties compared to other existing approaches~(\cite{Cirigliano:2020dmx,Cirigliano:2021qko}), which we will review in Section \ref{Cottingham}. While ambitious, such an accuracy goal is attainable with the dedication of appropriate resources
(\cite{Cirigliano:2022oqy}). 

The nucleon-nucleon LECs $g_{i}^{\rm NN}$, with $i = 1, \ldots, 5$, also appear at LO in the case of short-range dimension-9 operators. In this case, several of the complications introduced by light neutrino propagation are avoided and it is likely that at least preliminary results at heavy quark masses will appear on a shorter time scale (\cite{Cirigliano:2022oqy}). These results will be important to validate the power counting, and assess the reliability of widely-used factorization approximations.

\subsection{Connection to charge-independence breaking and large-$N_c$ arguments}\label{sec:CIB}

A second way to get at least a rough idea of the size of 
$g_{\nu}^{\rm NN}$ is to exploit a relation between the $0\nu\beta\beta$ transition operator and electromagnetic operators that capture the exchange of hard virtual photons, and induce short-range corrections to the charge-independence-breaking (CIB) potential. 
These relations hold because the component of the neutrino propagator linear in $m_{\beta\beta}$ is identical to the photon propagator  in Feynman gauge, and because the interaction of quarks with the leptons is mediated by vector and axial currents. 
Exploiting isospin symmetry one can prove
that the CIB potential has a short-range component 
proportional to the sum of two LECs, $\mathcal C_1 + \mathcal C_2$ (\cite{Cirigliano:2019vdj}). Of these, $\mathcal C_1$ is directly related to $g_{\nu}^{\rm NN}$. Because of accidental cancellations in the anomalous dimension, 
the linear combination $\mathcal C_{1} - \mathcal C_2$ runs slowly.
Furthermore, 
Richardson and collaborators (\cite{Richardson:2021xiu}) examined the scaling of CIB interactions in the large $N_C$ limit of QCD, where $N_C$ denotes the number  of colors, finding 
\begin{eqnarray}
\frac{1}{2}(\mathcal C_1 + \mathcal C_2) = \mathcal O(N_C)\,,\qquad
\frac{1}{2}(\mathcal C_1 - \mathcal C_2) = \mathcal O(1)\,.
\end{eqnarray}
These two facts suggest that $\mathcal C_1 = \mathcal C_2 + \mathcal O(1/N_c)$ and would imply that the extraction of $(\mathcal C_1 + \mathcal C_2)/2 \simeq \mathcal C_1$ from CIB data can be used to obtain $\mathcal C_1 = g_{\nu}^{\rm NN}$ up to $\mathcal O(1/N_c)\simeq 30\%$ corrections.

\subsection{A generalization of the Cottingham Formula} \label{Cottingham}
The hadronic/nuclear part of the Majorana neutrino exchange amplitude is proportional to the two-nucleon matrix element of the time-ordered product of two weak currents, weighted by the massless neutrino propagator
\begin{equation}
{\cal A}_\nu  \propto  
\int \frac{d^4k}{(2\pi)^4} \frac{g_{\alpha \beta}}{k^2 + i \epsilon}  
\int d^4x\, e^{i k \cdot x} 
 \langle pp | 
T\{j_\text{w}^\alpha(x) j_\text{w}^\beta(0)\}
|nn \rangle\,.
\label{eq:M1}
\end{equation}
Very similar matrix elements appear for electromagnetic contributions to masses of hadrons. For instance, by replacing $\langle pp | 
T\{j_\text{w}^\alpha(x) j_\text{w}^\beta(0)\}|nn \rangle$  by $\langle N | 
T\{j_\text{em}^\alpha(x) j_\text{em}^\beta(0)\}
|N \rangle\,,$ where $N$ denotes a nucleon field, we find electromagnetic corrections to the nucleon mass. Cottingham identified a relation between this matrix element and the forward Compton amplitude $\gamma + N \rightarrow \gamma + N$ (\cite{Cottingham:1963zz}). Data on the latter, from electron-nucleon scattering, can now be related to isolate electromagnetic corrections to the proton-neutron mass difference. The same idea underlies the strategy of (\cite{Cirigliano:2021qko,Cirigliano:2020dmx,VanGoffrier:2024lmo}).

The first step towards determining the short-distance contributions is to rewrite the neutrino amplitude into an integral representation
\begin{equation}
{\cal A}_\nu   =
2\, \int \frac{d^4k}{(2 \pi)^4} 
\frac{    {\cal T} (k, p_i, p_f) 
 }{ k^2  + i \epsilon}\,, 
 \qquad
 {\cal T} (k, p_i, p_f)  \equiv
g^{\mu \nu}  T_{\mu \nu} (k, p_i, p_f) \,,
\label{eq:M}
\end{equation}
where
\begin{equation}
T_{\mu \nu} (k, p_i, p_f) = \langle pp (p_f) |  \int d^4 r  \, e^{i k \cdot r} \     T  \Big\{  J_\mu^L (r/2)   \ J_\nu^L(- r/2)  \Big\}\,| nn(p_i)\rangle,\qquad 
 J^L_\mu  =  \bar u_L \gamma_\mu d_L\,,
\label{eq:correlator}
\end{equation}
and $nn$ and $pp$ are taken as two-nucleon states in the ${}^1S_0$ channel. The $nn\rightarrow pp + ee$ amplitude becomes
\begin{equation}
\mathcal M_\nu = 4 G_F^2 V_{ud}^2 m_{\beta\beta}\,\bar u_L(p_{e1}) u_L^c (p_{e2})\times {\cal A}_\nu\,,
\end{equation}
where the spinors denote the outgoing electrons. From the integral representation it becomes clear that the  hadronic amplitude 
receives contributions from all neutrino virtualities $k^2$, ranging from the electroweak scale down to the low-energy scale of nuclear physics.  $ T_{\mu \nu} (k, p_i, p_f)$ can be interpreted as the generalized forward Compton amplitude 
\begin{equation}
n(p_1) \   n(p_2)  \ W^+ (k)  \ \to  \ p(p_1^\prime) \ p(p_2^\prime) \ W^- (k)  \,.
\end{equation}

The next step is to calculate the hadronic amplitude ${\cal A}_\nu$ in two theories: $\chi$PT and in the full Standard Model. In the first theory, contributions from virtualities $k^2 \geq \Lambda_\chi^2$ are captured by the short-distance LEC $g_\nu^{\rm NN}$, while in the full Standard Model (what is meant by this is explained below), these contributions are explicitly calculated. By matching these two calculations, it is then possible to extract $g_\nu^{\rm NN}$. Of course, the calculation in the full theory cannot be performed rigorously. However, it is possible to divide this calculation into three regimes, depending on the neutrino virtuality. We denote the Euclidean four-momentum squared by $k_E^2 \equiv (k^0)^2 + \vec{k}^2$, and introduce   hard  ($k_E^2 > \Lambda^2$), intermediate  ($\Lambda_\chi^2 < k_E^2 < \Lambda^2$), and low-energy 
($k_E^2 < \Lambda_\chi^2$) regions. These regions are  separated by  $\Lambda_\chi$ (the breakdown scale of the low-energy hadronic EFT)  and 
$\Lambda$ (scale  at which  perturbative QCD becomes reliable).

 The main idea is now that model-independent representations of the integrand in Eq.~\eqref{eq:M} can be constructed in the low- and high-energy regions. In the low-energy region, EFTs can be used (for instance pionless or chiral EFT) while in the high-energy regime we can use the operator product expansion. The complicated intermediate region is then anchored, because of the boundary conditions at the low- and high-energy regime, which reduces the model dependence of its contribution to the hadronic amplitude.

Given the non-relativistic nature of the process, the Euclidean four-momentum is not used as a matching variable. Instead, the $k^0$ integral is done analytically through contour integration. After performing the angular integral, the integral over $|\vec k|$ is then separated into a low- plus intermediate-momentum region and a high-momentum region
\begin{align}
{\cal A}_\nu^{\rm full}  &= 
 \int_0^\infty \,  d |\vec{k}|  \ a^{\rm full}  (|\vec{k}|) =    \int_0^{\Lambda} \,  d |\vec{k}|  \ a_< (|\vec{k}|) +   \int_{\Lambda}^\infty \,  d |\vec{k}|  \ a_> (|\vec{k}|) \equiv
 {\cal A}^< + { \cal A}^>\,.
\label{eq:Msplit}
\end{align}
This amplitude is then matched to the same amplitude obtained in chiral EFT
\begin{align}\label{match}
 {\cal A}^< + { \cal A}^> &= {\cal A}_\nu^{\chi {\rm EFT}}\,.
 \end{align}

\begin{figure}[t]
 \centering
 \includegraphics[width=\textwidth]{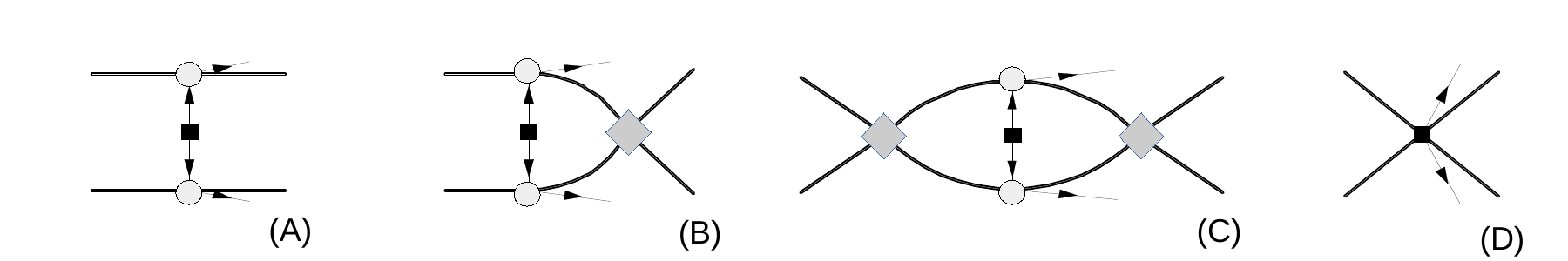}
 \caption{LO topologies for $0\nu\beta\beta$: the thick solid lines denote nucleons and the oriented ones 
 leptons (internal neutrino and  external electrons).  The squares denote LNV vertices. In the full theory, the EFT vertices, here denoted by gray circles and diamonds, are supplemented by the appropriate form factors and scattering amplitudes that capture the momentum dependence of the elastic $N\!N$ intermediate-state contributions.
Iterations of the $N\!N$ nuclear force in the ${}^1S_0$ channel (diamonds) 
are not shown as they are irrelevant for the matching analysis.  
 }
 \label{fig:diagrams}
\end{figure}
 
 The actual details of the matching calculation are  somewhat involved and we will not discuss all details here. A main complication is the fact that the external states are not free states but scattering states. The LO nucleon-nucleon interaction has to be resummed to all orders. The $nn \to ppe^-e^-$  amplitude in chiral EFT takes the form
\begin{equation}
\mathcal A_\nu^\text{EFT}=\mathcal A_A+\mathcal A_B+\mathcal A_C+\mathcal A_D,
\end{equation}
where the four terms correspond to the topologies in Fig.~\ref{fig:diagrams}. Renormalization of the divergence in $\mathcal A_C$ requires the LO contact term $\mathcal A_D$ proportional to $g_\nu^{\rm NN}$. For the full calculation we have 
 \begin{equation}
\mathcal A^{<,>}=\mathcal A^{<,>}_A+\mathcal A^{<,>}_B+\mathcal A^{<,>}_C\,,
\end{equation}
where now topology $D$ is not present. A detailed analyses at LO in chiral EFT shows that diagrams $A$ and $B$ match between the EFT and the full calculation and thus drop in the matching equation. 

By computing $\mathcal A_C$ and $\mathcal A^{<,>}_C$ it is possible to obtain $g_\nu^{\rm NN}$.
At LO only the UV-divergent part of topology $C$ is needed, i.e.\ the neutrino exchange between two insertions of the ${}^1S_0$ contact interaction $C_{^1S_0}$. We label it by the superscript ``sing''. Introducing the dimensionless quantities
\begin{equation}
\tilde g_\nu^{\rm NN} = \left(\frac{m_N C_{^1S_0}}{4\pi}\right)^{-2} g_\nu^{\rm NN}\,,\qquad
\bar{\mathcal A}_C^X = \left(\frac{4\pi}{m_N}\right)^2 \mathcal A_C^X\,,
\end{equation}
and using dimensional regularization at a scale $\mu_\chi$ in the EFT, the matching condition at the kinematic point $|\vec p| = |\vec p^{\,\prime}|$ becomes
\begin{equation}
\tilde g_\nu^{\rm NN}(\mu_\chi) = \frac{1}{2}\left[\left(\bar{\mathcal A}_C^{<,{\rm sing}} - \bar{\mathcal A}_C^{\rm sing}(\mu_\chi)\right) + \bar{\mathcal A}_C^{>}\right]\,.
\label{eq:mc2}
\end{equation}
Here $\bar{\mathcal A}_C^{\rm sing}(\mu_\chi)$ is the EFT contribution, known analytically. The high-momentum piece follows from the operator product expansion,
\begin{equation}
\bar{\mathcal A}_C^{>} = \int_{\Lambda}^\infty d|\vec k|\, \frac{3\alpha_s}{\pi}\, \bar g_1^{\rm NN}\, \frac{F_\pi^2}{|\vec k|^3}\,,
\end{equation}
where the dimensionless LEC $\bar g_1^{\rm NN}$ parametrizes the local QCD matrix element $\langle pp|\bar u_L\gamma_\alpha d_L\,\bar u_L\gamma^\alpha d_L|nn\rangle$. This matrix element can in principle be computed in LQCD but is at present unknown. Naive dimensional analysis gives $\bar g_1^{\rm NN} = \mathcal O(1)$, and it is varied between $\pm 10$ to estimate the uncertainty.

More complicated is the expression for $\bar{\cal A}_C^{<,{\rm sing}}$ as it involves the intermediate region $\Lambda_\chi < |\vec k| < \Lambda$. This regime can be modeled by introducing single-nucleon form factors for the vertices associated to the one-nucleon weak currents (the gray circles in Fig.~\ref{fig:diagrams}) and a two-nucleon form factor  (the gray diamonds in Fig.~\ref{fig:diagrams}) that parametrizes the off-shell behavior of the short-range nucleon-nucleon amplitude. These form factors lead to model dependence and associated theoretical uncertainties but these turn out to be relatively small.

Based on these arguments, Refs.~(\cite{Cirigliano:2020dmx,Cirigliano:2021qko}) computed values for the short-distance contributions. Using dimensional regularization at a scale $\mu_\chi = m_\pi$ gives
\begin{equation}
 \tilde g_\nu^{\rm NN}   (\mu_\chi = m_\pi)  =  1.3(6)\,,
\end{equation}
where the uncertainty is estimated from missing inelastic contributions and form factor parametrizations. This estimate was reproduced and refined (\cite{VanGoffrier:2024lmo}) by the inclusion of additional inelastic intermediate states leading to a reduced uncertainty $\tilde g_\nu^{\rm NN}   (\mu_\chi = m_\pi)  =  1.4(3)$.  It is important to stress that results for $\tilde g_\nu^{\rm NN}$  are only useful when calculating $0\nu\beta\beta$ decay rates within the same scheme. In general it is more useful to calculate the physical $nn\rightarrow pp + ee$ amplitude $\mathcal A_\nu$ at some kinematic configurations. Such amplitudes are observable and thus scheme independent and were baptized as ``synthetic data'' because they allow  one to fit $g_\nu^{\rm{NN}}$ similar to how real data is used to fit other LECs in the $\chi$EFT Lagrangian. For instance, for a specific kinematic point the above strategy predicts 
\begin{equation}
    \mathcal A_\nu (|\vec p|, |\vec p^\prime|)     e^{-i (\delta_{^1S_0}(|\vec p|) + \delta_{^1S_0}( |\vec p^\prime|))} = -0.0195(5)\MeV^{-2}, 
    \label{eq:sdata}
\end{equation}
where $|\vec p |=25\MeV$  ($|\vec p^\prime |=30\MeV$) is the neutron (proton) momentum in the center-of-mass frame.  

The result in Eq.~\eqref{eq:sdata} can be used as a starting point for ab initio calculations of $0\nu\beta\beta$ nuclear decay rates. Within the applied scheme, the value of the corresponding $ \tilde g_\nu^{\rm NN}  $ can be extracted by fitting to Eq.~\eqref{eq:sdata}. This was done in Ref.~(\cite{Wirth:2021pij}) and used to calculate the short-distance contribution to the $0\nu\beta\beta$ decay rate of ${}^{48}$Ca finding it enhances the decay rate by approximately a factor two.

\subsection{The role of sterile neutrinos}

As discussed in Sec.~\ref{sec:tower}, sterile neutrinos appear in well motivated solutions to the neutrino mass problem. If the sterile neutrino masses are large with respect to the electroweak scale, they can be integrated out. The SMEFT framework and the matching to hadronic scales can then be done following the sections above. If the sterile neutrino masses are comparable or light with respect to hadronic scales they have to be considered as explicit degrees of freedom in the derivation of the neutrino potentials. This has several consequences:
\begin{itemize}
\item The most direct change is to replace $1/q^2$ to $1/(q^2+m_i^2)$ in the neutrino propagator, where $m_i$ denotes the sterile neutrino mass. This explicit mass dependence has been computed with various nuclear methods (\cite{Blennow:2010th, Faessler:2014kka,Barea:2015zfa,Menendez:2017fdf}) and leads to modification from the standard NMEs. 
\item The short-distance LEC $g_\nu^{\rm{NN}}(m_i)$ now explicitly depends on the sterile neutrino  mass. This mass dependence was estimated (\cite{Dekens:2020ttz}) and later refined in the Cottingham approach  (\cite{Cirigliano:2024ccq}).
\item If sterile neutrinos are light with respect to the pion mass, they can have low virtual momenta and couple to the nucleus as a whole through ultrasoft modes. In principle, similar as for the standard mechanism in Eq.~\eqref{usoftscaling} such contributions are subleading. However, in seesaw scenarios where all sterile neutrinos are light, the leading-order exchange of potential and hard neutrinos is proportional to $\sum^{3+n}_{i=1} U_{ei}^2 m_i =0$ (see Eq.~\eqref{SterileCancellation}). Nonzero contributions are then typically obtained (\cite{Blennow:2010th,Menendez:2017fdf,Bolton:2019pcu}) from corrections to the neutrino propagator in the small mass regime: $1/(q^2+m_i^2) \simeq 1/ q^2 - m_i^2/q^4 + \dots $ leading to corrections that scale as $m_i^3$. The ultrasoft corrections  scale as $m_i^2$ and $m_i^3 \log m_i/k_F$ and become dominant (\cite{Dekens:2023iyc, Dekens:2024hlz}). 
\end{itemize}

 \noindent The full sterile-neutrino mass dependence of $0\nu\beta\beta$ decay rates is particularly important for studies of low-scale leptogenesis (\cite{Hernandez:2016kel, Drewes:2016lqo,deVries:2024rfh}) and to compare $0\nu\beta\beta$ probes of sterile neutrinos with respect to other experimental probes (\cite{Bolton:2019pcu}). In this light, it would be interesting to extend the calculation of the next-to-next-to-leading order pion-neutrino loops to include the effects of the sterile neutrino mass.

\subsection{Summary}

\begin{table}[t!]
\renewcommand{\arraystretch}{1.2}
\center\small
\begin{tabular}{|c|c||c|c||c|c|}
\hline
 \multicolumn{2}{|c||}{ $n\rightarrow pe\nu$, $\pi \rightarrow e \nu$ } &  \multicolumn{2}{c||}{$\pi \pi \rightarrow e e:\quad \mathcal O^{(9)}$} & \multicolumn{2}{c|}{$\pi \pi \rightarrow e e:\quad \mathcal O^{(6,7)}\otimes  \mathcal O^{(6,7)}$} \\
 \hline
 $g_A$ &  \cmark   &    $g^{\pi\pi}_{1}$   &		               \cmark & $g^{\pi\pi}_{\rm T,VLL},\, g^{\pi\pi}_{\rm S,VLL}, g^{\pi\pi}_{\rm T,VRL},\, g^{\pi\pi}_{\rm S,VRL}\,$     & \xmark \\
 $g_S$ &  \cmark  & $g^{\pi\pi}_{2}$   		&  \cmark & $ g^{\pi\pi}_{\rm S1,S2}$& \xmark  \\
 $g_M$ &  \cmark     & $g^{\pi\pi}_{3}$ 	        & \cmark & $g^{\pi\pi}_{\rm TT},\, g^{\pi\pi}_{\rm  TL},\, g^{\pi\pi}_{\rm TL,TR}$&  \xmark   \\
 $g_T$ & \cmark    & $g^{\pi\pi}_{4}$   		& \cmark  & $g^{\pi\pi}_{\rm LR}$ \, & \cmark \\  
 $g'_T$ &   \xmark			      & $g^{\pi\pi}_{5}$ 		&  \cmark & &   \\
 $B$      &    \cmark            &  & & & \\ \hline
  \multicolumn{2}{|c||}{$n \rightarrow p\pi ee:\, \mathcal O^{(9)},\, \mathcal O^{(6,7)}\otimes  \mathcal O^{(6,7)}$} &   \multicolumn{2}{|c||}{$nn\rightarrow pp\, ee:\quad \mathcal O^{(9)}$} & \multicolumn{2}{c|}{$nn\rightarrow pp\, ee:\quad \mathcal O^{(6,7)}\otimes  \mathcal O^{(6,7)}$}  \\ \hline
   $g^{\pi N}_{i} $       & \xmark  &    
$g^{N N}_{1,6,7}$    & \xmark     & $g^{N N}_{\nu},\,g^{N N}_{\rm LR},\,$         & \cmark   \\  
& &  $ g^{NN}_{2,3,4,5}$ & \xmark		  &     $g^{N N}_{\rm S1}$,  $g^{N N}_{\rm S2},\,g^{N N}_{\rm TT},\,g^{N N}_{\rm SLL,VLL}$ &  \xmark   \\ 
&  & & &      $g^{N N}_{\rm TLL,VLL},\, g^{N N}_{\rm TL},\,g^{N N}_{\rm TL,TR}$ & \xmark   \\
 & &  &      & $g^{N N}_{\rm TL,T},\,g^{N N}_{\rm TR,T}$ & \xmark      \\
  & &   &      & $g^{N N}_{\rm S,VLL},\,g^{N N}_{\rm T,VLL}\, g^{N N}_{\rm VLL,VLR}$ & \xmark       \\
& &         &      & $g^{N N}_{\rm S,VRL},\,g^{N N}_{\rm T,VRL}$ & \xmark      \\
& &        &    & $g^{N N}_{\rm T,SRL},g^{N N}_{\rm T,SLL},g^{N N}_{\rm TL,V}, g^{N N}_{\rm TR,V}$ & \xmark      
\\\hline
\end{tabular}
\caption{Status of the determination of the low-energy constants relevant for 
SMEFT and $\nu$SMEFT mechanisms. The headings show the type of long-distance ($n\rightarrow pe\nu$, $\pi \rightarrow e \nu$) or short-distance processes the LECs induce, while the labels $\mathcal O^{(9)}$ and  $ \mathcal O^{(6,7)}\otimes  \mathcal O^{(6,7)}$ indicate whether the corresponding LECs are induced by dim-9 operators or by the insertion of two dim-6(-7) LEFT interactions, potentially with insertions of the left- or right-handed neutrinos Majorana masses. A dark green checkmark denotes the couplings that are well determined from data,  lattice QCD or phenomenological QCD models.   
 }  
\label{Tab:LECs}
\end{table}

In this section, we discussed strategies for the robust determination of short-distance LNV couplings, using the light Majorana neutrino exchange mechanism as an example. The same strategies can be used for non-minimal mechanisms. 
We conclude the section by showing in Table \ref{Tab:LECs} the current status of the determination of LECs needed to determine the lowest-order $0\nu\beta\beta$ transition operator in standard and non-standard LNV mechanisms.  
The headings $\mathcal O^{(9)}$
and $\mathcal O^{(6,7)} \times O^{(6,7)}$ denote the origin of the chiral operators, namely from dimension-9 LEFT operators, or from double insertions of dimension-6 or dimension-7 LEFT operators (which include also the SM charged-current coupling of quarks and leptons), possibly coupled to the active and sterile neutrino Majorana masses. 
The table shows that the couplings in the single nucleon and the $\pi\pi$ sector are in general well determined. The $\pi\pi$ couplings in the last column of Table \ref{Tab:LECs} involve the exchange of  sterile neutrinos. While the technology for their determination has been established (\cite{Tuo:2022hft}), dedicated calculations of these couplings have not appeared yet.    
The situation in the nucleon-nucleon sector is less settled. Developments in LQCD 
and/or in methods such as those described in Section \ref{Cottingham} will hopefully allow to fill Table \ref{Tab:LECs}
in the near future.

\section{Nuclear matrix elements}\label{Sec:NMEs}

\subsection{Nuclear Matrix Elements and Transition Operators}
\label{sec:nme_and_top}
The final component needed to extract information on high-energy physics from the observation of $0\nu\beta\beta$ decays is the set of nuclear matrix elements of the $0\nu\beta\beta$ transition operators, whose construction was discussed in Section \ref{Sec:3}, evaluated between the wavefunctions of the initial and final nuclei.
Nuclear structure calculations are thus crucial in providing information
about such a rare decay, and reliable calculations of the NMEs 
are necessary to assess the experimental sensitivity, 
to compare $0\nu\beta\beta$ bounds and future observations with laboratory and cosmological probes of neutrino physics, and  to disentangle possible LNV mechanisms \citep{Avignone08,Engel:2016xgb,Agostini:2022zub,Adams:2022jwx,0nubbEXP}.

To clarify the importance of the role of nuclear structure theory, we
need to consider the explicit structure of NMEs in terms of the decay
operators and nuclear wavefunctions of the nuclei involved in the
\zbb~ process. If we follow the traditional approach and consider the \zbb~ decay as a second-order process in
the weak interaction, then the NMEs can be written as \citep{Simkovic08}
\begin{equation}
  M_\alpha^{0\nu} = \sum_{k} \sum_{pp'nn' }
   \langle f |\, a^{\dagger}_{p}a_{n} \,| k \rangle \langle k |\,
    a^{\dagger}_{p^\prime} a_{n^\prime}\, | i \rangle  \langle 
      pp' |\, \Theta^k_\alpha \,| nn' \rangle
     ~, \label{M0nu}
\end{equation}
where $p,p'$ and $n,n'$ denote proton and neutron single-particle states, and
$i,k,f$ refer to (many-nucleon) states of the parent, daughter, and grand-daughter nuclei, respectively. The objects $\langle k | a^{\dagger}_{p^\prime} a_{n^\prime} | i \rangle$ and $
\langle f | a^{\dagger}_{p}a_{n} | k \rangle $ are the elements of the one-body transition densities between these nuclear states. The NME has contributions from three types of two-body operators, namely the Fermi ($F$), Gamow-Teller ($GT$), and tensor ($T$) operators, which are defined as\footnote{Note that we use conventions in which protons have isospin projection $\tau_p=+\frac{1}{2}$, neutrons $\tau_n=-\frac{1}{2}$, so that the operator $\tau^+$ converts a neutron into a proton (cf. Sec.~\ref{Sec:3}). }
\begin{align} 
\Theta^{k}_{F} & =  \tau^+_{1} \tau^+_{2} H_{\rm F}^k(r) \label{operatorF} \, ,\\[5pt]
 \Theta^{k}_{GT} & =   \tau^+_{1} \tau^+_{2} (\vec{\sigma}_1
 \cdot \vec{\sigma}_2) \sum_{a,b} H_{\rm GT}^{ab, k}(r)  \label{operatorGT} \, , \\
\Theta^{k}_{T} & =  \left[\tau^+_{1} \tau^+_{2} \left( 3\left(\vec{\sigma}_1\cdot
\hat{r} \right) \left(\vec{\sigma}_2 \cdot \hat{r} \right) - \vec{\sigma}_1 \cdot
\vec{\sigma}_2 \right)\right] \sum_{a,b}H_{\rm T}^{ab, k}(r) ~. \label{operatorT}
\end{align}
For the $GT$ and $T$ channels only, we have to consider the superscripts $ab$, which refer to the axial, pseudoscalar, weak
magnetism, and the interference of the axial-vector and pseudoscalar coupling, and that are identified by the indices $ab = \{AA,PP,MM,AP\}$, respectively \citep{Simkovic:1999re,Simkovic08}. For  $\alpha=GT$, the couplings to be considered are $ab=\{AA,PP,MM,AP\}$, while for $\alpha = T$ they are $ab= \{PP,MM,AP\}$. For some non-minimal mechanisms, the $AA$ component of the tensor operator also becomes relevant.

The radial dependencies $H^{ab,k}_{\alpha}(r)$ are referred to as the \emph{neutrino potentials}. In the standard approach, they explicitly depend on energies of the initial, final and intermediate states, $E_i, E_f,$ and $E_k$\footnote{All quantities are expressed in natural units, \(\hbar=c=1\). Momenta, masses, and energies are given in MeV; lengths and radii are given in \(\mathrm{MeV}^{-1}\), using \(1\,\mathrm{fm}=1/(197.327\,\mathrm{MeV})\).}
\begin{align}
H_{\alpha}^{ab, k}(r)&\equiv\frac {2}{\pi}R_A \int_{0}^{\infty} dq \frac {q\,j_{\lambda}(qr)
  h^{ab}_{\alpha}(q^2)}{q+E_k-(E_i+E_f)/2}~\,.\label{neutpotential}
\end{align}
Here, the subscript $\alpha=\{F,GT,T\}$ indicates the associated operator, $q = |\vec q\,|$ is the momentum transfer due to the virtual neutrino, and $j_\lambda(q r)$ are spherical Bessel functions. Note that $\lambda=0$ for $\alpha=\{F,GT\}$, and $\lambda=2$ for the tensor operator, $\alpha=T$. The factor  $R_A = 1.2 A^{1/3}$ fm in Eq.~\eqref{neutpotential} is introduced by convention to make the matrix elements dimensionless. 
The form factors $h(q^2)$ 
are defined in Eqs.~\eqref{smff} and \eqref{smff2} in Sec. \ref{Sec:3}.

Since the momentum transfer $q\sim 100-200\,$MeV is much greater than the typical energy differences in the denominator of Eq.~\eqref{neutpotential}, which are on the order of 10 MeV or less (see, e.g., \cite{Senkov13,Engel:2016xgb}), one can introduce the so-called \emph{closure approximation} and 
replace the state dependent energies with a suitable average, $E_k-(E_i+E_f)/2 \rightarrow \langle E \rangle$:
\begin{align}
H_{\alpha}^{ab}(r)&\equiv\frac {2}{\pi}R_A \int_{0}^{\infty} dq\, \frac {q\,j_{\lambda}(qr)
  h^{ab}_{\alpha}(q^2)}{q+\langle E \rangle}~\,.\label{neutpotential_closure}
\end{align}
Consequently, both Eqs. (\ref{M0nu}) and (\ref{neutpotential}) can be
simplified. The \nme~ can be re-written in terms of
the \emph{two-body} transition-density matrix elements $\langle f |
a^{\dagger}_{p}a_{n} a^{\dagger}_{p^\prime} a_{n^\prime} | i \rangle$:
\begin{equation}
  M_\alpha^{0\nu} = \sum_{pp'nn'}
   \langle f |\, a^{\dagger}_{p} a^{\dagger}_{p^\prime} a_{n^\prime} a_{n} 
     \, | i \rangle  \langle 
      pp' |\, \Theta_\alpha\, | nn' \rangle
     ~. \label{M0nu_closure}
\end{equation}
Most microscopic calculations in the traditional formalism with closure use the average energies $\langle E \rangle$ from the evaluations of Refs.~\citep{Haxton:1984ggj,Tomoda91}. The quality of the closure approximation has been tested in nuclear shell model calculations, where the explicit inclusion of intermediate states increased the NME for $^{48}$Ca by $\sim 10\%$ compared to the closure result \citep{Senkov13}.

We can match the traditional expressions \eqref{M0nu}, \eqref{neutpotential} to the EFT treatment of Sec.~\ref{Sec:3} by performing a series expansion in the small parameter $(2E_k-(E_i+E_f))/(2q)$. At leading order in this expansion, the matrix element will again be of the form \eqref{M0nu_closure}, and the neutrino potential is given by (\cite{Cirigliano:2017djv})
\begin{align}\label{hr}
H^{ab}_\alpha(r)  &= \frac{2}{\pi}R_A\int_0^{\infty} d q\; j_\lambda(q r)\,h_{\alpha}^{ab}( q^2). 
\end{align}
In addition, we encounter short-distance ($sd$) contributions that are described by potentials of the form
\begin{equation}
H^{ab}_{\alpha,\, sd}(r)  = \frac{2}{\pi}\frac{R_A}{m_\pi^2}\int_0^{\infty} d q\; q^2\,h_{\alpha}^{ab}( q^2)\,j_\lambda( q r)\,.\label{neutpotential_sd}
\end{equation}
Note that these NMEs are normalized using a factor of $m^{-2}_\pi$ instead of $(m_N m_e)^{-1}$ as in \citep{Hyvarinen:2015bda}. Apart from this rescaling, these definitions agree with the literature.  For light Majorana-neutrino exchange, the matrix element entering Eq.~\eqref{eq:halflife} is then
\begin{equation}
M^{0\nu} = -\frac{1}{g_A^2} M_F + M_{GT} + M_T + \frac{2 m_\pi^2\, g_\nu^{\rm NN}}{g_A^2}\, M_{F,\,sd}\,,
\label{eq:M0nu_total}
\end{equation}
where $M_{GT} \equiv \sum_{ab} M^{ab}_{GT}$ with $ab = \{AA, AP, PP, MM\}$, and $M_T \equiv \sum_{ab} M^{ab}_T$ with $ab = \{AP, PP, MM\}$ and where the last term is the short-range contribution required by renormalization (Sec.~\ref{Sec:3}). In practice the $q$ integral in $M_{F,sd}$ is regulated, and $g_\nu^{\rm NN}$ must be determined in the same regularization scheme, e.g.\ by fitting to the synthetic amplitude of Eq.~\eqref{eq:sdata}.

The EFT expressions for the neutrino potentials can be generalized to scenarios with sterile neutrinos by including an explicit neutrino-mass $m_i$ (\cite{Dekens:2020ttz})
\begin{align}\label{neutpotential_m}
H^{ab}_\alpha(r, m_i)  &= \frac{2}{\pi}R_A\int_0^{\infty} d q \frac{q^2}{q^2 + m_i^2}\,h_{\alpha}^{ab}( q^2)\,j_\lambda(q r)\, ,\\
H^{ab}_{\alpha,\, sd}(r, m_i)  &= \frac{2}{\pi}\frac{R_A}{m_\pi^2}\int_0^{\infty} d q \frac{q^4}{q^2 + m_i^2}\,h_{\alpha}^{ab}( q^2)\,j_\lambda( q r)\,.\label{neutpotential_sd_m}
\end{align}

The expansion in $[2E_k-(E_i+E_f)]/2q$ breaks down for neutrino momenta $q \sim E_k-(E_i+E_f)/2$, i.e.\ of a few MeV. In $\chi$EFT this region is not part of the neutrino potential but is described by the ultrasoft-neutrino contributions of Eqs.~\eqref{eq:Tusoft1} and \eqref{eq:Tusoft}, which retain the explicit dependence on the intermediate states $|k\rangle$ of Eq.~\eqref{M0nu}. The dependence on intermediate-state energies that is dropped in the LO potential is thus recovered as an N$^2$LO correction, Eq.~\eqref{usoftscaling}, which must be combined with the N$^2$LO corrections to the potential.
Ref.~(\cite{Castillo25}) evaluated the ultrasoft contributions to the NMEs, both with explicit intermediate states and with an average closure energy, and found them to be of the size expected from the power counting and consistent with earlier estimates of closure corrections (\cite{Senkov13}). The ultrasoft corrections are therefore typically negligible but can play a bigger role in scenarios where the leading contributions are suppressed (\cite{Dekens:2024hlz}).

Despite the large number of SMEFT and $\nu$SMEFT operators, the $0\nu\beta\beta$ rate depends only on a relatively small set of NMEs (\cite{Cirigliano:2018yza,Dekens:2020ttz}). At LO in $\chi$EFT, all LNV mechanisms up to dimension nine reduce to two classes of nuclear operators: \emph{long-distance} operators, induced by the exchange of a light (active or sterile) neutrino between two nucleons, with the neutrino potentials of Eq.~\eqref{hr} and their mass-dependent generalization, Eq.~\eqref{neutpotential_m}; and \emph{short-distance} operators, of the form of Eq.~\eqref{neutpotential_sd}, which describe the nucleon-nucleon contact terms, such as $g_\nu^{\rm NN}$, as well as the pion-nucleon and pion-pion LNV couplings induced by dimension-7 and -9 operators. The half-life for any LNV scenario is then obtained by combining this small set of NMEs with Wilson coefficients, hadronic LECs, and phase-space factors, as in Eq.~\eqref{eq:halflifegeneral}. Moreover, at LO not all NMEs are independent. For instance, a contact operator only acts on nucleon pairs in a relative $S$ wave, which for the $nn\to pp$ (isospin-one) transition implies spin zero and $\vec\sigma_1\cdot\vec\sigma_2 = -3$, so that $M^{AA}_{GT,\,sd} = -3\, M_{F,\,sd}$.

\subsection{Nuclear Structure Models}
\label{sec:models}
In addition to the operators we already discussed at length in previous sections, the calculation of NMEs from Eqs.~\eqref{M0nu} or \eqref{M0nu_closure} requires a nuclear structure model that can produce the nuclear wavefunctions of the initial, final, and any intermediate states that are involved in the decay process.
We focus on these models and the resulting wavefunctions in the following, and how we can ensure a consistent construction that can provide NMEs with a certain degree of predictive power.

\subsubsection{Degrees of Freedom}
\label{sec:dof}
In the Standard Model, the fundamental theory of the strong interaction is QCD, but the description of all but the lightest nuclei (or few-nucleon systems) in terms of quarks and gluons is not feasible. Instead, we need to deploy a \emph{tower} of Effective (Field) Theories whose levels can be connected through E(F)T matching or renormalization techniques \citep{HergertENP,HeinzENP,FossezENP}, in the same spirit as Fig.~\ref{landscape}. This reflects the characteristic nuclear scales that the virtual neutrino in \zbb{} decay or some external probe can resolve explicitly, which can be associated with (emergent) collective behavior like intrinsic deformation, excitation gaps due to nuclear shell structure, or the weak binding of the outermost nucleons as one approaches the driplines, i.e., the critical proton and neutron numbers at which any additional nucleons will no longer ``stick'' to a nucleus \citep{StrobergENP}. The emergent behavior and the size of the associated scales can vary significantly with the nucleus or observable under consideration, which should impact the choice of model, or level of the tower of E(F)Ts, for their description.

At the lowest level of the tower, and the lowest resolution, one only resolves the nucleus and its collective excitations (compare with the discussion of ultrasoft neutrinos in Sec.~\ref{Sec:3}). Examples are the
Interacting Boson Model (IBM) \citep{Barea:2009zza,Barea12,Barea13}, or the more recent EFT approach by Papenbrock and Coello Perez \citep{CoelloENP,Brase:2022}. Practical calculations in such schemes have a very modest computational cost, since they at most involve the solution of low-dimensional coupled Schr\"odinger equations for the collective degrees of freedom as well as a few protons and neutrons, if the energies of nuclear states are not directly used as input parameters in the first 
place.

Next, we have approaches that are based on Energy Density Functionals (EDFs) \citep{McGlynnENP,Rodriguez10,Song14,Yao15,Song17}. While their nominal degrees of freedom are the (local) proton and neutron densities of a nucleus, which one could view as collective degrees of freedom in some sense, practically all of nuclear Density Functional Theory (DFT) relies on the microscopic Kohn-Sham approach \citep{Kohn:1965wu}, which constructs the densities in an auxiliary basis of ``dressed'' nucleons that obey single-particle mean-field like equations, assuming that all necessary correlations for the description of nuclear ground states are implicitly contained in the underlying EDF. In such a framework, excited states can then be computed in the (Quasiparticle) Random Phase Approximation (QRPA, \cite{BaccaENP}) or the Generator Coordinate Method (GCM, \cite{Rodriguez10}). Instead of single-particle states from self-consistent equations, one also frequently finds QRPA calculations that derive their basis from empirical parameterizations of the nuclear mean field, usually in the form of Woods-Saxon potentials \citep{Simkovic09,Fang11,Faessler12}.

A drawback of the collective and mean-field methods is that the respective Hamiltonians are fitted to nuclear many-body data, and one is therefore unable to describe the physics of two- and few-nucleon systems from the same consistent starting point. On the other hand, it is usually quite easy to fine-tune the parameters of such Hamiltonians in specific regions of the nuclear chart, e.g., by fitting to structure observables of \zbb~candidates and their neighboring nuclei. This flexibility is useful in the planning of experiments, although it will ultimately have an adverse impact on the predictive power of theoretical analyses.

At the next level of resolution, nucleons are explicit degrees of freedom which interact through two-, three-, and more-nucleon forces and couple to external probes through one- and many-nucleon currents. Starting from such interactions, one would ideally solve the many-body Schr\"odinger equation exactly to obtain nuclear ground and excited-state wavefunctions, e.g., by performing a large-scale diagonalization of the Hamiltonian in a basis of independent-particle states (Slater determinants). However, such a basis grows as $\binom{N}{A}$, where $N$ is the number of single-particle states and $A$ the number of particles, hence such calculations quickly become infeasible. The scaling can be mitigated by introducing the idea of an \emph{active} or \emph{valence} space, as in the (Interacting) Shell model (ISM) \citep{UtsunoENP,McCoyENP}. Then the nuclear states are factorized as $\ket{\Psi_n} = \ket{\Phi}\otimes\ket{\psi_n}$, with a shared Slater determinant $\ket{\Phi}$ that describes inert nucleons in a \emph{frozen core} of the nucleus, and a general, correlated state $\ket{\psi_n}$ describes $A_v$ active or valence nucleons. While the cost for computing the $\ket{\psi_n}$ scales in the same way as in the full basis, the number of many-body configurations is reduced dramatically because $N_v\ll N$ and $A_v \ll A$. 

The partitioning of the single-particle basis, and the resulting implicit partitioning of the many-body Hilbert space, is justified by scale arguments: In the Shell model picture, it costs much less energy to excite or rearrange nucleons within the single-particle states belonging to the same open major shell,  than to excite them across one or multiple shell gaps of several MeV, including those from deep within the frozen core. Thus, one can expect the low-lying spectrum of the nucleus to be dominated by configurations that are built from the single-particle states belonging to one or two major shells. 

Despite the significant reduction of the basis of many-nucleon configurations, the cost for performing an exact diagonalization using the valence nucleons may still be prohibitive, especially in heavier nuclei like the \zbb candidates, and if the physics of these nuclei requires a description using two major shells. One can then switch to alternatives to exact diagonalization for solving the many-body Schr\"odinger equation, such as the GCM approach already mentioned for DFT calculations. Many groups have performed ISM  and GCM calculations of NMEs using a valence space: see, for instance \citep{Menendez09a,Menendez:2008jp,Horoi13b,Neacsu15,Brown15} or \citep{Jiao17,Yao18,Jiao18,Jiao19,Zhang23}, but ISM applications essentially reach back to the earliest studies of \zbb. We also point out that valence-space calculations require the use of effective interactions, as explained in more detail in Sec.~\ref{sec:scales}. In traditional approaches, these effective interactions are given in terms of single-particle energies and interaction matrix elements that are tuned to nuclear many-body states, so that the connection with nucleon-nucleon scattering and few-nucleon systems is once again lost. 

Finally, the connection to two- and few-nucleon systems, and through them to low-energy QCD, can be maintained if we use nuclear interactions and currents that are derived in $\chi$EFT. Pions and $\Delta$ resonances are integrated out and not explicitly included as degrees of freedom of the many-body Hilbert space, and the interactions carry a resolution scale set by the $\chi$EFT regulator (see Sec.~\ref{sec:scales} for further discussion). 
One can treat all nucleons as active and compute (quasi-)exact\footnote{In principle, the Schr\"odinger equation would need to be set up in infinite-dimensional Hilbert spaces, but one can only deal with finite dimensions in practice, of course.} wavefunctions via a large-scale diagonalization, as in the No-Core Shell Model (NCSM, \cite{Barrett:2013nh,McCoyENP}), or through the use of Quantum Monte Carlo (QMC) techniques \citep{Carlson:2014vla,KingENP}. Unfortunately, the exponential computational cost of these methods limits their application to light nuclei that are far from realistic candidates for \zbb detection, although they still serve an important purpose for benchmarking (\cite{Pastore:2017ofx,Wang19,Chambers-Wall:2025zfw,Basili20,Yao21}).

To overcome this issue, one solves the Schr\"odinger equation with systematically improvable approximations that converge to the exact result. By generating results for different calculation ``hyperparameters'' such as the basis size and many-body truncation, one can assess the quality of the approximation and provide an error bar for the theoretical result. If the same input interactions and operators are used, it is possible to use several many-body approaches with distinct truncation schemes to provide a joint analysis of the theoretical uncertainties \citep{Belley:2023lec}. This program is commonly referred to as the \emph{ab initio} approach to the nuclear many-body problem \citep{HergertENP,Hergert:2020am}, and to the calculation of NMEs in particular. The advances in theory developments as well as computing resources have allowed \emph{ab initio} approaches to flourish in the last 25 years, and there have been calculations of \zbb NMEs  in  methods like the Green’s Function and Variational Monte Carlo (GFMC and VMC) (\cite{Wang19,Chambers-Wall:2025zfw}), the Shell model with and without core (ISM and NCSM) (\cite{Basili20,Yao21,Coraggio20,Coraggio22,Coraggio26}), the Coupled Cluster (CC) method (\cite{Novario21}), as well as variants of the In-Medium Similarity Renormalization Group method (IMSRG) (\cite{Yao:2019rck,Belley:2020ejd,Belley:2023lec}). The ISM, CC, and IMSRG calculations of \zbb NMEs cover $^{48}$Ca, $^{76}$Ge, $^{82}$Se, $^{100}$Mo, $^{130}$Te, and $^{136}$Xe \citep{Belley:2023btr}.

As suggested at the beginning of the section, the levels of the tower of EFTs can be connected by matching observables or by employing renormalization methods. The unitary and similarity transformations employed by IMSRG and CC, respectively, can be understood as mappings between the fully interacting ground state and a mean-field reference, in the spirit of Kohn-Sham DFT. From this perspective, the ground-state energy becomes a highly nontrivial implicit functional of the one-body density \emph{matrix} instead of the local density associated with the reference state. In principle, this might open a route to the RG-based analysis and maybe even construction of EDFs from chiral nuclear interactions (\cite{Furnstahl:2012fu,Friman:2012pm}), although such an approach has not been realized yet. In contrast, there have been successful efforts to systematically construct effective valence-space interactions from chiral nuclear forces through perturbative and non-perturbative techniques (see, e.g. 
\cite{Hjorth-Jensen:1995ys,Coraggio:2012,Stroberg:2019th}). Several works in the past decade have demonstrated how the features of empirical effective interactions emerge from chiral two- plus three-nucleon forces, and the derived effective interactions have made significant gains in the accurate description of nuclear observables, without tuning to many-body data \citep{Stroberg:2019th,He:2024vl,Sun:2018ul}. Challenges remain in the ability to properly capture nuclear collectivity in such \emph{ab initio} Shell model frameworks, most likely due to truncations that are employed in the derivation of the Shell model interaction. We will come back to these matters in the following sections.

\subsubsection{Scales and Schemes}
\label{sec:scales}
The discussion up to this point has on several occasions relied on the idea of the resolution scale with which we probe a nucleus. Within chiral EFT, the resolution scale of the nuclear interactions governs to what extent nucleons are scattered from low- to high- momentum states. In turn, this affects the size of the single-nucleon and many-nucleon bases in a many-body calculation: Interactions with a high resolution scale force us to work in much larger spaces than low-resolution ones, while the description of nuclear ground and low-lying states should only require a limited set of excitations. The mean-field and Shell model pictures discussed in Sec.~\ref{sec:dof} are inherently of low-resolution character, so that the nuclear states are dominated by a mean-field like reference state and a small (compared to $\binom{N}{A}$) number of particle-hole excitations of this state.

The choice of degrees of freedom sets the initial resolution scale of a many-body calculation, but the use of renormalization techniques to \emph{smoothly dial} the resolution scale \citep{Bogner:2010pq,HeinzENP} may unlock additional theoretical and numerical efficiencies, such as an accelerated convergence of nuclear states with respect to the single-particle and/or many-body basis dimension. There are two commonly used paradigms to renormalize the nuclear interactions. In the first, we partition the basis of the Hilbert space into states above and below a particular momentum (or energy) scale we denote by $\Lambda$. This corresponds to the introduction of orthogonal projectors $P_\Lambda$ (for $q\leq\Lambda$) and $Q_\Lambda$ (for $q>\Lambda$), with 
\begin{equation}
    P_\Lambda^2 = P_\Lambda\,,\qquad  Q_\Lambda^2 =Q_\Lambda \,,
    \qquad P_\Lambda Q_\Lambda = Q_\Lambda P_\Lambda  = 0 \,,
    \qquad P_\Lambda + Q_\Lambda=1\,.
\end{equation}
Colloquially, they define the $P$- and $Q$-(sub)spaces. Then the Schr\"odinger equation can be rewritten as
\begin{equation}
    H(P_\Lambda + Q_\Lambda)\ket{\Psi_\alpha} = E_\alpha \ket{\Psi_\alpha}
    \qquad \longrightarrow \quad 
    \begin{pmatrix}
        P_\Lambda HP_\Lambda & P_\Lambda H Q_\Lambda \\ Q_\Lambda HP_\Lambda & Q_\Lambda HQ_\Lambda 
    \end{pmatrix}
    \begin{pmatrix}
        P_\Lambda \ket{\Psi_\alpha} \\ Q_\Lambda \ket{\Psi_\alpha} 
    \end{pmatrix}
    = E_\alpha     \begin{pmatrix}
        P_\Lambda \ket{\Psi_\alpha} \\ Q_\Lambda \ket{\Psi_\alpha}
    \end{pmatrix}\,,\label{eq:pq_schroedinger}
\end{equation}
and with a suitable similarity or unitary transformation of the Hamiltonian \citep{Okubo:1954sy,Suzuki:1980dq,Barrett:2013nh,McCoyENP}, we can decouple the low- and high-momentum states. Then we can solve the Schr\"odinger equation in the $P$-space alone, at reduced computational cost:
\begin{equation}
    H_{\rm eff} | \Phi_{\alpha} \rangle = E_{\alpha} | \Phi_{\alpha} \rangle~,\label{eq:pq_heff}
\end{equation}
where $\ket{\Phi_{\alpha} } = P \ket {\Psi_{\alpha} } $ and the eigenvalues $E_\alpha$ are unchanged. For a consistent description, one must then also apply the same transformation to any observable $\Theta$ and introduce an effective operator whose matrix elements satisfy the identity
\begin{equation}
    \bra{\Phi_{\alpha} } \Theta_{\rm eff} \ket{ \Phi_{\beta} } =
    \bra{\Psi_\alpha}\Theta\ket{\Psi_\beta}\,.
\end{equation}
In principle, the projection operators and the transformation of the Hamiltonian are defined on the many-body Hilbert space, which would quickly render an implementation unfeasible due to the exponential growth of its basis. Instead, we can introduce a cluster expansion and apply the transformation to the two-body, three-body etc. components of the many-body Hamiltonian (see, e.g., \cite{Barrett:2013nh}).  

Alternatively, we can use Similarity Renormalization Group (SRG) transformations, which have become the most widely used approach for dialing the resolution scales of interactions and transition operators in \emph{ab initio} nuclear theory (\cite{Bogner:2010pq,HeinzENP}). The SRG is based on a \emph{continuous unitary transformation} of the Hamiltonian (and other observables of interest),  that can be implemented directly at the operator level as a first-order differential equation \citep{HeinzENP}: 
\begin{equation}
    \frac{dH}{ds} = \left[\eta(s),H(s)\right]\,,
    \quad \eta(s) \equiv \frac{dU}{ds}U^\dagger = -\eta^\dagger(s)\,,
\end{equation}
where $s$ is a continuous flow parameter, e.g., a (reparameterized) resolution scale, $H(s) = U(s)H U^\dagger(s)$, and $\eta(s)$  is the generator of the SRG flow. While it can be used to perform a block-decoupling for interactions and observables like in Eqs.~\eqref{eq:pq_schroedinger}, \eqref{eq:pq_heff}, the SRG offers more flexibility for designing renormalization schemes through the choice of appropriate generators, for example to band- instead of block-diagonalize the Hamiltonian \citep{Bogner:2010pq,HeinzENP}.

By dialing the resolution scale and decoupling low from high momenta, we are effectively restricting the momenta (or energies) of the single-nucleon states, or in other words, we are restricting their degrees of freedom. This is not so different from limiting the nucleons to only occupy a chosen set of valence orbitals, so it should not come as a surprise that we can use the same renormalization techniques to construct effective interactions and operators for the interacting Shell model. In the SRG case, specifically, this defines the so-called valence-space IMSRG (VS-IMSRG) \citep{Stroberg:2019th}. The main challenges are the severity of the valence-space restriction, which reduces the size of typical single-particle basis by one to two orders of magnitude, and the introduction of the supposedly inert core. 

Since we do not know the eigenvalues of the Hamiltonian beforehand, the partitioning in the valence space, which defines $P$, and the core and virtual spaces, which define $Q$, is usually based on the sum of single-particle energies of each many-body basis configuration, with the assumption that they dominate the true eigenvalues. However, if the residual interactions are strong in a particular nucleus, e.g., because of collective correlations, then the attribution of states to the $P$ and $Q$ spaces will break down. So-called \emph{intruder states} that we naively expected to be in the $Q$ space will actually appear at lower energies than 
eigenstates that are dominated by $P$-space configurations, and the two kinds of states could mix if their quantum numbers allow it.  The intruder phenomenon causes divergences in the energy denominators of projector-based effective-interaction techniques, and while the VS-IMSRG does not depend on such energy denominators explicitly, the crossing of intruder states into the $P$-space leads to an uncontrolled growth of induced terms that are not included in the most commonly used truncation (see \citep{Stroberg:2019th} for a detailed discussion). In contrast, no-core methods or methods that account for the intrinsic deformation like the IM-GCM should be free of such issues, so it is important to compare NMEs from complementary approaches.

Together, the choice of degrees of freedom, resolution scale, (EFT) input interactions and operators, as well as any additional many-body renormalization, e.g., for the introduction of a valence space, define the \emph{scale(s) and scheme} of a calculation, which should always be fully specified alongside a reported NME value. It is important to make these choices as consistent as possible, i.e., to use the same EFT order, regulators and resolution/cutoff scale in the operators, renormalize all operators the same way if so desired, and to work in a consistent single-particle basis. In that case, we can make meaningful comparisons between different many-body calculations that use these inputs, assess their inherent truncations, and then produce an overall theoretical error bar for the predicted NME. Moreover, because the \emph{ab initio} framework makes scales and schemes systematically controllable, it becomes possible to relate calculations that were carried out in different schemes.

\subsubsection{Renormalization of the \zbb-decay operator}
\label{sec:0nubb_renormalization}

As discussed in the previous sections and Sec.~\ref{sec:LOrenorm}, the \zbb transition operator must be renormalized consistently with the interaction if we wish to properly assess the theoretical uncertainties of a NME. The underlying reason, namely the selection of specific scales, schemes and models, were intuitively known for many decades, but systematic tools like EFTs and RGs, as well as high-performance computing resources for \emph{ab initio} many-body methods were still lacking. As a result, ``renormalization'' was applied in an ad hoc fashion that bears no small responsibility for the large spread of NME predictions, as 
shown in \citep{Agostini:2022zub}, or Fig.~\ref{fig:Ge76nme} below.

\begin{figure}[t]
\begin{center}
\includegraphics[scale=0.65,angle=0]{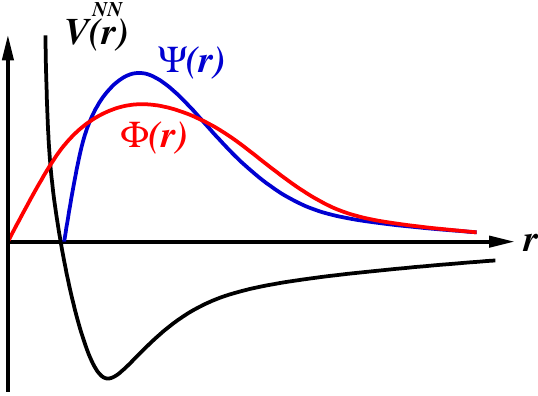}
\end{center}
\caption{Representation of a high-resolution realistic nucleon-nucleon potential, as a
  function of the internucleon distance $r$, and of the correlated and
  non-correlated wavefunctions $\Psi$ (blue line) and $\Phi$ (red
  line), respectively (see text for details).}
\label{psi}
\end{figure}

Since the 1950s, it became accepted that a realistic two-nucleon potential must have a strongly repulsive core at small inter-nucleon distances $r\lesssim 1$fm, so the empirical behavior of the $S$-wave scattering phase shift can be understood. It became clear later on that this feature emerges if one demands a \emph{local} potential, while a nonlocal, momentum-dependent potential will also produce the appropriate physics. From the modern perspective, we recognize these as choices of specific regularization schemes, and also that two nucleons at a distance of $r\lesssim 1\,$fm are strongly overlapping, so that one is attempting to model high-momentum physics \citep{Bogner:2010pq}. 

The repulsive core will cause trouble if we expand nuclear wavefunctions in a basis that is regular and non-zero at short
distances, such as the two-body harmonic oscillator (HO) wavefunctions \citep{Bethe71,Kortelainen07}: These unperturbed non-correlated wavefunctions $\Phi$ are non-vanishing in the region of the core, which will then cause significant scattering between low- and high-momentum
configurations. Thus, the convergence of the true eigenstates in such a basis would be very poor (cf.~Sec.~\ref{sec:scales}).
Clearly, the wave function of a true eigenstate of a hard-core potential has to rapidly approach zero as the inter-nucleon distance
decreases to avoid large repulsive contributions to the energy eigenvalues (see Fig.~\ref{psi}). We can account for these 
so-called \emph{short-range correlations} (SRCs) by renormalization: Applying a unitary transformation for simplicity, the Schr\"odinger equation can be rewritten as
\begin{equation}
    (UHU^\dagger) U\ket{\Psi_n} = E_n U\ket{\Psi_n} \qquad \longrightarrow \quad H_{\rm eff}\ket{\Phi_n} = E_n \ket{\Phi_n}\,,
\end{equation}
where $H_{\rm eff} = UHU^\dagger$ is the effective Hamiltonian and $\ket{\Phi}=U\ket{\Psi}$ the transformed eigenstate that has a rapidly converging expansion in terms of simple ``uncorrelated'' states. We then also need to consistently renormalize the \zbb transition operator with $U$, as explained in Sec.~\ref{sec:scales}. Over the decades a large variety of renormalization transformations were used to account for SRCs such as Brueckner's $G$-matrix \citep{Brueckner54}, Jastrow correlation functions \citep{Clark72,Miller76,Neacsu:2012id}, or the Unitary Correlation Operator Method (\cite{Kortelainen07,Menendez:2008jp}). Nowadays, RG techniques like the projective $V_{{\rm low}\mbox{-}k}$ approach
\citep{Bogner:2010pq,Coraggio20,Coraggio20d,Coraggio22} and especially the SRG (see \cite{Bogner:2010pq,HeinzENP,Todd:2026gy}) are the method of choice.  

Besides accounting for SRCs, the \zbb operator also needs to be renormalized to account for the selection of degrees of freedom. Kuo and coworkers pioneered the derivation of shell model effective Hamiltonians from realistic forces since 1960s \citep{Kuo66,Kuo71}, and a parallel effort has been carried out by Towner and coworkers to demonstrate that the quenching of the axial coupling constant $g_A$ could be avoided by constructing shell model effective decay operators \citep{Towner83,Towner87}. Early attempts to construct shell model \zbb-decay operators for realistic nuclear potentials were carried out in the late 1980s (\cite{Wu85,Song91}) and later revived by Holt and Engel (\cite{Holt13}). More recently, Coraggio and co-workers systematically derived shell model effective Hamiltonians and $\beta$-decay operators starting from one-boson-exchange nucleon-nucleon potentials \citep{Coraggio17,Coraggio19}, as well as $\chi$EFT Hamiltonians and meson-exchange currents (\cite{Coraggio24}), and  used them to calculate \zbb~NMEs (\cite{Coraggio20,Coraggio22,Coraggio26}). 

If one works within nuclear DFT or empirical QRPA approaches, one must resort to introducing effective proton and neutron charges, as well as an effective axial coupling constant, and fit them to experimental data for electromagnetic or weak transition strengths. This is a useful procedure when data are within reach, but has a questionable predictive power if the process under consideration has never been observed, and reliable theoretical predictions are needed to establish the necessary experimental sensitivity, as in the case of the \zbb~ decay.

Historically, the renormalization of the \zbb~ decay operator for Shell model, DFT or phenomenological calculations of NMEs has a strong connection to the so-called \emph{$g_A$ quenching puzzle}. Most empirical nuclear models overestimate observed $\beta$-decay matrix elements, and this defect is commonly ``cured'' by quenching the axial coupling constant $g_A$ by a factor $q\approx 0.7$
(\cite{Suhonen13,Ejiri83,Martinez-Pinedo96,Barea15,Suhonen19}).
The restriction of the renormalization to the GT component was motivated by the conserved vector current (CVC) hypothesis, which makes the Fermi operator insensitive to renormalization due to contributions from subnucleonic degrees of freedom \citep{Yoshida13}, although a high-precision treatment of beta decays eventually needs to account for them (see, e.g. \cite{Cirigliano:2024pr,King:2026fm,Seng:2024zy,Gennari:2025vf}). In contrast, the quenching of the axial coupling constant offers 
a convenient albeit phenomenological way to account for SRC and quenching at the same time, as pointed out by Arima, Towner, and their collaborators in their derivation of effective $M1$ and GT transition operators for the Shell model \citep{Arima74,Towner83,Towner87,Arima88}.
 
If the $g_A$ quenching were to carry over in the same fashion to calculations of \zbb NMEs, it would have a serious adverse impact on the evaluation of the half-life $T^{0\nu}_{1/2}$, since the
latter depends on the axial coupling constant as $(g_A)^{-4}$.
Fortunately, modern \emph{ab initio} approaches have largely resolved the quenching puzzle by achieving an accurate description of $\beta$-decay observables without a need for empirical adjustments of $g_A$ \citep{Gysbers:2019uyb}. 
In \emph{ab initio} calculations with EFT operators, the renormalization of the \zbb operator due to SRCs, subnucleonic degrees of freedom and many-body effects are all naturally accounted for. $\chi$EFT interactions are constructed at momenta below the scale that characterizes the two-nucleon repulsive core, and they can be further softened by renormalization-group methods. The many-body problem can then be solved in a tractable basis without ad hoc transformations. To account for the quark structure of nucleons, the effects of meson-exchange currents, e.g., two-body electroweak currents, have to be considered. For the \zbb operator, these currents enter at higher orders in $\chi$EFT (Sec.~\ref{HigherOrder}). The short-distance physics previously modeled by SRC is, however, not completely avoided as it becomes scheme dependent. This dependence is compensated by the contact term $g_\nu^{\rm NN}$ (Sec.~\ref{sec:LOrenorm}). A consistent evolution of the decay operator (possibly including currents) together with the Hamiltonian therefore remains necessary (also see Sec.~\ref{sec:nme_status}).

\subsection{Current Status and Open Challenges}\label{sec:nme_status}
\begin{figure}[t]
    \centering
    \includegraphics[width=0.7\linewidth]{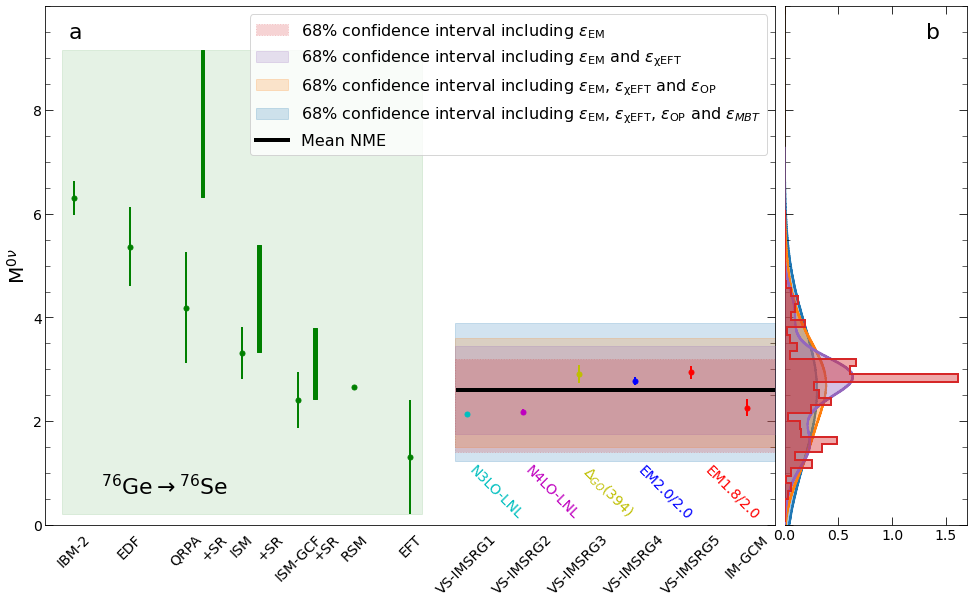}
    \caption{(a) Comparison of \zbb-decay NMEs in $^{76}$Ge from empirical nuclear models and \emph{ab initio} calculations, see \citep{Belley:2023lec} for details. The error bars of phenomenological nuclear models (cf.~Sec.~\ref{sec:models}) reflect the discrepancy of calculations from different groups and the bands show results with the short-range (SR) contributions included (see Secs.~\ref{sec:LOrenorm} and \ref{sec:0nubb_renormalization}). (b) The posterior distribution function of the \zbb NME using a VS-IMSRG emulator with 8188 nonimplausible samples of chiral interactions from which the confidence intervals are extracted. Figure from Ref.~\citep{Belley:2023lec}.}
    \label{fig:Ge76nme}
\end{figure}

\begin{figure}[t]
\includegraphics[width=0.49\textwidth]{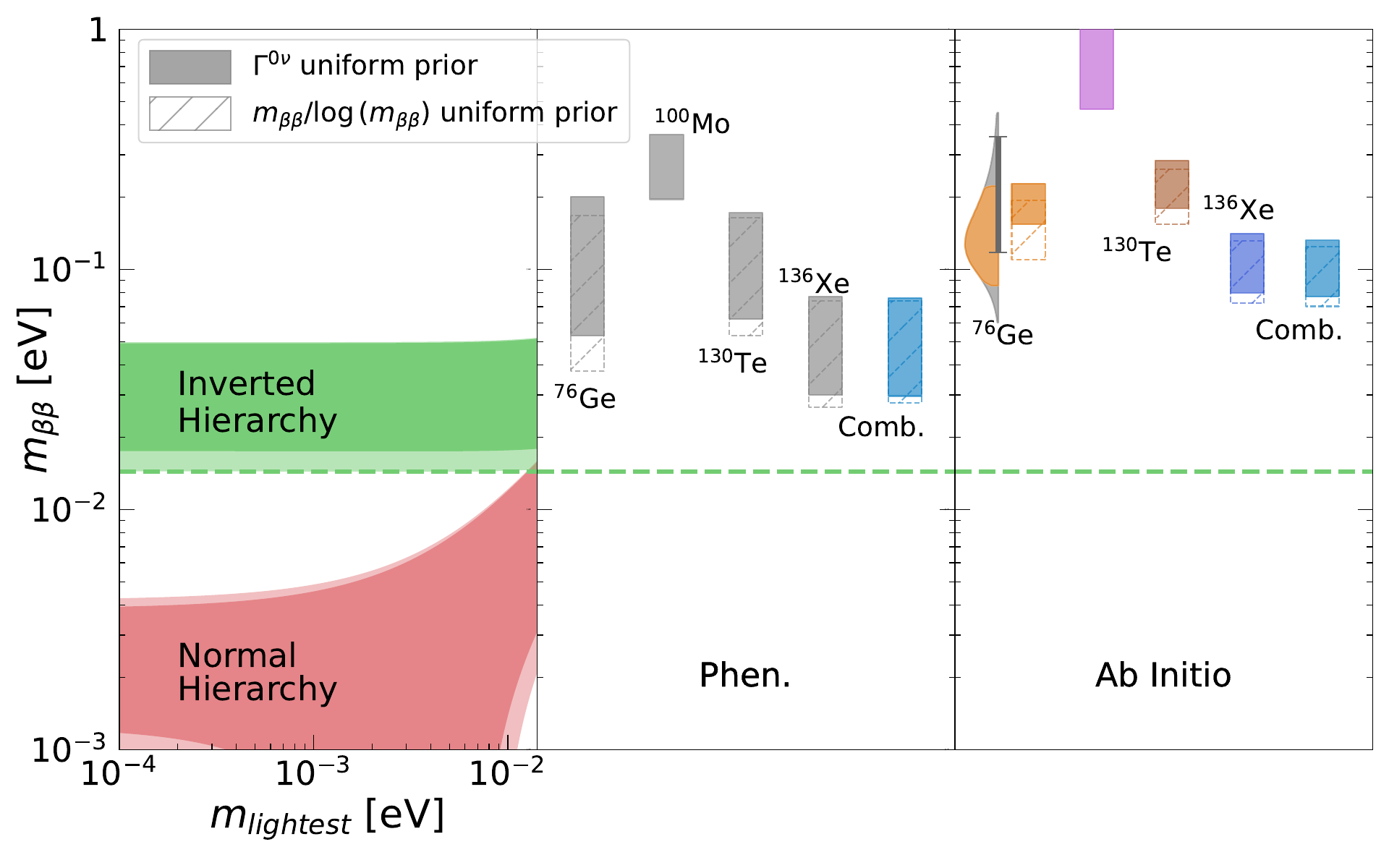} \hfill
\includegraphics[width=0.49\textwidth]{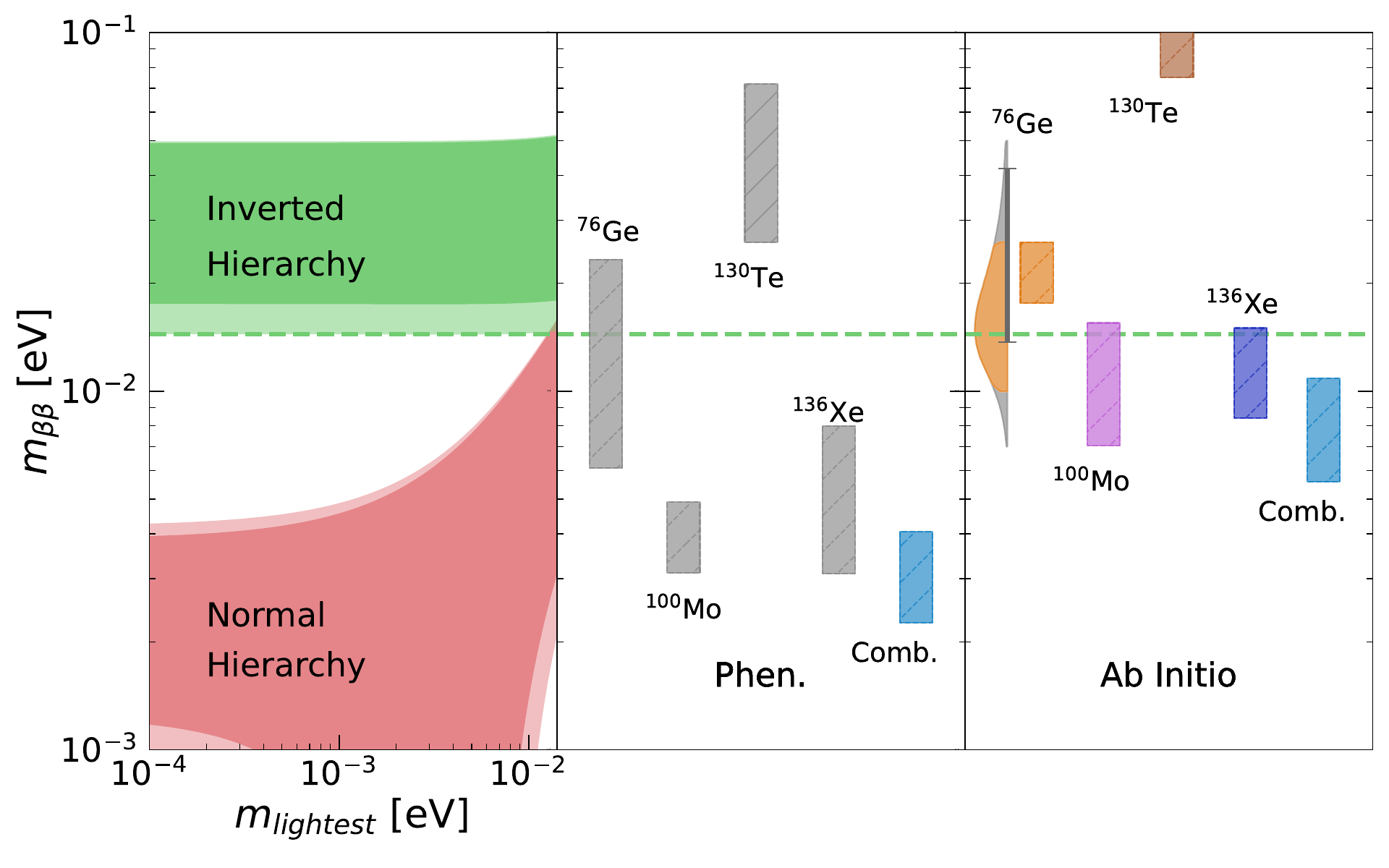}
\caption{
Present ({\it left}) and projected ({\it right}) 90\%
credible intervals  on  $m_{\beta\beta}$, using phenomenological or ab initio NMEs. The bands account for the uncertainties in the nuclear matrix elements. 
Figure from Ref.~ (\cite{Shickele:2026fbg}).  }\label{fig:newlobster}
\end{figure}

In the previous sections, we have given a brief overview of the nuclear models that have been used to compute \zbb NMEs, and their scale and scheme dependence. 
Since the effective interactions and transition operators used in Shell model or DFT calculations must be tuned to spectroscopic and weak transition observables \emph{within each particular many-body approach}, it is not possible to use the same inputs across several methods, and therefore the resulting NMEs cannot really be compared quantitatively. The result is a large spread of predictions and no systematic means to reduce it. This situation is captured by Fig.~9 in Ref.~ (\cite{Agostini:2022zub}). For $^{76}$Ge, up-to-date NMEs for light-neutrino exchange vary by as much as a factor of 4, as illustrated in Fig.~\ref{fig:Ge76nme}, and for $^{136}$Xe, the phenomenological NMEs compiled in Ref.~(\cite{KamLAND-Zen:2024eml}) range from 1.1 to 4.8. In a combined analysis of multiple candidate nuclei, these ranges translate to a factor of 3-4 in the extracted limit on $m_{\beta\beta}$, as shown in Fig.~\ref{fig:newlobster}. 

The combination of systematic EFT inputs with \emph{ab initio} nuclear many-body methods offers a path toward reducing the spread of NME predictions. Since the low-energy constants of the interactions and transition operators do not require empirical adjustment to many-body data, they can be used consistently within a variety of many-body methods, allowing a systematic uncertainty quantification due to many-body truncations, and to reliable predictions of NMEs.
The power of this approach is illustrated for $^{76}$Ge in Fig.~\ref{fig:Ge76nme}. VS-IMSRG calculations of the NMEs for a variety of chiral two- plus three-nucleon interactions yield results between 2 and 3, which turns out to be similar to Shell model calculations with phenomenological Hamiltonians. However, the VS-IMSRG is known to struggle with nuclear collectivity, which plays a significant role in ${}^{76}$Ge, which has a complex structure due to the coexistence and mixing of multiple distinct intrinsic shapes. It would be necessary to go far beyond the practically feasible VS-IMSRG truncations to describe and properly renormalize intrinsically deformed configurations as particle-hole excitations of a spherical reference. Recently, CC and IMSRG-based methods have been developed to explicitly account for intrinsic deformation in nuclei (\cite{Yao18,Yao:2020mw,Hagen:2022tqp}). By incorporating symmetry breaking and restoration, the relevant physics can be captured at the typically available truncation level of these methods, albeit at the cost of increasing the size of the single-particle basis by an order of magnitude due to the lifting of symmetry restrictions. In the IMSRG framework, this is achieved in the IM-GCM approach (\cite{Yao:2020mw,Belley:2023lec}). 
In Fig.~\ref{fig:Ge76nme}, we see that VS-IMSRG and IM-GCM calculations based on the \emph{same Hamiltonian} yield NMEs that differ by approximately 15\%, and using expert knowledge about the methods, one can infer a (conservative) uncertainty associated with the many-body truncation. Similarly, we can incorporate the chiral truncation errors, and by introducing an emulator to sample from the space of chiral LECs, we can derive a statistical posterior probability distribution for the $^{76}$Ge NME \citep{Belley:2023lec} with a proper theoretical uncertainty that is substantially smaller than the spread of the phenomenological calculations. This NME, along with VS-IMSRG NMEs for heavier candidates, is included in the  \emph{ab initio} predictions for the 90\% credible intervals for the neutrino mass $m_{\beta\beta}$ which are shown in Fig.~\ref{fig:newlobster}. 

An important ingredient of NME calculations is the contact term $g_\nu^{\rm NN}$, as discussed in Sec.~\ref{sec:LOrenorm}. In Ref.~(\cite{Wirth:2021pij}), $g_\nu^{\rm NN}$ was fixed in the same position-space regularization as the chiral interaction by fitting to the synthetic amplitude of Eq.~\eqref{eq:sdata}, and the resulting short-range contribution can enhance the NME significantly. Until recently, phenomenological calculations did not include this term, which should be kept in mind when comparing them with \emph{ab initio} results. For select QRPA and Shell Model results, Figure \ref{fig:Ge76nme} explicitly illustrates the effect of the short-range term based on the determinations \citep{Jokiniemi:2021qqv,Jokiniemi:2023ll,Weiss:2021rig}.

The study \citep{Belley:2023lec} identified the greatest sources of uncertainty in the current-generation of nuclear matrix elements. While Refs. \citep{Wirth:2021pij,Castillo25,Chambers-Wall:2025zfw,Shickele:2026fbg} made improvements to the transition operator, e.g., through the inclusion of higher orders in the EFT expansion, the biggest source of uncertainty at the moment are truncation errors in the nuclear many-body methods. Concerted efforts to push CC and IMSRG-based methods to improved truncation levels should lead to a substantial reduction of the uncertainty within the next few years.
In a fully consistent framework, the interactions and transition operators  that are linked by the gauge symmetries of the EFT Lagrangian, e.g. three-nucleon interactions and electroweak two-body currents, should be constructed at the same order, with the same degrees of freedom (pions, nucleons, virtual $\Delta$ resonances, ...) and regulators, and the relevant low-energy constants should be determined from a simultaneous optimization. Any additional transformations, e.g., to dial resolution scales or adapt effective operators to a valence space, must then be applied consistently as well (see Sec.~\ref{sec:scales} and \citep{Todd:2026gy}). 
Even in the most sophisticated \emph{ab initio} calculations included in Figs.~\ref{fig:Ge76nme} and \ref{fig:newlobster}, the input interactions have not been constructed in a fully consistent EFT yet, and the free-space SRG evolution of the decay operator is often omitted, in part by relying on the argument that the short-range contribution can absorb some of the resolution-scale dependence (see Sec.~\ref{sec:0nubb_renormalization}). Since the community is now starting to explore higher-order, three-body contributions to the decay operator \citep{Chambers-Wall:2025zfw}, it is necessary to implement the free-space SRG through the three-body level as well, so that the interplay of the initial EFT three-body terms with SRG-induced terms and the short-range operator can be understood in detail.

\section{Disentangling LNV mechanism in $0\nu\beta\beta$ experiments}\label{Sec:pheno}

\begin{figure}
    \centering
\includegraphics[width=0.9\linewidth]{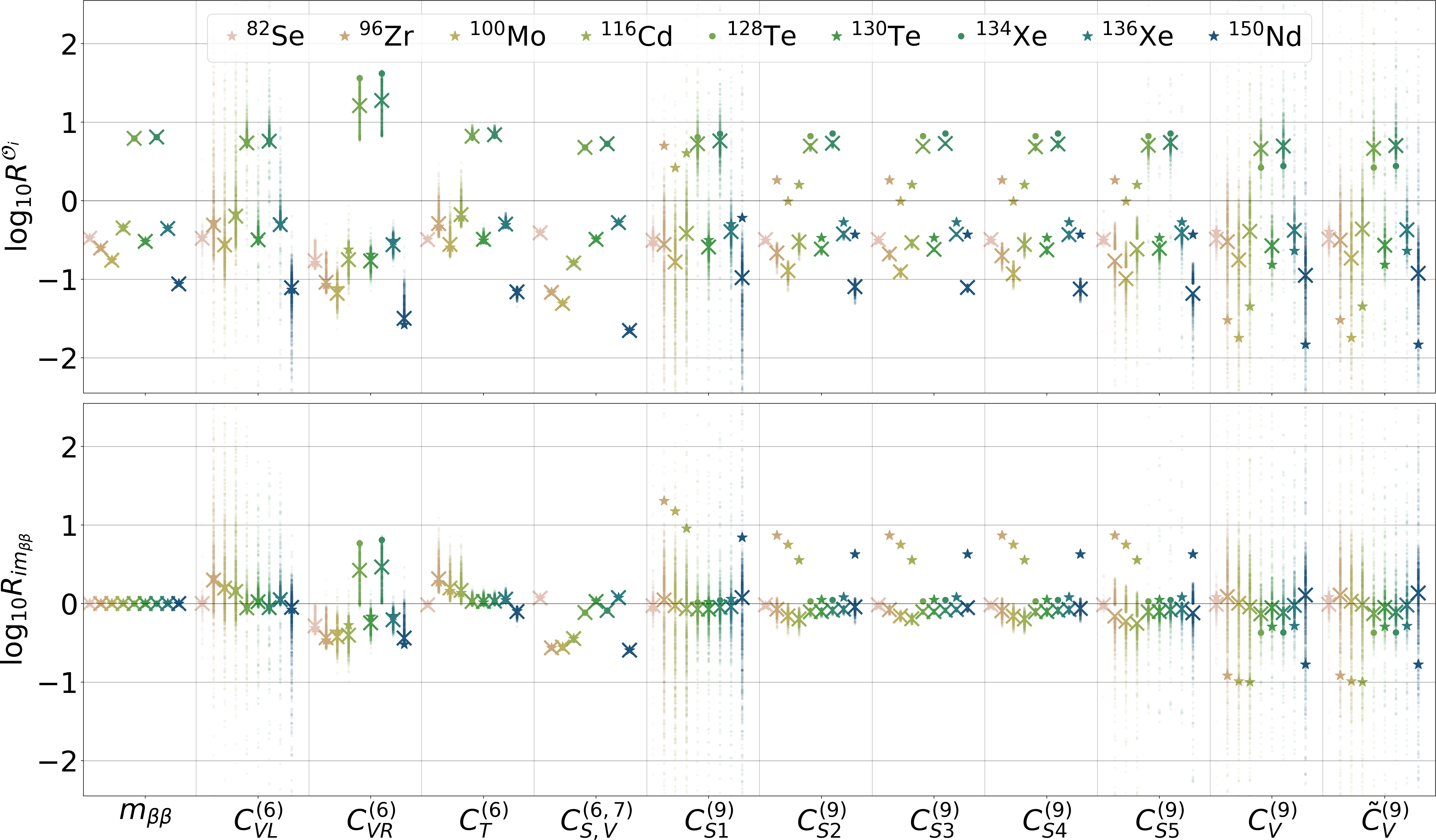}
    \caption{The decay rate ratios $R^{\mathcal O_i}$ (upper plot) and $R_{i\, m_{\beta\beta}}$ (lower plot) for the different operator
groups are shown. The larger markers represent a definite choice of LECs, described in Ref. (\cite{Graf:2022lhj}). Isotopes with large phase space factor are represented by stars. The additional points represent
variations of the different unknown LECs $g_i$ randomly chosen from $[-\sqrt{10}, -1/\sqrt{10}] \times |g_i|$ and
$[\sqrt{10}, 1/\sqrt{10}] \times |g_i|$ except for $g_\nu^{\text{NN}}$, which is varied in a range of $\pm 50\%$. Figure taken from Ref.~(\cite{Graf:2022lhj}).  }
    \label{fig:doubleratio}
\end{figure}

Having discussed in detail all the ingredients and the sources of theoretical uncertainty that affect the $0\nu\beta\beta$ half-life in both the minimal (Eq. \eqref{eq:halflife}) and non-minimal scenarios (Eq.~\eqref{eq:halflifegeneral}), we return to the crucial question of what can be learned from the present and future generation of $0\nu\beta\beta$ experiments. 

We start again from the minimal scenario. In this case, $0\nu\beta\beta$ depends on a single LNV parameter, $m_{\beta\beta}$, which can be expressed in terms of neutrino masses and of the mixing angles and phases of the PMNS matrix, see Eq.~\eqref{eq:mbetabeta}. There is thus a direct connection between $0\nu\beta\beta$ experiments, neutrino oscillation experiments, neutrino mass searches 
and cosmological constraints, which is captured by Fig.~\ref{fig:1}. As we discussed, the NMEs are in this case the leading source of theoretical uncertainty on $m_{\beta\beta}$. 

Fig. \ref{fig:newlobster}, taken from Ref.~(\cite{Shickele:2026fbg}), presents an updated extraction of the limit on $m_{\beta\beta}$ and an analysis of the sensitivity of the next generation of experiments, using projections for 
LEGEND-1000, CUPID, AMoRE-II, SNO+, nEXO, 
NEXT-HD, PandaX-xT, DARWIN
and XLZD (\cite{Agostini:2017jim, LEGEND:2021bnm,Trotta:2024cfl,AMoRE:2024tjb,SNO:2021xpa,nEXO:2021ujk,NEXT:2020amj,PANDA-X:2024dlo,DARWIN:2020jme,XLZD:2024pdv}).  The analysis utilizes NMEs calculated with both phenomenological (\cite{Weiss:2021rig,Ding:2023dnl,Jokiniemi:2021qqv,Kauppinen:2025odt}) and ab initio methods (\cite{Belley:2020ejd,Belley:2023lec,Belley:2023btr}). 
Figure \ref{fig:newlobster} illustrates that, while ab initio NMEs tend to be somewhat smaller than their phenomenological counterparts, a combination of tonne scale experiments will be able to rule out the inverted ordering of neutrino masses, or observe a signal if the inverted ordering is realized in nature and the Weinberg operator is the sole responsible for neutrino mass generation.
The figure reiterates the importance of multiple experiments and of a robust quantification of the NMEs uncertainties, which will require developments in both experiment and theory in the coming years. 
Progress on tonne scale experiments is happening at an exciting time for  neutrino physics. The JUNO experiment, which is currently taking data, could determine the neutrino mass ordering at the $\sim3\sigma$ level in about five years (\cite{JUNO:2024jaw}). Combined with results from HyperKamiokande and DUNE~
(\cite{Hyper-Kamiokande:2025fci,DUNE:2020jqi}),
the definitive determination of the neutrino mass ordering will be in the reach by the first few years of the next decade. Cosmology might deliver the first measurement of the sum $\Sigma$ of neutrino masses (\cite{DESI:2016fyo,SimonsObservatory:2018koc,Euclid:2024imf}), while experiments such as KATRIN and Project 8 will make progress on constraining $m_\beta$ (\cite{Project8:2017nal}). It is thus possible that $0\nu\beta\beta$ and other laboratory and cosmological probes will finally deliver a clear picture of the neutrino sector, or reveal new surprises that will challenge our understanding of particle physics and cosmology (\cite{Bertolez-Martinez:2024wez}).

While the minimal scenario is well motivated, one of the first tasks after a $0\nu\beta\beta$ observation
will be to pin down the BSM mechanism responsible for a signal. In addition to correlations to neutrino oscillation experiments, 
observations in multiple isotopes and the measurement of angular and energy correlations can help disentangle a signal induced by the Weinberg dimension-5 operator from other BSM mechanisms described by  SMEFT or $\nu$SMEFT operators.
Fig. \ref{fig:doubleratio}, taken from Ref.~(\cite{Graf:2022lhj}), illustrates the possibility of using signals in different isotopes to distinguish $m_{\beta\beta}$
from other BSM operators (the notation is similar to Eq.~\eqref{lowenergy6_l2} and \eqref{eq:Lag9}, but we refer to Ref.~(\cite{Graf:2022lhj})
for the exact mapping). This is done by constructing the ratios 
\begin{equation}
   R^{\mathcal O_i}(^A X)= \frac{T^{\mathcal O_i}_{1/2}(^A X)}{T^{\mathcal O_i}_{1/2}(^{76}\text{ Ge})}, \qquad     R_{i \, m_{\beta\beta}} = \frac{  R^{\mathcal O_i}(^A X)}{  R^{m_{\beta\beta}}(^A X)},
\end{equation}
where $T_{1/2}^{\mathcal O_i}$ denotes the half-life in the presence of the LEFT operator $\mathcal O_i$, and the double ratios $R_{i \, m_{\beta\beta}}$
  take $m_{\beta\beta}$ as a reference point.  The ratios $R^{\mathcal O_i}$
and $R_{i \, m_{\beta\beta}}$ are shown, respectively, in the upper and lower panel of Fig.~\ref{fig:doubleratio}, for several isotopes of experimental interest, those marked by a star being the most relevant.  In particular, if $R_{i\, m_{\beta\beta}}$ is close to one for all isotopes, then $\mathcal O_i$
is not distinguishable from $m_{\beta\beta}$. Large deviations from one would on the other hand indicate the possibility to discriminate between the two operators.  
The spread in the ratios arises from the poor knowledge of the LECs affecting the $0\nu\beta\beta$ transition operator in non-standard  mechanisms. Neglecting the LECs uncertainties, several operators, including the vector, scalar and tensor dimension-6 and -7 operators $C^{(6)}_{VL, VR}$, $C^{(6,7)}_{S,V}$ and $C_T^{(6)}$,
and the dimension-9 operator $C_{V}^{(9)}$,
would induce patterns that are incompatible with $m_{\beta\beta}$. The LEC (and nuclear) uncertainties, however, partially wash out these patterns. Fig.~\ref{fig:doubleratio} thus nicely illustrates the necessity to reduce hadronic and nuclear uncertainties in order to unravel $0\nu\beta\beta$ mechanisms.
This is a major goal of the theory community as we get ready for tonne-scale experiments.

\begin{figure}
    \centering
    \includegraphics[width=0.45\linewidth]{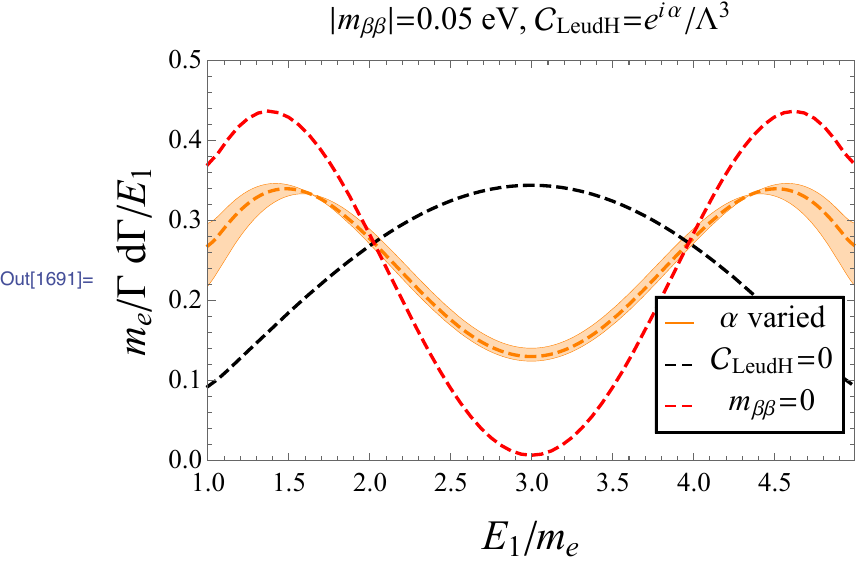}
    \includegraphics[width=0.45\linewidth]{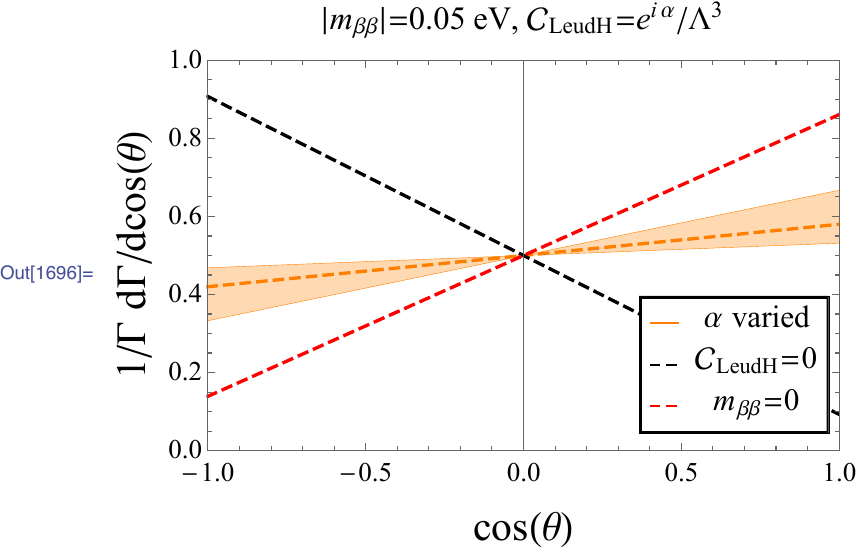}
    \caption{The left and right panels show, respectively, the energy and angular dependence of the inverse half-life for $^{76}$Ge. Here the dashed black  and red lines show the case where only $m_{\beta\beta}$ or $\mathcal C_{Leu\bar dH}$ are nonzero, respectively. Instead the orange bands show the scenario in which $|m_{\beta\beta}| = 0.05$ eV and $\mathcal C_{Leu\bar d H}=e^{i\alpha}/\Lambda^3$ with $\Lambda = 40$ TeV, while we varied over $\alpha$. Figure taken from Ref. (\cite{Cirigliano:2017djv}).}
    \label{fig:angleenergy}
\end{figure}

Fig.~\ref{fig:angleenergy} illustrates the disentangling power of
leptonic observables, such as the single electron energy distribution (left panel) or the distribution with respect to the relative angle between the two electrons. 
We consider here one operator, $C_{LeduH}$, which appears in the left-right symmetric model and induces a neutrino potential with different leptonic structure from $m_{\beta\beta}$, resulting in terms proportional to the phase space factors $G_{02}$ and $G_{03}$. Fig. \ref{fig:angleenergy} considers a BSM scale $\Lambda = 40$ TeV, and studies three scenarios:
$i)$ $m_{\beta \beta}$ dominates (red lines),
$ii)$ $C_{LeduH}$ dominates (black lines),  $iii)$ the two operators give similar contributions (orange bands). For this particular operator, angular and energy distributions would provide clearly discriminating potential. Unfortunately, the number of SMEFT operators that induces phase space factors different from $G_{01}$ is rather limited. Furthermore, in the case of interference, the spectral and angular shapes depend on NMEs and LECs. 
While studies of experimental systematic effects have appeared (\cite{Detwiler:2026oup}), 
a full analysis of the impact of hadronic and nuclear errors on the sensitivity of leptonic observables to different mechanisms has yet to be performed. Radiative corrections could also affect the spectra and EFT calculations have appeared recently (\cite{deVries:2026udq, deVries:2026vtb}).

\begin{figure}
\includegraphics[width=0.47\textwidth]{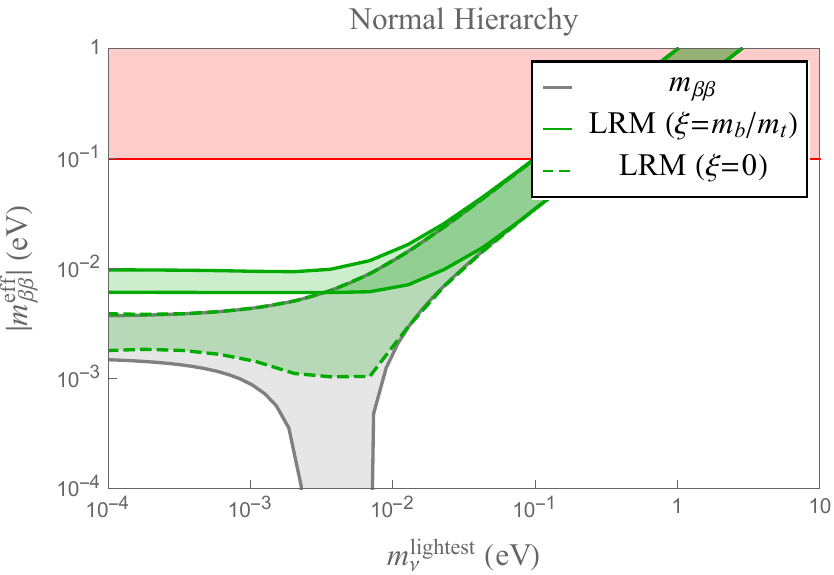}
\includegraphics[width=0.47\textwidth]{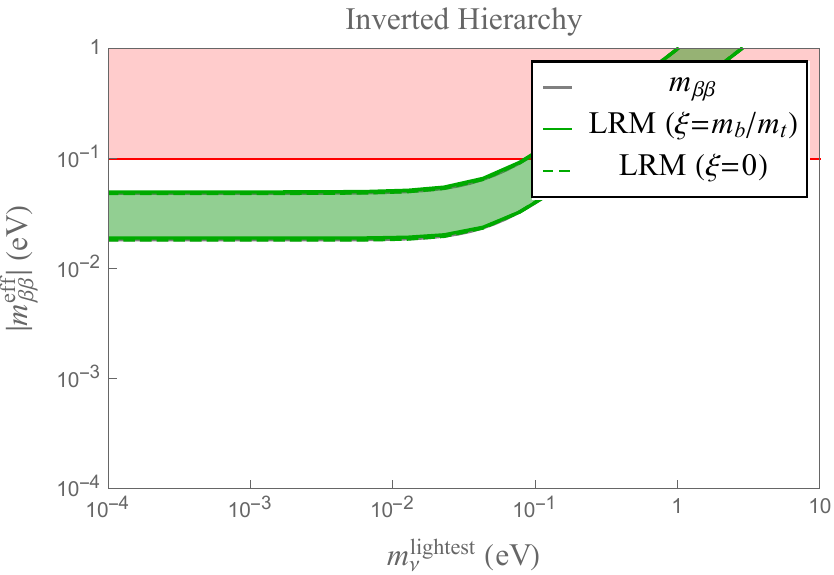}
\caption{
$0\nu\beta\beta$ in the mLRSM model. The plots show
$m_{\beta\beta}^{\rm eff}$, defined in Eq.~\eqref{eq:meffLR}, as a function of the lightest neutrino mass for the normal and inverted hierarchy, respectively. The gray bands depict the contribution from $m_{\beta\beta}$ alone, while the (dashed) green bands show the full mLRSM contribution, for the model parameters discussed in Eq.~\eqref{eq:LRvalues} and two choices of the mixing parameter $\xi$. The red bands indicate existing experimental limits. For these values of the model parameters, dimension-9 operators enhanced by large pionic matrix elements dominate for non-zero $\xi$, leading to a possible $0\nu\beta\beta$ signal even in the normal hierarchy. Figure taken from Ref.~(\cite{Cirigliano:2018yza}).
}\label{fig:LR2}
\end{figure}
 
We finally return to the case of the mLRSM, discussed in Section~\ref{sec:UV}. 
In this case, we introduce the effective parameter 
\begin{equation}\label{eq:meffLR}
m_{\beta\beta}^{\rm eff } = \frac{m_e}{g^2_A V_{ud}^2  \mathcal{M}^{(3)}_\nu G_{01}^{1/2}}\left(T_{1/2}^{0\nu}\right)^{-1/2}\,, 
\end{equation}
where $\mathcal M^{(3)}_\nu$ denotes the combination of Fermi, Gamow-Teller and tensor matrix elements that appear in the standard mechanism. $m_{\beta\beta}^{\rm eff }$ reduces to $m_{\beta\beta}$ if the dimension-7 and -9 operators induced in the mLRSM can be neglected.
Ref.~(\cite{Cirigliano:2018yza}), from which we reproduce Fig.~\ref{fig:LR2}, considered following values for the model parameters
\begin{eqnarray}
    \label{eq:LRvalues}
v_L&=&0.1 \, {\rm eV}\,, \quad v_R=10\, {\rm TeV}\,,\quad V_R^{ud}=V_L^{ud}\,,\quad m_{\Delta_R} = 4\, {\rm TeV}\,,
\quad m_{\nu_{R_1}}= 10\,{\rm TeV}\,,\quad m_{\nu_{R_2}}=12\,{\rm TeV}\,,\quad m_{\nu_{R_3}}=13\,{\rm TeV}\,,
\end{eqnarray}
which correspond to $m_{W_R}\simeq 4.5$ TeV and are consistent with direct collider searches (\cite{Sirunyan:2018wl,ATLAS:2017eqx,ATLAS:2015gtp,CMS:2018agk,CMS:2017pet,ATLAS:2017xqs}).
The analysis took the central values for the mixing angles in the PMNS matrix, and marginalized over the PMNS Majorana phases, the relative phase  $\alpha$ of the $\kappa$ and $\kappa^\prime$ VEVs, and the phase of the $v_L$ VEV. The impact of the mixing parameter $\xi$
is assessed by considering two values,
$\xi=0$ and $\xi=m_b/m_t$. 
Fig.\ \ref{fig:LR2} shows that, for this choice of parameters, dimension-7 and dimension-9 contributions are subdominant for the inverted hierarchy, while they can have a significant impact in the normal hierarchy. By comparing the solid ($\xi=m_b/m_t$) and dashed lines ($\xi=0$), one can see that the contributions proportional to $\xi$ can be dominant even for modest values of $\xi$.
This is due to the enhancement of chiral breaking operators, such as the scalar dimension-9 operators $\mathcal O_{4,5}$, which induce large $\pi\pi$ couplings that can dominate the signal (\cite{Prezeau:2003xn,Cirigliano:2018yza,Li:2020flq}).
Figure \ref{fig:LR2} illustrates how non-minimal scenarios can populate the region between the normal and inverted hierarchy in Fig.~\ref{fig:1}, so that a $0\nu\beta\beta$ measurement, together with an observation of $m_{\text{lightest}}$ and/or a determination of the mass ordering could overconstrain the system and lead to the discovery of BSM physics.

The identification of the LNV mechanism will greatly benefit from the direct observation of new degrees of freedom at colliders and with rare meson decays (\cite{deVries:2026ujz, Graf:2026gfx}). The study of the interplay between $0\nu\beta\beta$ and colliders searches at the LHC   (\cite{Deppisch:2015qwa,Peng:2015haa,Lindner:2016lpp,Cai:2017mow,Ruiz:2017nip,Graesser:2022nkv,Li:2024djp,Fridell:2023rtr}), at future LHC far-detector experiments and neutrino oscillation experiments (\cite{deVries:2024mla,Braat:2026wgm}),
and at the Electron-Ion-Collider (\cite{Batell:2022ogj,UrrutiaQuiroga:2026yee}) is a rich
field of study, which will continue to develop. As some of these studies go beyond the EFT paradigm, we refrain here from a more complete discussion of these works.

\section{Conclusion}

Neutrinoless double beta decay is one of the most sensitive probes of lepton number violation, and the only one that can access lepton number violation induced by the masses of light Majorana neutrinos. The observation of neutrinoless double beta decay will demonstrate that neutrinos are Majorana particles, 
and it could shed light on other important open problems in particle physics, such as the origin of the matter-antimatter asymmetry in the Universe.  
The current generation of experiments constrains the double beta half-lives at the impressive level of $10^{24}$-$10^{26}$ yr. The next generation of tonne-scale experiments will reach half-lives of $10^{28}$ yr, thus probing the full inverted ordering region, if lepton number violation is solely induced 
by the Majorana masses of active neutrinos. 

In this chapter, we discussed the theoretical challenges that underlie the interpretation of neutrinoless double beta decay experiments. 
We described a framework based on Effective Field Theories, which allow to factorize contributions to $0\nu\beta\beta$  arising from the different energy scales and degrees of freedom contributing to the problem.
In the EFT approach, one can systematically catalogue LNV mechanisms that go beyond the minimal light Majorana neutrino exchange, and derive the LNV hadronic interactions that these mechanisms induce between electrons, nucleons and pions. We then reviewed the construction of the $0\nu\beta\beta$ transition operators in minimal and non-minimal mechanisms, and discussed the role that nonperturbative techniques, such as lattice QCD or methods inspired by dispersive theory, are playing and will play to determine the low-energy couplings in the pion, single nucleon and two-nucleon sectors. 
We then gave a broad overview of the nuclear many-body methods that are used to calculate the nuclear matrix elements of double-beta operators, and concluded with a discussion of the phenomenological implications of $0\nu\beta\beta$ experiments in the broader context of neutrino physics and of searches for physics beyond the Standard Model. 
Looking forward to the tonne-scale and beyond the tonne-scale experiments, an important task for the nuclear theory community will be to bring the uncertainties on nuclear matrix elements under control. This will require developments in lattice QCD, for more robust determinations of short-range LNV nucleon-nucleon couplings, chiral EFT, for the construction of  transition operators at higher order, and especially in many-body nuclear theory, where the combination of ab initio methods,  chiral interactions and the development of robust uncertainty quantification techniques 
promises to deliver nuclear matrix elements with reliable theoretical errors.  
The knowledge of these matrix elements is crucial for the extraction of fundamental LNV parameters, such as $m_{\beta\beta}$, from $0\nu\beta\beta$ experiments, and to identify the mechanism of lepton number violation, by comparing $0\nu\beta\beta$ experiments with other probes of neutrino masses and beyond-the-Standard Model physics.

\section*{Acknowledgments}
This material is based upon work supported by the US Department of Energy under Contracts No. DE-SC0021027 (S.~P.), DE-SC0023516 and DE-SC002315 (SciDAC NUCLEI Collaboration) (H.~H.), J.~d.~V. is funded by the Dutch Research Council (NWO) in the form of a VIDI grant and by the European Union (ERC, CRUNS, 101230525). 
Views and opinions expressed are, however,  those of the author(s) only and do not necessarily reflect those of the European Union or the European Research Council. Neither the European Union nor the granting authority can be held responsible for them.
E.M. is supported by the U.S. Department of Energy Office and by the Laboratory Directed Research and Development (LDRD) program of Los Alamos National Laboratory under project numbers 20230047DR and 20250164ER. Los Alamos National Laboratory is operated by Triad National Security, LLC, for the National Nuclear Security Administration of the U.S. Department of Energy (Contract No. 89233218CNA000001).
This project is supported in part by the National Science Foundation (NSF) FRHTP program under award No.  PHY-2402275.
We thank the Nuclear Theory for New Physics Topical Collaboration, supported by the U.S.~Department of Energy under contract DE-SC0023663, for fostering dynamic collaborations.

\bibliographystyle{Harvard}
\bibliography{reference}

@Article{Coraggio:2012,
     title={Effective shell-model hamiltonians from realistic nucleon-nucleon potentials within a perturbative approach},
     author    = {L. Coraggio and A. Covello and A. Gargano and N. Itaco and T. T. S. Kuo},
     journal   = {Ann. Phys. (NY)},
     volume    = {327},
     issue    = {9},
     year      = {2012},
  pages = {2125},
  numpages = {27}
}

@article{Coraggio26,
  title = {Renormalization of the shell-model neutrinoless double-$\ensuremath{\beta}$ decay operator starting from effective field theory},
  author = {Coraggio, L. and De Gregorio, G. and Lyu, S. L. and Itaco, N.},
  journal = {Phys. Rev. C},
  volume = {114},
  issue = {4},
  pages = {044313},
  numpages = {12},
  year = {2026},
  month = {Oct},
  publisher = {American Physical Society},
  doi = {10.1103/nqgq-2qgk}
}

@article{DESI:2024mwx,
    author = "Adame, A. G. and others",
    collaboration = "DESI",
    title = "{DESI 2024 VI: cosmological constraints from the measurements of baryon acoustic oscillations}",
    eprint = "2404.03002",
    archivePrefix = "arXiv",
    primaryClass = "astro-ph.CO",
    reportNumber = "FERMILAB-PUB-24-0154-PPD",
    doi = "10.1088/1475-7516/2025/02/021",
    journal = "JCAP",
    volume = "02",
    pages = "021",
    year = "2025"
}

@article{Wang:2026kje,
    author = "Wang, Y. K. and Yang, Y. L. and Zhao, P. W.",
    title = "{Reducing the short-range uncertainty in the nuclear matrix elements for neutrinoless double-\(\beta\) decay}",
    doi = "10.1103/xd9n-4gwf",
    journal = "Phys. Rev. C",
    volume = "114",
    number = "1",
    pages = "L011301",
    year = "2026"
}

@article{deVries:2026ujz,
    author = "de Vries, J. and Fajfer, S. and Leal, L. P. S. and Sumensari, O. and Funchal, R. Zukanovich",
    title = "{Neutrinoless Double-Beta Decays from Operator Mixing}",
    eprint = "2608.07657",
    archivePrefix = "arXiv",
    primaryClass = "hep-ph",
    month = "8",
    year = "2026"
}

@article{Graf:2026gfx,
    author = "Gr{\'a}f, Luk{\'a}{\v{s}} and Hati, Chandan and Mart{\'\i}n-Gal{\'a}n, Ana and Scholer, Oliver",
    title = "{Flavorful Lepton-Number-Violating SMEFT: Loop Mixing, $0\nu\beta\beta$ and Rare Meson Decays}",
    eprint = "2609.28382",
    archivePrefix = "arXiv",
    primaryClass = "hep-ph",
    month = "9",
    year = "2026"
}

@article{Green:2024xbb,
    author = "Green, Daniel and Meyers, Joel",
    title = "{Cosmological preference for a negative neutrino mass}",
    eprint = "2407.07878",
    archivePrefix = "arXiv",
    primaryClass = "astro-ph.CO",
    doi = "10.1103/PhysRevD.111.083507",
    journal = "Phys. Rev. D",
    volume = "111",
    number = "8",
    pages = "083507",
    year = "2025"
}

@article{Craig:2024tky,
    author = "Craig, Nathaniel and Green, Daniel and Meyers, Joel and Rajendran, Surjeet",
    title = "{No {\ensuremath{\nu}}s is Good News}",
    eprint = "2405.00836",
    archivePrefix = "arXiv",
    primaryClass = "astro-ph.CO",
    reportNumber = "FERMILAB-PUB-24-0492-SQMS-V",
    doi = "10.1007/JHEP09(2024)097",
    journal = "JHEP",
    volume = "09",
    pages = "097",
    year = "2024"
}

@article{VanGoffrier:2024lmo,
    author = "Van Goffrier, Graham",
    title = "{Improved precision calculation of the 0{\ensuremath{\nu}}{\ensuremath{\beta}}{\ensuremath{\beta}} contact term within chiral effective field theory}",
    eprint = "2412.08638",
    archivePrefix = "arXiv",
    primaryClass = "hep-ph",
    doi = "10.1103/PhysRevD.111.055033",
    journal = "Phys. Rev. D",
    volume = "111",
    number = "5",
    pages = "055033",
    year = "2025"
}

@article{Drewes:2016lqo,
    author = "Drewes, Marco and Eijima, Shintaro",
    title = "{Neutrinoless double $\beta$ decay and low scale leptogenesis}",
    eprint = "1606.06221",
    archivePrefix = "arXiv",
    primaryClass = "hep-ph",
    reportNumber = "TUM-HEP-1049-16",
    doi = "10.1016/j.physletb.2016.09.054",
    journal = "Phys. Lett. B",
    volume = "763",
    pages = "72--79",
    year = "2016"
}

@article{Hernandez:2016kel,
    author = "Hern{\'a}ndez, P. and Kekic, M. and L{\'o}pez-Pav{\'o}n, J. and Racker, J. and Salvado, J.",
    title = "{Testable Baryogenesis in Seesaw Models}",
    eprint = "1606.06719",
    archivePrefix = "arXiv",
    primaryClass = "hep-ph",
    doi = "10.1007/JHEP08(2016)157",
    journal = "JHEP",
    volume = "08",
    pages = "157",
    year = "2016"
}

@article{deVries:2024rfh,
    author = "de Vries, J. and Drewes, M. and Georis, Y. and Klari{\'c}, J. and Plakkot, V.",
    title = "{Confronting the low-scale seesaw and leptogenesis with neutrinoless double beta decay}",
    eprint = "2407.10560",
    archivePrefix = "arXiv",
    primaryClass = "hep-ph",
    reportNumber = "IRMP-CP3-24-20, ZTF-EP-24-10",
    doi = "10.1007/JHEP05(2025)090",
    journal = "JHEP",
    volume = "05",
    pages = "090",
    year = "2025"
}

@article{Barea:2015zfa,
    author = "Barea, J. and Kotila, J. and Iachello, F.",
    title = "{Limits on sterile neutrino contributions to neutrinoless double beta decay}",
    eprint = "1509.01925",
    archivePrefix = "arXiv",
    primaryClass = "hep-ph",
    doi = "10.1103/PhysRevD.92.093001",
    journal = "Phys. Rev. D",
    volume = "92",
    pages = "093001",
    year = "2015"
}

@article{Faessler:2014kka,
    author = "Faessler, Amand and Gonz{\'a}lez, Marcela and Kovalenko, Sergey and {\v{S}}imkovic, Fedor",
    title = "{Arbitrary mass Majorana neutrinos in neutrinoless double beta decay}",
    eprint = "1408.6077",
    archivePrefix = "arXiv",
    primaryClass = "hep-ph",
    doi = "10.1103/PhysRevD.90.096010",
    journal = "Phys. Rev. D",
    volume = "90",
    number = "9",
    pages = "096010",
    year = "2014"
}

@article{Blennow:2010th,
    author = "Blennow, Mattias and Fernandez-Martinez, Enrique and Lopez-Pavon, Jacobo and Menendez, Javier",
    title = "{Neutrinoless double beta decay in seesaw models}",
    eprint = "1005.3240",
    archivePrefix = "arXiv",
    primaryClass = "hep-ph",
    reportNumber = "MPP-2010-40, IFT-UAM-CSIC-10-26, FTUAM-10-06, EURONU-WP6-10-18",
    doi = "10.1007/JHEP07(2010)096",
    journal = "JHEP",
    volume = "07",
    pages = "096",
    year = "2010"
}

@article{Dekens:2023iyc,
    author = "Dekens, Wouter and de Vries, Jordy and Mereghetti, Emanuele and Men{\'e}ndez, Javier and Soriano, Pablo and Zhou, Guanghui",
    title = "{Neutrinoless double-{\ensuremath{\beta}} decay in the neutrino-extended standard model}",
    eprint = "2303.04168",
    archivePrefix = "arXiv",
    primaryClass = "hep-ph",
    reportNumber = "LA-UR-23-22287, INT-PUB-23-009",
    doi = "10.1103/PhysRevC.108.045501",
    journal = "Phys. Rev. C",
    volume = "108",
    number = "4",
    pages = "045501",
    year = "2023"
}

@article{Dekens:2024hlz,
    author = "Dekens, W. and de Vries, J. and Castillo, D. and Men{\'e}ndez, J. and Mereghetti, E. and Plakkot, V. and Soriano, P. and Zhou, G.",
    title = "{Neutrinoless double beta decay rates in the presence of light sterile neutrinos}",
    eprint = "2402.07993",
    archivePrefix = "arXiv",
    primaryClass = "hep-ph",
    reportNumber = "LA-UR-24-21117, INT-PUB-24-007",
    doi = "10.1007/JHEP09(2024)201",
    journal = "JHEP",
    volume = "09",
    pages = "201",
    year = "2024"
}

@article{Bolton:2019pcu,
    author = "Bolton, Patrick D. and Deppisch, Frank F. and Bhupal Dev, P. S.",
    title = "{Neutrinoless double beta decay versus other probes of heavy sterile neutrinos}",
    eprint = "1912.03058",
    archivePrefix = "arXiv",
    primaryClass = "hep-ph",
    doi = "10.1007/JHEP03(2020)170",
    journal = "JHEP",
    volume = "03",
    pages = "170",
    year = "2020"
}

@article{Cirigliano:2024ccq,
    author = "Cirigliano, Vincenzo and Dekens, Wouter and Urrutia Quiroga, Sebasti{\'a}n",
    title = "{Neutrinoless double {\ensuremath{\beta}} decay with light sterile neutrinos: the contact terms}",
    eprint = "2412.10497",
    archivePrefix = "arXiv",
    primaryClass = "hep-ph",
    reportNumber = "INT-PUB-24-064",
    doi = "10.1007/JHEP04(2025)181",
    journal = "JHEP",
    volume = "04",
    pages = "181",
    year = "2025"
}

@article{Coraggio24,
  title = {The renormalization of the shell-model Gamow-Teller operator starting from effective field theory for nuclear systems},
  author = {Coraggio, L. and Itaco, N. and De Gregorio, G. and Gargano, A. and Cheng, Z. H. and Ma, Y. Z. and Xu, F. R. and Viviani, M.},
  journal = {Phys. Rev. C},
  volume = {109},
  issue = {1},
  pages = {014301},
  numpages = {13},
  year = {2024},
  month = {Jan},
  publisher = {American Physical Society}
}

@article{Coraggio19,
  title = {Renormalization of the Gamow-Teller operator within the realistic shell model},
  author = {Coraggio, L. and De Angelis, L. and Fukui, T. and Gargano, A. and Itaco, N. and Nowacki, F.},
  journal = {Phys. Rev. C},
  volume = {100},
  issue = {1},
  pages = {014316},
  numpages = {15},
  year = {2019},
  month = {Jul},
  publisher = {American Physical Society},
  doi = {10.1103/PhysRevC.100.014316},
}

@article{Coraggio17,
  title = {Calculation of Gamow-Teller and two-neutrino double-$\ensuremath{\beta}$ decay properties for $^{130}\mathrm{Te}$ and $^{136}\mathrm{Xe}$ with a realistic nucleon-nucleon potential},
  author = {Coraggio, L. and De Angelis, L. and Fukui, T. and Gargano, A. and Itaco, N.},
  journal = {Phys. Rev. C},
  volume = {95},
  issue = {6},
  pages = {064324},
  numpages = {9},
  year = {2017},
  month = {Jun},
  publisher = {American Physical Society},
  doi = {10.1103/PhysRevC.95.064324},
}

@article{Holt13,
  title = {Effective double-$\ensuremath{\beta}$-decay operator for ${}^{76}$Ge and ${}^{82}$Se},
  author = {Holt, Jason D. and Engel, Jonathan},
  journal = {Phys. Rev. C},
  volume = {87},
  issue = {6},
  pages = {064315},
  numpages = {7},
  year = {2013},
  month = {Jun},
  publisher = {American Physical Society},
  doi = {10.1103/PhysRevC.87.064315},
}

@article{Song91,
  author = {Song, H. Q. and Wu, H. F. and Kuo, T. T. S.},
  journal = {Phys. Lett. B},
  volume = {259},
  pages = {229},
  year = {1991},
}

@article{Kuo71,
     author    = {T. T. S. Kuo and S. Y. Lee and K. F. Ratcliff},
     journal   = {Nucl. Phys. A},
     volume    = {176},
     year      = {1971},
     pages     = {65}
}

@article{Kuo66,
     author    = {T. T. S. Kuo and G. E. Brown},
     journal   = {Nucl. Phys.},
     volume    = {85},
     year      = {1966},
     pages     = {40}
}

@article{Arima88,
     author    = {Arima, A. and Shimizu, K. and Bentz, W.},
     journal   = {Adv. Nucl. Phys.},
     volume    = {18},
     pages     = {1},
     year      = {2003}
}

@article{Towner83,
  author = {Towner, I. S. and Khanna, K. F. C.},
  journal = {Nucl. Phys. A},
  volume = {399},
  pages = {334},
  year = {1983},
}

@article{Towner87,
  author = {Towner, I. S.},
  journal = {Phys. Rep.},
  volume = {155},
  pages = {263},
  year = {1987},
}

@article{Arima74,
author = {Shimizu, K. and Ichimura, M. and Arima, A.},
journal = {Nucl. Phys. A},
volume = {226},
pages = {282},
year = {1974}
}

@article{Yoshida13,
  author = {Yoshida, N. and Iachello, F.},
  journal = {Prog. Theor. Exp. Phys.},
     year  = "2013",
     issue = {4},
     pages = "043D201"}

@article{Suhonen19,
  author = {Suhonen, Jouni and Kostensalo, Joel},
  journal = {Frontiers in Physics},
  volume = {7},
  pages = {29},
  year = {2019}
}

@article{Barea15,
  title = {$0\ensuremath{\nu}\ensuremath{\beta}\ensuremath{\beta}$},
  author = {Barea, J. and Kotila, J. and Iachello, F.},
  journal = {Phys. Rev. C},
  volume = {91},
  issue = {3},
  pages = {034304},
  numpages = {11},
  year = {2015},
  month = {Mar},
  publisher = {American Physical Society},
  doi = {10.1103/PhysRevC.91.034304},
}

@article{Martinez-Pinedo96,
  title = {Effective ${g}_{A}$ in the $\mathrm{pf}$ shell},
  author = {Mart\'{\i}nez-Pinedo, G. and Poves, A. and Caurier, E. and Zuker, A. P.},
  journal = {Phys. Rev. C},
  volume = {53},
  issue = {6},
  pages = {R2602--R2605},
  numpages = {0},
  year = {1996},
  month = {Jun},
  publisher = {American Physical Society},
}

@article{Ejiri83,
author = {Hiroyasu Ejiri},
journal = {Nucl. Phys. A},
volume = {396},
pages = {181},
year = {1983}
}

@article{Suhonen13,
title = {Probing the quenching of gA by single and double beta decays},
journal = {Phys. Lett. B},
volume = {725},
number = {1},
pages = {153-157},
year = {2013},
author = {Jouni Suhonen and Osvaldo Civitarese},
}

@article{Tomoda91,
  title = {Double beta decay},
  author = {Tomoda, T.},
  journal = {Rep. Prog. Phys.},
  volume = {54},
  pages = {53},
  numpages = {74},
  year = {1991},
}

@article{Jiao19,
  title = {Union of rotational and vibrational modes in generator-coordinate-type calculations, with application to neutrinoless double-$\ensuremath{\beta}$ decay},
  author = {Jiao, Changfeng and Johnson, Calvin W.},
  journal = {Phys. Rev. C},
  volume = {100},
  issue = {3},
  pages = {031303},
  numpages = {6},
  year = {2019},
  month = {Sep},
  publisher = {American Physical Society},
  doi = {10.1103/PhysRevC.100.031303},
}

@article{deVries:2026vtb,
    author = "de Vries, Jordy and Mereghetti, Emanuele and Morabit, Saad el and Sandner, Stefan",
    title = "{Radiative corrections to double-$\beta$ decay and their impact on experimental analyses}",
    eprint = "2610.28742",
    archivePrefix = "arXiv",
    primaryClass = "hep-ph",
    month = "10",
    year = "2026"
}

@article{deVries:2026udq,
    author = "de Vries, Jordy and Mereghetti, Emanuele and Morabit, Saad el and Sandner, Stefan",
    title = "{Radiative Corrections to Two-Neutrino Double-Beta Decay}",
    eprint = "2603.23592",
    archivePrefix = "arXiv",
    primaryClass = "hep-ph",
    reportNumber = "LA-UR-26-22239",
    doi = "10.1103/gbjc-wsdn",
    journal = "Phys. Rev. Lett.",
    volume = "137",
    number = "7",
    pages = "072501",
    year = "2026"
}

@article{Castillo25,
title = {Neutrinoless $\beta \beta$ decay nuclear matrix elements complete up to N2LO in heavy nuclei},
journal = {Physics Letters B},
volume = {860},
pages = {139181},
year = {2025},
issn = {0370-2693},
doi = {https://doi.org/10.1016/j.physletb.2024.139181},
author = {Daniel Castillo and Lotta Jokiniemi and Pablo Soriano and Javier Menéndez},
}

@article{Senkov13,
  title = {Neutrinoless double-$\ensuremath{\beta}$ decay of ${}^{48}$Ca in the shell model: Closure versus nonclosure approximation},
  author = {Sen'kov, R. A. and Horoi, M.},
  journal = {Phys. Rev. C},
  volume = {88},
  issue = {6},
  pages = {064312},
  numpages = {8},
  year = {2013},
  month = {Dec},
  publisher = {American Physical Society},
  doi = {10.1103/PhysRevC.88.064312},
}

@article{Wu85,
  author = {Wu, H. F. and Song, H. Q. and Kuo, T. T. S. and Cheng, W. K. and Strottman, D.},
  journal = {Phys. Lett. B},
  volume = {162},
  pages = {227},
  year = {1985},
}

@article{Neacsu:2012id,
    author = "Neacsu, Andrei and Stoica, Sabin and Horoi, Mihai",
    title = "{Fast, Efficient Calculations of the Two-Body Matrix Elements of the Transition Operators for Neutrinoless Double Beta Decay}",
    eprint = "1208.5728",
    archivePrefix = "arXiv",
    primaryClass = "nucl-th",
    doi = "10.1103/PhysRevC.86.067304",
    journal = "Phys. Rev. C",
    volume = "86",
    pages = "067304",
    year = "2012"
}

@Article{Miller76,
     author    = {Miller, Gerald A. and Spencer, James E.},
     journal   = {Ann. Phys. (NY)},
     volume    = {100},
     year      = {1976},
  pages = {562},
  numpages = {45}
}

@article{Coraggio20d,
 title   = {Short-range correlations for $0 \nu \beta\beta$ decay and low-momentum $NN$ potentials},
 author  = {Coraggio, L. and Itaco, N. and Mancino, R.},
 journal = {J. Phys. Conf. Ser.},
 volume  = {1643},
 year    = {2020},
 pages   = {012124}
}

@article{Clark72,
  title = {Embedding of the Brueckner Approximation in the Extended Jastrow Scheme},
  author = {Clark, J. W. and Ristig, M. L.},
  journal = {Phys. Rev. C},
  volume = {7},
  issue = {5},
  pages = {1792--1803},
  numpages = {0},
  year = {1973},
  month = {May},
  publisher = {American Physical Society},
  doi = {10.1103/PhysRevC.7.1792}
}

@Article{Brueckner54,
     author    = {K. A. Brueckner and C. A. Levinson and H. M. Mahmoud},
     journal   = {Phys. Rev.},
     volume    = {95},
     year      = {1954},
     pages     = {217}
}

@article{Kortelainen07,
  author = {Kortelainen, M. and Civitarese, O. and Suhonen, J. and Toivanen, J.},
  journal = {Phys. Lett. B},
  volume = {647},
  pages = {128},
  year = {2007}
}

@Article{Bethe71,
     author    = "H. A. Bethe",
     journal   = "Annu. Rev. Nucl. Sci.",
     volume    = "21",
     year      = "1971",
     pages     = "93"}

@article{Wang19,
title = {Comparison between variational Monte Carlo and shell model calculations of neutrinoless double beta decay matrix elements in light nuclei},
journal = {Physics Letters B},
volume = {798},
pages = {134974},
year = {2019},
issn = {0370-2693},
doi = {https://doi.org/10.1016/j.physletb.2019.134974},
author = {X.B. Wang and A.C. Hayes and J. Carlson and G.X. Dong and E. Mereghetti and S. Pastore and R.B. Wiringa},
}

@article{Coraggio22,
  title = {Shell-model calculation of $^{100}\mathrm{Mo}$ double-$\ensuremath{\beta}$ decay},
  author = {Coraggio, L. and Itaco, N. and De Gregorio, G. and Gargano, A. and Mancino, R. and Nowacki, F.},
  journal = {Phys. Rev. C},
  volume = {105},
  issue = {3},
  pages = {034312},
  numpages = {13},
  year = {2022},
  month = {Mar},
  publisher = {American Physical Society},
  doi = {10.1103/PhysRevC.105.034312},
}

@article{Coraggio20,
  title = {Calculation of the neutrinoless double-$\ensuremath{\beta}$ decay matrix element within the realistic shell model},
  author = {Coraggio, L. and Gargano, A. and Itaco, N. and Mancino, R. and Nowacki, F.},
  journal = {Phys. Rev. C},
  volume = {101},
  issue = {4},
  pages = {044315},
  numpages = {12},
  year = {2020},
  month = {Apr},
  publisher = {American Physical Society},
  doi = {10.1103/PhysRevC.101.044315},
}

@article{Brown15,
  title = {Evaluation of the theoretical nuclear matrix elements for $\ensuremath{\beta}\ensuremath{\beta}$ decay of $^{76}\mathrm{Ge}$},
  author = {Brown, B. A. and Fang, D. L. and Horoi, M.},
  journal = {Phys. Rev. C},
  volume = {92},
  issue = {4},
  pages = {041301},
  numpages = {5},
  year = {2015},
  month = {Oct},
}

@article{Neacsu15,
  title = {Shell model studies of the $^{130}\mathrm{Te}$ neutrinoless double-$\ensuremath{\beta}$ decay},
  author = {Neacsu, Andrei and Horoi, Mihai},
  journal = {Phys. Rev. C},
  volume = {91},
  issue = {2},
  pages = {024309},
  numpages = {9},
  year = {2015},
  month = {Feb},
  publisher = {American Physical Society},
  doi = {10.1103/PhysRevC.91.024309},
}

@article{Horoi13b,
  title = {Shell-Model Analysis of the $^{136}\mathrm{Xe}$ Double Beta Decay Nuclear Matrix Elements},
  author = {Horoi, M. and Brown, B. A.},
  journal = {Phys. Rev. Lett.},
  volume = {110},
  issue = {22},
  pages = {222502},
  numpages = {5},
  year = {2013},
  month = {May},
  publisher = {American Physical Society},
  doi = {10.1103/PhysRevLett.110.222502},
}

@article{Menendez09a,
  title = {Occupancies of individual orbits, and the nuclear matrix element of the $^{76}\mathrm{Ge}$ neutrinoless $\ensuremath{\beta}\ensuremath{\beta}$ decay},
  author = {Men\'endez, J. and Poves, A. and Caurier, E. and Nowacki, F.},
  journal = {Phys. Rev. C},
  volume = {80},
  issue = {4},
  pages = {048501},
  numpages = {4},
  year = {2009},
  month = {Oct},
  publisher = {American Physical Society},
  doi = {10.1103/PhysRevC.80.048501},
}

@article{Jiao18,
  title = {Neutrinoless double-$\ensuremath{\beta}$ decay of $^{124}\mathrm{Sn}$, $^{130}\mathrm{Te}$, and $^{136}\mathrm{Xe}$ in the Hamiltonian-based generator-coordinate method},
  author = {Jiao, C. F. and Horoi, M. and Neacsu, A.},
  journal = {Phys. Rev. C},
  volume = {98},
  issue = {6},
  pages = {064324},
  numpages = {7},
  year = {2018},
  month = {Dec},
  publisher = {American Physical Society},
  doi = {10.1103/PhysRevC.98.064324},
}

@article{Yao18,
  title = {Generator-coordinate reference states for spectra and $0\ensuremath{\nu}\ensuremath{\beta}\ensuremath{\beta}$ decay in the in-medium similarity renormalization group},
  author = {Yao, J. M. and Engel, J. and Wang, L. J. and Jiao, C. F. and Hergert, H.},
  journal = {Phys. Rev. C},
  volume = {98},
  issue = {5},
  pages = {054311},
  numpages = {11},
  year = {2018},
  month = {Nov},
  publisher = {American Physical Society},
  doi = {10.1103/PhysRevC.98.054311},
}

@article{Jiao17,
  title = {Neutrinoless double-$\ensuremath{\beta}$ decay matrix elements in large shell-model spaces with the generator-coordinate method},
  author = {Jiao, C. F. and Engel, J. and Holt, J. D.},
  journal = {Phys. Rev. C},
  volume = {96},
  issue = {5},
  pages = {054310},
  numpages = {8},
  year = {2017},
  month = {Nov},
  publisher = {American Physical Society},
  doi = {10.1103/PhysRevC.96.054310},
}

@article{Song17,
  title = {Nuclear matrix element of neutrinoless double-$\ensuremath{\beta}$ decay: Relativity and short-range correlations},
  author = {Song, L. S. and Yao, J. M. and Ring, P. and Meng, J.},
  journal = {Phys. Rev. C},
  volume = {95},
  issue = {2},
  pages = {024305},
  numpages = {10},
  year = {2017},
  month = {Feb},
  publisher = {American Physical Society},
  doi = {10.1103/PhysRevC.95.024305},
}

@article{Yao15,
  title = {Systematic study of nuclear matrix elements in neutrinoless double-$\ensuremath{\beta}$ decay with a beyond-mean-field covariant density functional theory},
  author = {Yao, J. M. and Song, L. S. and Hagino, K. and Ring, P. and Meng, J.},
  journal = {Phys. Rev. C},
  volume = {91},
  issue = {2},
  pages = {024316},
  numpages = {8},
  year = {2015},
  month = {Feb},
  publisher = {American Physical Society},
  doi = {10.1103/PhysRevC.91.024316},
}

@article{Song14,
  title = {Relativistic description of nuclear matrix elements in neutrinoless double-$\ensuremath{\beta}$ decay},
  author = {Song, L. S. and Yao, J. M. and Ring, P. and Meng, J.},
  journal = {Phys. Rev. C},
  volume = {90},
  issue = {5},
  pages = {054309},
  numpages = {16},
  year = {2014},
  month = {Nov},
  publisher = {American Physical Society},
  doi = {10.1103/PhysRevC.90.054309},
}

@article{Rodriguez10,
  title = {Energy Density Functional Study of Nuclear Matrix Elements for Neutrinoless $\ensuremath{\beta}\ensuremath{\beta}$ Decay},
  author = {Rodr\'{\i}guez, Tom\'as R. and Mart\'{\i}nez-Pinedo, Gabriel},
  journal = {Phys. Rev. Lett.},
  volume = {105},
  issue = {25},
  pages = {252503},
  numpages = {4},
  year = {2010},
  month = {Dec},
  publisher = {American Physical Society},
  doi = {10.1103/PhysRevLett.105.252503},
}

@article{Barea13,
  title = {Nuclear matrix elements for double-$\ensuremath{\beta}$ decay},
  author = {Barea, J. and Kotila, J. and Iachello, F.},
  journal = {Phys. Rev. C},
  volume = {87},
  issue = {1},
  pages = {014315},
  numpages = {20},
  year = {2013},
  month = {Jan},
  publisher = {American Physical Society},
  doi = {10.1103/PhysRevC.87.014315},
}

@article{Barea12,
  title = {Limits on Neutrino Masses from Neutrinoless Double-$\ensuremath{\beta}$ Decay},
  author = {Barea, J. and Kotila, J. and Iachello, F.},
  journal = {Phys. Rev. Lett.},
  volume = {109},
  issue = {4},
  pages = {042501},
  numpages = {4},
  year = {2012},
  month = {Jul},
  publisher = {American Physical Society},
  doi = {10.1103/PhysRevLett.109.042501},
}

@article{Faessler12,
     author    = "A. Faessler and V. Rodin and F. Simkovic",
     journal   = "J. Phys. G",
     volume    = "39",
     year      = "2012",
     pages     = "124006"
}

@article{Fang11,
  title = {Neutrinoless double-$\ensuremath{\beta}$ decay of deformed nuclei within quasiparticle random-phase approximation with a realistic interaction},
  author = {Fang, Dong-Liang and Faessler, Amand and Rodin, Vadim and \ifmmode \check{S}\else \v{S}\fi{}imkovic, Fedor},
  journal = {Phys. Rev. C},
  volume = {83},
  issue = {3},
  pages = {034320},
  numpages = {8},
  year = {2011},
  month = {Mar},
  publisher = {American Physical Society},
  doi = {10.1103/PhysRevC.83.034320},
}

@article{Simkovic09,
  title = {$0\ensuremath{\nu}\ensuremath{\beta}\ensuremath{\beta}$},
  author = {\ifmmode \check{S}\else \v{S}\fi{}imkovic, Fedor and Faessler, Amand and M\"uther, Herbert and Rodin, Vadim and Stauf, Markus},
  journal = {Phys. Rev. C},
  volume = {79},
  issue = {5},
  pages = {055501},
  numpages = {10},
  year = {2009},
  month = {May},
  publisher = {American Physical Society},
  doi = {10.1103/PhysRevC.79.055501},
}

@article{Simkovic08,
  title = {Anatomy of the $0\ensuremath{\nu}\ensuremath{\beta}\ensuremath{\beta}$ nuclear matrix elements},
  author = {\ifmmode \check{S}\else \v{S}\fi{}imkovic, Fedor and Faessler, Amand and Rodin, Vadim and Vogel, Petr and Engel, Jonathan},
  journal = {Phys. Rev. C},
  volume = {77},
  issue = {4},
  pages = {045503},
  numpages = {11},
  year = {2008},
  month = {Apr},
  publisher = {American Physical Society},
  doi = {10.1103/PhysRevC.77.045503},
}

@article{Avignone08,
  title = {Double beta decay, Majorana neutrinos, and neutrino mass},
  author = {Avignone, Frank T. and Elliott, Steven R. and Engel, Jonathan},
  journal = {Rev. Mod. Phys.},
  volume = {80},
  issue = {2},
  pages = {481--516},
  numpages = {0},
  year = {2008},
  month = {Apr},
  publisher = {American Physical Society},
  doi = {10.1103/RevModPhys.80.481},
}

@article{Novario21,
  title = {Coupled-Cluster Calculations of Neutrinoless Double-$\ensuremath{\beta}$ Decay in $^{48}\mathrm{Ca}$},
  author = {Novario, S. and Gysbers, P. and Engel, J. and Hagen, G. and Jansen, G. R. and Morris, T. D. and Navr\'atil, P. and Papenbrock, T. and Quaglioni, S.},
  journal = {Phys. Rev. Lett.},
  volume = {126},
  issue = {18},
  pages = {182502},
  numpages = {8},
  year = {2021},
  month = {May}
}

@article{Zhang23,
  title = {Optimization of the generator coordinate method with machine-learning techniques for nuclear spectra and neutrinoless double-$\ensuremath{\beta}$ decay: Ridge regression for nuclei with axial deformation},
  author = {Zhang, X. and Lin, W. and Yao, J. M. and Jiao, C. F. and Romero, A. M. and Rodr\'{\i}guez, T. R. and Hergert, H.},
  journal = {Phys. Rev. C},
  volume = {107},
  issue = {2},
  pages = {024304},
  numpages = {14},
  year = {2023},
  month = {Feb},
  publisher = {American Physical Society},
  doi = {10.1103/PhysRevC.107.024304},
}

@article{Yao21,
  title = {Ab initio benchmarks of neutrinoless double-$\ensuremath{\beta}$ decay in light nuclei with a chiral Hamiltonian},
  author = {Yao, J. M. and Belley, A. and Wirth, R. and Miyagi, T. and Payne, C. G. and Stroberg, S. R. and Hergert, H. and Holt, J. D.},
  journal = {Phys. Rev. C},
  volume = {103},
  issue = {1},
  pages = {014315},
  numpages = {17},
  year = {2021},
  month = {Jan},
  publisher = {American Physical Society},
  doi = {10.1103/PhysRevC.103.014315},
}

@article{Basili20,
  title = {Benchmark neutrinoless double-$\ensuremath{\beta}$ decay matrix elements in a light nucleus},
  author = {Basili, R. A. M. and Yao, J. M. and Engel, J. and Hergert, H. and Lockner, M. and Maris, P. and Vary, J. P.},
  journal = {Phys. Rev. C},
  volume = {102},
  issue = {1},
  pages = {014302},
  numpages = {11},
  year = {2020},
  month = {Jul},
  publisher = {American Physical Society},
  doi = {10.1103/PhysRevC.102.014302},
}

@article{Cottingham:1963zz,
    author = "Cottingham, W. N.",
    title = "{The neutron proton mass difference and electron scattering experiments}",
    doi = "10.1016/0003-4916(63)90023-X",
    journal = "Annals Phys.",
    volume = "25",
    pages = "424--432",
    year = "1963"
}

@article{CMS:2018agk,
    author = "Sirunyan, Albert M and others",
    collaboration = "CMS",
    title = "{Search for a heavy right-handed W boson and a heavy neutrino in events with two same-flavor leptons and two jets at $\sqrt{s}=$ 13 TeV}",
    eprint = "1803.11116",
    archivePrefix = "arXiv",
    primaryClass = "hep-ex",
    reportNumber = "CMS-EXO-17-011, CERN-EP-2018-028",
    doi = "10.1007/JHEP05(2018)148",
    journal = "JHEP",
    volume = "05",
    pages = "148",
    year = "2018"
}

@article{Deppisch:2020ztt,
    author = "Deppisch, Frank F. and Graf, Lukas and Iachello, Francesco and Kotila, Jenni",
    title = "{Analysis of light neutrino exchange and short-range mechanisms in $0\nu\beta\beta$ decay}",
    eprint = "2009.10119",
    archivePrefix = "arXiv",
    primaryClass = "hep-ph",
    doi = "10.1103/PhysRevD.102.095016",
    journal = "Phys. Rev. D",
    volume = "102",
    number = "9",
    pages = "095016",
    year = "2020"
}

@article{Epelbaum:2020maf,
    author = "Epelbaum, E. and Gasparyan, A. M. and Gegelia, J. and Mei\ss{}ner, Ulf-G and Ren, X. -L",
    title = "{How to renormalize integral equations with singular potentials in effective field theory}",
    eprint = "2001.07040",
    archivePrefix = "arXiv",
    primaryClass = "nucl-th",
    doi = "10.1140/epja/s10050-020-00162-4",
    journal = "Eur. Phys. J. A",
    volume = "56",
    number = "5",
    pages = "152",
    year = "2020"
}

@article{Epelbaum:2018zli,
    author = "Epelbaum, E. and Gasparyan, A. M. and Gegelia, J. and Mei\ss{}ner, Ulf-G.",
    title = "{How (not) to renormalize integral equations with singular potentials in effective field theory}",
    eprint = "1810.02646",
    archivePrefix = "arXiv",
    primaryClass = "nucl-th",
    doi = "10.1140/epja/i2018-12632-1",
    journal = "Eur. Phys. J. A",
    volume = "54",
    number = "11",
    pages = "186",
    year = "2018"
}

@article{Cirigliano:2020dmx,
    author = "Cirigliano, Vincenzo and Dekens, Wouter and de Vries, Jordy and Hoferichter, Martin and Mereghetti, Emanuele",
    title = "{Toward Complete Leading-Order Predictions for Neutrinoless Double $\beta$ Decay}",
    eprint = "2012.11602",
    archivePrefix = "arXiv",
    primaryClass = "nucl-th",
    reportNumber = "LA-UR-20-30355",
    doi = "10.1103/PhysRevLett.126.172002",
    journal = "Phys. Rev. Lett.",
    volume = "126",
    number = "17",
    pages = "172002",
    year = "2021"
}

@article{Cirigliano:2021qko,
    author = "Cirigliano, Vincenzo and Dekens, Wouter and de Vries, Jordy and Hoferichter, Martin and Mereghetti, Emanuele",
    title = "{Determining the leading-order contact term in neutrinoless double $\beta$ decay}",
    eprint = "2102.03371",
    archivePrefix = "arXiv",
    primaryClass = "nucl-th",
    reportNumber = "LA-UR-21-20994",
    doi = "10.1007/JHEP05(2021)289",
    journal = "JHEP",
    volume = "05",
    pages = "289",
    year = "2021"
}

@article{Agostini:2017jim,
    author = "Agostini, Matteo and Benato, Giovanni and Detwiler, Jason",
    title = "{Discovery probability of next-generation neutrinoless double- {\ensuremath{\beta}} decay experiments}",
    eprint = "1705.02996",
    archivePrefix = "arXiv",
    primaryClass = "hep-ex",
    doi = "10.1103/PhysRevD.96.053001",
    journal = "Phys. Rev. D",
    volume = "96",
    number = "5",
    pages = "053001",
    year = "2017"
}

@article{Graf:2018ozy,
    author = "Graf, Lukas and Deppisch, Frank F. and Iachello, Francesco and Kotila, Jenni",
    title = "{Short-Range Neutrinoless Double Beta Decay Mechanisms}",
    eprint = "1806.06058",
    archivePrefix = "arXiv",
    primaryClass = "hep-ph",
    doi = "10.1103/PhysRevD.98.095023",
    journal = "Phys. Rev. D",
    volume = "98",
    number = "9",
    pages = "095023",
    year = "2018"
}

@article{vanKolck:2020llt,
    author = "van Kolck, U.",
    title = "{The Problem of Renormalization of Chiral Nuclear Forces}",
    eprint = "2003.06721",
    archivePrefix = "arXiv",
    primaryClass = "nucl-th",
    doi = "10.3389/fphy.2020.00079",
    journal = "Front. in Phys.",
    volume = "8",
    pages = "79",
    year = "2020"
}

@article{Li:2020xlh,
    author = "Li, Hao-Lin and Ren, Zhe and Xiao, Ming-Lei and Yu, Jiang-Hao and Zheng, Yu-Hui",
    title = "{Complete set of dimension-nine operators in the standard model effective field theory}",
    eprint = "2007.07899",
    archivePrefix = "arXiv",
    primaryClass = "hep-ph",
    doi = "10.1103/PhysRevD.104.015025",
    journal = "Phys. Rev. D",
    volume = "104",
    number = "1",
    pages = "015025",
    year = "2021"
}

@article{Brivio:2017vri,
    author = "Brivio, Ilaria and Trott, Michael",
    title = "{The Standard Model as an Effective Field Theory}",
    eprint = "1706.08945",
    archivePrefix = "arXiv",
    primaryClass = "hep-ph",
    doi = "10.1016/j.physrep.2018.11.002",
    journal = "Phys. Rept.",
    volume = "793",
    pages = "1--98",
    year = "2019"
}

@article{Jenkins:2017jig,
    author = "Jenkins, Elizabeth E. and Manohar, Aneesh V. and Stoffer, Peter",
    title = "{Low-Energy Effective Field Theory below the Electroweak Scale: Operators and Matching}",
    eprint = "1709.04486",
    archivePrefix = "arXiv",
    primaryClass = "hep-ph",
    doi = "10.1007/JHEP03(2018)016",
    journal = "JHEP",
    volume = "03",
    pages = "016",
    year = "2018"
}

@article{Nicholson:2018mwc,
      author         = "Nicholson, A. and others",
      title          = "{Heavy physics contributions to neutrinoless double beta
                        decay from QCD}",
      journal        = "Phys. Rev. Lett.",
      volume         = "121",
      year           = "2018",
      number         = "17",
      pages          = "172501",
      doi            = "10.1103/PhysRevLett.121.172501",
      eprint         = "1805.02634",
      archivePrefix  = "arXiv",
      primaryClass   = "nucl-th",
      reportNumber   = "LLNL-JRNL-751220, RBRC-1266, RIKEN-ITHEMS-REPORT-18,
                        RIKEN-iTHEMS-Report-18, BNL-209118-2018-JAAM",
      SLACcitation   = "%%CITATION = ARXIV:1805.02634;%%"
}

@article{Ordonez:1993tn,
      author         = "Ordonez, C. and Ray, L. and van Kolck, U.",
      title          = "{Nucleon-nucleon potential from an effective chiral
                        Lagrangian}",
      journal        = "Phys. Rev. Lett.",
      volume         = "72",
      year           = "1994",
      pages          = "1982-1985",
      doi            = "10.1103/PhysRevLett.72.1982",
      reportNumber   = "UTTG-31-93, DOE-ER-40427-23-N93",
      SLACcitation   = "%%CITATION = PRLTA,72,1982;%%"
}

@article{PavonValderrama:2014zeq,
    author = "Pav{\'o}n Valderrama, M. and Phillips, Daniel R.",
    title = "{Power Counting of Contact-Range Currents in Effective Field Theory}",
    eprint = "1407.0437",
    archivePrefix = "arXiv",
    primaryClass = "nucl-th",
    doi = "10.1103/PhysRevLett.114.082502",
    journal = "Phys. Rev. Lett.",
    volume = "114",
    number = "8",
    pages = "082502",
    year = "2015"
}

@article{Babu:2001ex,
      author         = "Babu, K. S. and Leung, Chung Ngoc",
      title          = "{Classification of effective neutrino mass operators}",
      journal        = "Nucl. Phys.",
      volume         = "B619",
      year           = "2001",
      pages          = "667-689",
      doi            = "10.1016/S0550-3213(01)00504-1",
      eprint         = "hep-ph/0106054",
      archivePrefix  = "arXiv",
      primaryClass   = "hep-ph",
      reportNumber   = "OSU-HEP-01-02, UDHEP-02-01",
      SLACcitation   = "%%CITATION = HEP-PH/0106054;%%"
}

@Article{Barea:2009zza,
  author =       {Barea, J. and Iachello, F.},
  title =        {{Neutrinoless double-beta decay in the microscopic interacting boson model}},
  journal =      {Phys. Rev.},
  year =         {2009},
  volume =       {C79},
  pages =        {044301},
  doi =          {10.1103/PhysRevC.79.044301},
  slaccitation = {%%CITATION = PHRVA,C79,044301;%%}
}

@Article{Buchmuller:1985jz,
  Title                    = {{Effective Lagrangian Analysis of New Interactions and Flavor Conservation}},
  Author                   = {Buchm{\"u}ller, W. and Wyler, D.},
  Journal                  = {Nucl. Phys. B},
  Year                     = {1986},
  Pages                    = {621},
  Volume                   = {268},

  Doi                      = {10.1016/0550-3213(86)90262-2},
  Reportnumber             = {CERN-TH-4254/85},
  Slaccitation             = {%%CITATION = NUPHA,B268,621;%%}
}

@article{Dekens:2020ttz,
    author = "Dekens, Wouter and de Vries, Jordy and Fuyuto, Kaori and Mereghetti, Emanuele and Zhou, Guanghui",
    title = "{Sterile neutrinos and neutrinoless double beta decay in effective field theory}",
    eprint = "2002.07182",
    archivePrefix = "arXiv",
    primaryClass = "hep-ph",
    reportNumber = "LA-UR-20-21376",
    doi = "10.1007/JHEP06(2020)097",
    journal = "JHEP",
    volume = "06",
    pages = "097",
    year = "2020"
}

@article{Tuo:2019bue,
    author = "Tuo, Xin-Yu and Feng, Xu and Jin, Lu-Chang",
    title = "{Long-distance contributions to neutrinoless double beta decay $\pi^- \to\pi^+ e e$}",
    eprint = "1909.13525",
    archivePrefix = "arXiv",
    primaryClass = "hep-lat",
    doi = "10.1103/PhysRevD.100.094511",
    journal = "Phys. Rev. D",
    volume = "100",
    number = "9",
    pages = "094511",
    year = "2019"
}

@article{Cirigliano:2020yhp,
    author = "Cirigliano, Vincenzo and Detmold, William and Nicholson, Amy and Shanahan, Phiala",
    title = "{Lattice QCD Inputs for nuclear double beta decay}",
    eprint = "2003.08493",
    archivePrefix = "arXiv",
    primaryClass = "nucl-th",
    reportNumber = "LA-UR-20-20387, MIT-CTP/5176",
    doi = "10.1016/j.ppnp.2020.103771",
    journal = "Prog. Part. Nucl. Phys.",
    volume = "112",
    pages = "103771",
    year = "2020"
}

@article{Detmold:2020jqv,
    author = "Detmold, W. and Murphy, D.J.",
    collaboration = "NPLQCD",
    title = "{Neutrinoless Double Beta Decay from Lattice QCD: The Long-Distance $\pi^{-} \rightarrow \pi^{+} e^{-} e^{-}$ Amplitude}",
    eprint = "2004.07404",
    archivePrefix = "arXiv",
    primaryClass = "hep-lat",
    reportNumber = "MIT-CTP/5196",
    month = "4",
    year = "2020"
}

@article{Neacsu:2015uja,
    author = "Neacsu, Andrei and Horoi, Mihai",
    title = "{An effective method to accurately calculate the phase space factors for $\beta^- \beta^-$ decay}",
    eprint = "1510.00882",
    archivePrefix = "arXiv",
    primaryClass = "nucl-th",
    doi = "10.1155/2016/7486712",
    journal = "Adv. High Energy Phys.",
    volume = "2016",
    pages = "7486712",
    year = "2016"
}

@article{Cirigliano:2017djv,
      author         = "Cirigliano, V. and Dekens, W. and de Vries, J. and
                        Graesser, M. L. and Mereghetti, E.",
      title          = "{Neutrinoless double beta decay in chiral effective field
                        theory: lepton number violation at dimension seven}",
      journal        = "JHEP",
      volume         = "12",
      year           = "2017",
      pages          = "082",
      doi            = "10.1007/JHEP12(2017)082",
      eprint         = "1708.09390",
      archivePrefix  = "arXiv",
      primaryClass   = "hep-ph",
      reportNumber   = "LA-UR-17-27799, NIKHEF-2017-039",
      SLACcitation   = "%%CITATION = ARXIV:1708.09390;%%"
}

@article{deGouvea:2007qla,
      author         = "de Gouv\^ea, Andr\'e and Jenkins, James",
      title          = "{A Survey of Lepton Number Violation Via Effective
                        Operators}",
      journal        = "Phys. Rev.",
      volume         = "D77",
      year           = "2008",
      pages          = "013008",
      doi            = "10.1103/PhysRevD.77.013008",
      eprint         = "0708.1344",
      archivePrefix  = "arXiv",
      primaryClass   = "hep-ph",
      reportNumber   = "NUHEP-TH-07-10",
      SLACcitation   = "%%CITATION = ARXIV:0708.1344;%%"
}

@article{Li:2020flq,
    author = "Li, Gang and Ramsey-Musolf, Michael and Vasquez, Juan Carlos",
    title = "{Left-Right Symmetry and Leading Contributions to Neutrinoless Double Beta Decay}",
    eprint = "2009.01257",
    archivePrefix = "arXiv",
    primaryClass = "hep-ph",
    reportNumber = "ACFI-T20-11",
    doi = "10.1103/PhysRevLett.126.151801",
    journal = "Phys. Rev. Lett.",
    volume = "126",
    number = "15",
    pages = "151801",
    year = "2021"
}

@article{Pati:1974yy,
    author = "Pati, Jogesh C. and Salam, Abdus",
    title = "{Lepton Number as the Fourth Color}",
    reportNumber = "IC-74-7",
    doi = "10.1103/PhysRevD.10.275",
    journal = "Phys. Rev. D",
    volume = "10",
    pages = "275--289",
    year = "1974",
    note = "[Erratum: Phys.Rev.D 11, 703--703 (1975)]"
}

@article{Senjanovic:1975rk,
    author = "Senjanovic, G. and Mohapatra, Rabindra N.",
    title = "{Exact Left-Right Symmetry and Spontaneous Violation of Parity}",
    reportNumber = "CCNY-HEP-75-5",
    doi = "10.1103/PhysRevD.12.1502",
    journal = "Phys. Rev. D",
    volume = "12",
    pages = "1502",
    year = "1975"
}

@article{Bambhaniya:2015ipg,
    author = "Bambhaniya, Gulab and Dev, P. S. Bhupal and Goswami, Srubabati and Mitra, Manimala",
    title = "{The Scalar Triplet Contribution to Lepton Flavour Violation and Neutrinoless Double Beta Decay in Left-Right Symmetric Model}",
    eprint = "1512.00440",
    archivePrefix = "arXiv",
    primaryClass = "hep-ph",
    reportNumber = "TUM-HEP-1028-15",
    doi = "10.1007/JHEP04(2016)046",
    journal = "JHEP",
    volume = "04",
    pages = "046",
    year = "2016"
}

@article{Dev:2014xea,
    author = "Bhupal Dev, P. S. and Goswami, Srubabati and Mitra, Manimala",
    title = "{TeV Scale Left-Right Symmetry and Large Mixing Effects in Neutrinoless Double Beta Decay}",
    eprint = "1405.1399",
    archivePrefix = "arXiv",
    primaryClass = "hep-ph",
    reportNumber = "MAN-HEP-2014-05, IPPP-14-43, DCPT-14-86",
    doi = "10.1103/PhysRevD.91.113004",
    journal = "Phys. Rev. D",
    volume = "91",
    number = "11",
    pages = "113004",
    year = "2015"
}

@article{Tello:2010am,
    author = "Tello, Vladimir and Nemevsek, Miha and Nesti, Fabrizio and Senjanovic, Goran and Vissani, Francesco",
    title = "{Left-Right Symmetry: from LHC to Neutrinoless Double Beta Decay}",
    eprint = "1011.3522",
    archivePrefix = "arXiv",
    primaryClass = "hep-ph",
    doi = "10.1103/PhysRevLett.106.151801",
    journal = "Phys. Rev. Lett.",
    volume = "106",
    pages = "151801",
    year = "2011"
}

@article{Nemevsek:2011aa,
    author = "Nemevsek, Miha and Nesti, Fabrizio and Senjanovic, Goran and Tello, Vladimir",
    title = "{Neutrinoless Double Beta Decay: Low Left-Right Symmetry Scale?}",
    eprint = "1112.3061",
    archivePrefix = "arXiv",
    primaryClass = "hep-ph",
    month = "12",
    year = "2011"
}

@article{Barry:2013xxa,
    author = "Barry, James and Rodejohann, Werner",
    title = "{Lepton number and flavour violation in TeV-scale left-right symmetric theories with large left-right mixing}",
    eprint = "1303.6324",
    archivePrefix = "arXiv",
    primaryClass = "hep-ph",
    doi = "10.1007/JHEP09(2013)153",
    journal = "JHEP",
    volume = "09",
    pages = "153",
    year = "2013"
}

@article{Graf:2022lhj,
    author = "Gr{\'a}f, Luk{\'a}{\v{s}} and Lindner, Manfred and Scholer, Oliver",
    title = "{Unraveling the 0{\ensuremath{\nu}}{\ensuremath{\beta}}{\ensuremath{\beta}} decay mechanisms}",
    eprint = "2204.10845",
    archivePrefix = "arXiv",
    primaryClass = "hep-ph",
    doi = "10.1103/PhysRevD.106.035022",
    journal = "Phys. Rev. D",
    volume = "106",
    number = "3",
    pages = "035022",
    year = "2022"
}

@article{Engel:2016xgb,
    author = "Engel, Jonathan and Men{\'e}ndez, Javier",
    title = "{Status and Future of Nuclear Matrix Elements for Neutrinoless Double-Beta Decay: A Review}",
    eprint = "1610.06548",
    archivePrefix = "arXiv",
    primaryClass = "nucl-th",
    doi = "10.1088/1361-6633/aa5bc5",
    journal = "Rept. Prog. Phys.",
    volume = "80",
    number = "4",
    pages = "046301",
    year = "2017"
}

@article{Faessler:1996ph,
      author         = "Faessler, Amand and Kovalenko, Sergei and \v{S}imkovic, Fedor
                        and Schwieger, Joerg",
      title          = "{Dominance of pion exchange in R-parity violating
                        supersymmetry contributions to neutrinoless double beta
                        decay}",
      journal        = "Phys. Rev. Lett.",
      volume         = "78",
      year           = "1997",
      pages          = "183-186",
      doi            = "10.1103/PhysRevLett.78.183",
      eprint         = "hep-ph/9612357",
      archivePrefix  = "arXiv",
      primaryClass   = "hep-ph",
      SLACcitation   = "%%CITATION = HEP-PH/9612357;%%"
}

@article{Gasser:1983yg,
      author         = "Gasser, J. and Leutwyler, H.",
      title          = "{Chiral Perturbation Theory to One Loop}",
      journal        = "Annals Phys.",
      volume         = "158",
      year           = "1984",
      pages          = "142",
      doi            = "10.1016/0003-4916(84)90242-2",
      reportNumber   = "CERN-TH-3689",
      SLACcitation   = "%%CITATION = APNYA,158,142;%%"
}

@article{Graesser:2016bpz,
      author         = "Graesser, Michael L.",
      title          = "{An electroweak basis for neutrinoless double $\beta$
                        decay}",
      journal        = "JHEP",
      volume         = "08",
      year           = "2017",
      pages          = "099",
      doi            = "10.1007/JHEP08(2017)099",
      eprint         = "1606.04549",
      archivePrefix  = "arXiv",
      primaryClass   = "hep-ph",
      reportNumber   = "LA-UR-16-23550",
      SLACcitation   = "%%CITATION = ARXIV:1606.04549;%%"
}

@Article{Grzadkowski:2010es,
  Title                    = {{Dimension-Six Terms in the Standard Model Lagrangian}},
  Author                   = {Grzadkowski, B. and Iskrzynski, M. and Misiak, M. and Rosiek, J.},
  Journal                  = {JHEP},
  Year                     = {2010},
  Pages                    = {085},
  Volume                   = {1010},

  Archiveprefix            = {arXiv},
  Doi                      = {10.1007/JHEP10(2010)085},
  Eprint                   = {1008.4884},
  Primaryclass             = {hep-ph},
  Reportnumber             = {IFT-9-2010, TTP10-35},
  Slaccitation             = {%%CITATION = ARXIV:1008.4884;%%}
}

@Article{Hyvarinen:2015bda,
  author =       {Hyv\"arinen, Juhani and Suhonen, Jouni},
  title =        {{Nuclear matrix elements for $0\nu\beta\beta$ decays with light or heavy Majorana-neutrino exchange}},
  journal =      {Phys. Rev.},
  year =         {2015},
  volume =       {C91},
  number =       {2},
  pages =        {024613},
  doi =          {10.1103/PhysRevC.91.024613},
  slaccitation = {%%CITATION = PHRVA,C91,024613;%%}
}

@article{Jenkins:1990jv,
      author         = "Jenkins, Elizabeth Ellen and Manohar, Aneesh V.",
      title          = "{Baryon chiral perturbation theory using a heavy fermion
                        Lagrangian}",
      journal        = "Phys.Lett.",
      volume         = "B255",
      pages          = "558-562",
      doi            = "10.1016/0370-2693(91)90266-S",
      year           = "1991",
      reportNumber   = "UCSD-PTH-90-23",
      SLACcitation   = "%%CITATION = PHLTA,B255,558;%%",
}

@article{Kotila:2012zza,
      author         = "Kotila, J. and Iachello, F.",
      title          = "{Phase space factors for double-$\beta$ decay}",
      journal        = "Phys. Rev.",
      volume         = "C85",
      year           = "2012",
      pages          = "034316",
      doi            = "10.1103/PhysRevC.85.034316",
      eprint         = "1209.5722",
      archivePrefix  = "arXiv",
      primaryClass   = "nucl-th",
      SLACcitation   = "%%CITATION = ARXIV:1209.5722;%%"
}

@article{Lehman:2014jma,
      author         = "Lehman, Landon",
      title          = "{Extending the Standard Model Effective Field Theory with
                        the Complete Set of Dimension-7 Operators}",
      journal        = "Phys. Rev.",
      volume         = "D90",
      year           = "2014",
      number         = "12",
      pages          = "125023",
      doi            = "10.1103/PhysRevD.90.125023",
      eprint         = "1410.4193",
      archivePrefix  = "arXiv",
      primaryClass   = "hep-ph",
      SLACcitation   = "%%CITATION = ARXIV:1410.4193;%%"
}

@Article{Liao:2016hru,
  author =        {Liao, Yi and Ma, Xiao-Dong},
  title =         {{Renormalization Group Evolution of Dimension-seven Baryon- and Lepton-number-violating Operators}},
  journal =       {JHEP},
  year =          {2016},
  volume =        {11},
  pages =         {043},
  archiveprefix = {arXiv},
  doi =           {10.1007/JHEP11(2016)043},
  eprint =        {1607.07309},
  primaryclass =  {hep-ph},
  slaccitation =  {%%CITATION = ARXIV:1607.07309;%%}
}

@article{Yao:2019rck,
    author = "Yao, J.M. and Bally, B. and Engel, J. and Wirth, R. and Rodríguez, T.R. and Hergert, H.",
    title = "{Ab Initio Treatment of Collective Correlations and the Neutrinoless Double Beta Decay of $^{48}$Ca}",
    eprint = "1908.05424",
    archivePrefix = "arXiv",
    primaryClass = "nucl-th",
    doi = "10.1103/PhysRevLett.124.232501",
    journal = "Phys. Rev. Lett.",
    volume = "124",
    number = "23",
    pages = "232501",
    year = "2020"
}

@article{Liao:2016qyd,
      author         = "Liao, Yi and Ma, Xiao-Dong",
      title          = "{Operators up to Dimension Seven in Standard Model
                        Effective Field Theory Extended with Sterile Neutrinos}",
      journal        = "Phys. Rev.",
      volume         = "D96",
      year           = "2017",
      pages          = "015012",
      doi            = "10.1103/PhysRevD.96.015012",
      eprint         = "1612.04527",
      archivePrefix  = "arXiv",
      primaryClass   = "hep-ph",
      SLACcitation   = "%%CITATION = ARXIV:1612.04527;%%"
}

@article{Manohar:1983md,
      author         = "Manohar, Aneesh and Georgi, Howard",
      title          = "{Chiral Quarks and the Nonrelativistic Quark Model}",
      journal        = "Nucl. Phys.",
      volume         = "B234",
      year           = "1984",
      pages          = "189-212",
      doi            = "10.1016/0550-3213(84)90231-1",
      reportNumber   = "HUTP-83/A042a",
      SLACcitation   = "%%CITATION = NUPHA,B234,189;%%"
}

@Article{Menendez:2008jp,
  author =        {Men\'endez, J. and Poves, A. and Caurier, E. and Nowacki, F.},
  title =         {{Disassembling the Nuclear Matrix Elements of the Neutrinoless beta beta Decay}},
  journal =       {Nucl. Phys.},
  year =          {2009},
  volume =        {A818},
  pages =         {139-151},
  archiveprefix = {arXiv},
  doi =           {10.1016/j.nuclphysa.2008.12.005},
  eprint =        {0801.3760},
  primaryclass =  {nucl-th},
  slaccitation =  {%%CITATION = ARXIV:0801.3760;%%}
}

@article{Menendez:2011qq,
      author         = "Men\'endez, J. and Gazit, D. and Schwenk, A.",
      title          = "{Chiral two-body currents in nuclei: Gamow-Teller
                        transitions and neutrinoless double-beta decay}",
      journal        = "Phys. Rev. Lett.",
      volume         = "107",
      year           = "2011",
      pages          = "062501",
      doi            = "10.1103/PhysRevLett.107.062501",
      eprint         = "1103.3622",
      archivePrefix  = "arXiv",
      primaryClass   = "nucl-th",
      SLACcitation   = "%%CITATION = ARXIV:1103.3622;%%"
}

@Article{Mohapatra:1974hk,
  Title                    = {{Left-Right Gauge Symmetry and an Isoconjugate Model of CP Violation}},
  Author                   = {Mohapatra, Rabindra N. and Pati, Jogesh C.},
  Journal                  = {Phys. Rev. D},
  Year                     = {1975},
  Pages                    = {566-571},
  Volume                   = {11},

  Doi                      = {10.1103/PhysRevD.11.566},
  Reportnumber             = {MDDP-TR-74-085},
  Slaccitation             = {%%CITATION = PHRVA,D11,566;%%}
}

@article{Ordonez:1992xp,
      author         = "Ordonez, C. and van Kolck, U.",
      title          = "{Chiral lagrangians and nuclear forces}",
      journal        = "Phys. Lett.",
      volume         = "B291",
      year           = "1992",
      pages          = "459-464",
      doi            = "10.1016/0370-2693(92)91404-W",
      reportNumber   = "UTTG-01-92",
      SLACcitation   = "%%CITATION = PHLTA,B291,459;%%"
}

@Article{Peng:2015haa,
  author =        {Peng, Tao and Ramsey-Musolf, Michael J. and Winslow, Peter},
  title =         {{TeV lepton number violation: From neutrinoless double-$\beta$ decay to the LHC}},
  journal =       {Phys. Rev.},
  year =          {2016},
  volume =        {D93},
  number =        {9},
  pages =         {093002},
  archiveprefix = {arXiv},
  doi =           {10.1103/PhysRevD.93.093002},
  eprint =        {1508.04444},
  primaryclass =  {hep-ph},
  reportnumber =  {ACFI-T15-11},
  slaccitation =  {%%CITATION = ARXIV:1508.04444;%%}
}

@article{Prezeau:2003xn,
      author         = "Prezeau, Gary and Ramsey-Musolf, M. and Vogel, Petr",
      title          = "{Neutrinoless double beta decay and effective field
                        theory}",
      journal        = "Phys. Rev.",
      volume         = "D68",
      year           = "2003",
      pages          = "034016",
      doi            = "10.1103/PhysRevD.68.034016",
      eprint         = "hep-ph/0303205",
      archivePrefix  = "arXiv",
      primaryClass   = "hep-ph",
      SLACcitation   = "%%CITATION = HEP-PH/0303205;%%"
}

@article{Schechter:1981bd,
      author         = "Schechter, J. and Valle, J. W. F.",
      title          = "{Neutrinoless Double beta Decay in SU(2) x U(1)
                        Theories}",
      journal        = "Phys. Rev.",
      volume         = "D25",
      year           = "1982",
      pages          = "2951",
      doi            = "10.1103/PhysRevD.25.2951",
      reportNumber   = "SU-4217-213, COO-3533-213",
      SLACcitation   = "%%CITATION = PHRVA,D25,2951;%%"
}

@article{Shanahan:2017bgi,
      author         = "Shanahan, Phiala E. and Tiburzi, Brian C. and Wagman,
                        Michael L. and Winter, Frank and Chang, Emmanuel and
                        Davoudi, Zohreh and Detmold, William and Orginos, Kostas
                        and Savage, Martin J.",
      title          = "{The isotensor axial polarisability and lattice QCD input
                        for nuclear double-$\beta$ decay phenomenology}",
      journal        = "Phys. Rev. Lett.",
      volume         = "119",
      year           = "2017",
      number         = "6",
      pages          = "062003",
      doi            = "10.1103/PhysRevLett.119.062003",
      eprint         = "1701.03456",
      archivePrefix  = "arXiv",
      primaryClass   = "hep-lat",
      reportNumber   = "INT-PUB-16-056, MIT-CTP-4867",
      SLACcitation   = "%%CITATION = ARXIV:1701.03456;%%"
}

@article{Stefanik:2015twa,
      author         = "Stefanik, Dusan and Dvornicky, Rastislav and \v{S}imkovic,
                        Fedor and Vogel, Petr",
      title          = "{Reexamining the light neutrino exchange mechanism of the
                        $0\nu\beta\beta$ decay with left- and right-handed
                        leptonic and hadronic currents}",
      journal        = "Phys. Rev.",
      volume         = "C92",
      year           = "2015",
      number         = "5",
      pages          = "055502",
      doi            = "10.1103/PhysRevC.92.055502",
      eprint         = "1506.07145",
      archivePrefix  = "arXiv",
      primaryClass   = "hep-ph",
      SLACcitation   = "%%CITATION = ARXIV:1506.07145;%%"
}

@Article{Stoica:2013lka,
  author =        {Stoica, Sabin and Mirea, Mihail},
  title =         {{New calculations for phase space factors involved in double-$\beta$ decay}},
  journal =       {Phys. Rev.},
  year =          {2013},
  volume =        {C88},
  number =        {3},
  pages =         {037303},
  archiveprefix = {arXiv},
  doi =           {10.1103/PhysRevC.88.037303},
  eprint =        {1307.0290},
  primaryclass =  {nucl-th},
  slaccitation =  {%%CITATION = ARXIV:1307.0290;%%}
}

@article{Weinberg:1978kz,
      author         = "Weinberg, Steven",
      title          = "{Phenomenological Lagrangians}",
      journal        = "Physica",
      volume         = "A96",
      year           = "1979",
      pages          = "327",
      reportNumber   = "HUTP-78-A051A",
      SLACcitation   = "%%CITATION = PHYSA,A96,327;%%"
}

@article{Weinberg:1979sa,
      author         = "Weinberg, Steven",
      title          = "{Baryon and Lepton Nonconserving Processes}",
      journal        = "Phys. Rev. Lett.",
      volume         = "43",
      year           = "1979",
      pages          = "1566-1570",
      doi            = "10.1103/PhysRevLett.43.1566",
      reportNumber   = "HUTP-79-A050",
      SLACcitation   = "%%CITATION = PRLTA,43,1566;%%"
}

@article{Weinberg:1990rz,
      author         = "Weinberg, Steven",
      title          = "{Nuclear forces from chiral Lagrangians}",
      journal        = "Phys. Lett.",
      volume         = "B251",
      year           = "1990",
      pages          = "288-292",
      doi            = "10.1016/0370-2693(90)90938-3",
      reportNumber   = "UTTG-31-90",
      SLACcitation   = "%%CITATION = PHLTA,B251,288;%%"
}

@article{Weinberg:1991um,
      author         = "Weinberg, Steven",
      title          = "{Effective chiral Lagrangians for nucleon - pion
                        interactions and nuclear forces}",
      journal        = "Nucl. Phys.",
      volume         = "B363",
      year           = "1991",
      pages          = "3-18",
      doi            = "10.1016/0550-3213(91)90231-L",
      reportNumber   = "UTTG-03-91",
      SLACcitation   = "%%CITATION = NUPHA,B363,3;%%"
}

@Article{Cirigliano:2017tvr,
  author        = {Cirigliano, Vincenzo and Dekens, Wouter and Mereghetti, Emanuele and Walker-Loud, André},
  title         = {{Neutrinoless double-$\beta$ decay in effective field theory: The light-Majorana neutrino-exchange mechanism}},
  journal       = {Phys. Rev.},
  year          = {2018},
  volume        = {C97},
  number        = {6},
  pages         = {065501},
  archiveprefix = {arXiv},
  doi           = {10.1103/PhysRevC.97.065501},
  eprint        = {1710.01729},
  primaryclass  = {hep-ph},
  reportnumber  = {LA-UR-17-28401},
  slaccitation  = {%%CITATION = ARXIV:1710.01729;%%},
}

@article{Kaplan:1996xu,
      author         = "Kaplan, David B. and Savage, Martin J. and Wise, Mark B.",
      title          = "{Nucleon - nucleon scattering from effective field
                        theory}",
      journal        = "Nucl. Phys.",
      volume         = "B478",
      year           = "1996",
      pages          = "629-659",
      doi            = "10.1016/0550-3213(96)00357-4",
      eprint         = "nucl-th/9605002",
      archivePrefix  = "arXiv",
      primaryClass   = "nucl-th",
      reportNumber   = "DOE-ER-40561-257, INT-96-00-125, UW-PT-96-06,
                        CMU-HEP-96-06, DOE-ER-40862-117, CALT-68-2047",
      SLACcitation   = "%%CITATION = NUCL-TH/9605002;%%"
}

@article{Piarulli:2016vel,
      author         = "Piarulli, Maria and Girlanda, Luca and Schiavilla, Rocco
                        and Kievsky, Alejandro and Lovato, Alessandro and
                        Marcucci, Laura E. and Pieper, Steven C. and Viviani,
                        Michele and Wiringa, Robert B.",
      title          = "{Local chiral potentials with $\Delta$-intermediate
                        states and the structure of light nuclei}",
      journal        = "Phys. Rev.",
      volume         = "C94",
      year           = "2016",
      number         = "5",
      pages          = "054007",
      doi            = "10.1103/PhysRevC.94.054007",
      eprint         = "1606.06335",
      archivePrefix  = "arXiv",
      primaryClass   = "nucl-th",
      SLACcitation   = "%%CITATION = ARXIV:1606.06335;%%"
}

@article{Pastore:2017ofx,
      author         = "Pastore, S. and Carlson, J. and Cirigliano, V. and
                        Dekens, W. and Mereghetti, E. and Wiringa, R. B.",
      title          = "{Neutrinoless double-$\beta$ decay matrix elements in
                        light nuclei}",
      journal        = "Phys. Rev.",
      volume         = "C97",
      year           = "2018",
      number         = "1",
      pages          = "014606",
      doi            = "10.1103/PhysRevC.97.014606",
      eprint         = "1710.05026",
      archivePrefix  = "arXiv",
      primaryClass   = "nucl-th",
      reportNumber   = "LA-UR-17-29297",
      SLACcitation   = "%%CITATION = ARXIV:1710.05026;%%"
}

@article{Nogga:2005hy,
      author         = "Nogga, A. and Timmermans, R. G. E. and van Kolck, U.",
      title          = "{Renormalization of one-pion exchange and power
                        counting}",
      journal        = "Phys. Rev.",
      volume         = "C72",
      year           = "2005",
      pages          = "054006",
      doi            = "10.1103/PhysRevC.72.054006",
      eprint         = "nucl-th/0506005",
      archivePrefix  = "arXiv",
      primaryClass   = "nucl-th",
      reportNumber   = "FZJ-IKP-TH-2005-19",
      SLACcitation   = "%%CITATION = NUCL-TH/0506005;%%"
}

@article{Machleidt:2011zz,
      author         = "Machleidt, R. and Entem, D. R.",
      title          = "{Chiral effective field theory and nuclear forces}",
      journal        = "Phys. Rept.",
      volume         = "503",
      year           = "2011",
      pages          = "1-75",
      doi            = "10.1016/j.physrep.2011.02.001",
      eprint         = "1105.2919",
      archivePrefix  = "arXiv",
      primaryClass   = "nucl-th",
      SLACcitation   = "%%CITATION = ARXIV:1105.2919;%%"
}

@article{Wang:2018htk,
      author         = "Wang, Long-Jun and Engel, Jonathan and Yao, Jiang Ming",
      title          = "{Quenching of nuclear matrix elements for
                        $0\nu\beta\beta$ decay by chiral two-body currents}",
      journal        = "Phys. Rev.",
      volume         = "C98",
      year           = "2018",
      number         = "3",
      pages          = "031301",
      doi            = "10.1103/PhysRevC.98.031301",
      eprint         = "1805.10276",
      archivePrefix  = "arXiv",
      primaryClass   = "nucl-th",
      SLACcitation   = "%%CITATION = ARXIV:1805.10276;%%"
}

@article{Cirigliano:2018hja,
      author         = "Cirigliano, Vincenzo and Dekens, Wouter and De Vries,
                        Jordy and Graesser, Michael L. and Mereghetti, Emanuele
                        and Pastore, Saori and van Kolck, Ubirajara",
      title          = "{New Leading Contribution to Neutrinoless Double-Beta
                        Decay}",
      journal        = "Phys. Rev. Lett.",
      volume         = "120",
      year           = "2018",
      number         = "20",
      pages          = "202001",
      doi            = "10.1103/PhysRevLett.120.202001",
      eprint         = "1802.10097",
      archivePrefix  = "arXiv",
      primaryClass   = "hep-ph",
      reportNumber   = "LA-UR-18-21404, NIKHEF-2018-010",
      SLACcitation   = "%%CITATION = ARXIV:1802.10097;%%"
}

@article{Cirigliano:2018yza,
      author         = "Cirigliano, V. and Dekens, W. and de Vries, J. and
                        Graesser, M. L. and Mereghetti, E.",
      title          = "{A neutrinoless double beta decay master formula from
                        effective field theory}",
      journal        = "JHEP",
      volume         = "12",
      year           = "2018",
      pages          = "097",
      doi            = "10.1007/JHEP12(2018)097",
      eprint         = "1806.02780",
      archivePrefix  = "arXiv",
      primaryClass   = "hep-ph",
      reportNumber   = "LA-UR-18-24895, Nikhef 2018-023, NIKHEF-2018-023",
      SLACcitation   = "%%CITATION = ARXIV:1806.02780;%%"
}

@article{Tiburzi:2017iux,
      author         = "Tiburzi, Brian C. and Wagman, Michael L. and Winter,
                        Frank and Chang, Emmanuel and Davoudi, Zohreh and Detmold,
                        William and Orginos, Kostas and Savage, Martin J. and
                        Shanahan, Phiala E.",
      title          = "{Double-$\beta$ Decay Matrix Elements from Lattice
                        Quantum Chromodynamics}",
      journal        = "Phys. Rev.",
      volume         = "D96",
      year           = "2017",
      number         = "5",
      pages          = "054505",
      doi            = "10.1103/PhysRevD.96.054505",
      eprint         = "1702.02929",
      archivePrefix  = "arXiv",
      primaryClass   = "hep-lat",
      reportNumber   = "INT-PUB-17-002, MIT-CTP-4871",
      SLACcitation   = "%%CITATION = ARXIV:1702.02929;%%"
}

@article{Feng:2018pdq,
      author         = "Feng, Xu and Jin, Lu-Chang and Tuo, Xin-Yu and Xia,
                        Shi-Cheng",
      title          = "{Light-Neutrino Exchange and Long-Distance Contributions
                        to $0\nu2\beta$ Decays: An Exploratory Study on $\pi\pi\to
                        ee$}",
      journal        = "Phys. Rev. Lett.",
      volume         = "122",
      year           = "2019",
      number         = "2",
      pages          = "022001",
      doi            = "10.1103/PhysRevLett.122.022001",
      eprint         = "1809.10511",
      archivePrefix  = "arXiv",
      primaryClass   = "hep-lat",
      SLACcitation   = "%%CITATION = ARXIV:1809.10511;%%"
}

@article{Carlson:2014vla,
      author         = "Carlson, J. and Gandolfi, S. and Pederiva, F. and Pieper,
                        Steven C. and Schiavilla, R. and Schmidt, K. E. and
                        Wiringa, R. B.",
      title          = "{Quantum Monte Carlo methods for nuclear physics}",
      journal        = "Rev. Mod. Phys.",
      volume         = "87",
      year           = "2015",
      pages          = "1067",
      doi            = "10.1103/RevModPhys.87.1067",
      eprint         = "1412.3081",
      archivePrefix  = "arXiv",
      primaryClass   = "nucl-th",
      reportNumber   = "LA-UR-14-29251, JLAB-THY-14-1989",
      SLACcitation   = "%%CITATION = ARXIV:1412.3081;%%"
}

@article{Kobach:2016ami,
    author = "Kobach, Andrew",
    title = "{Baryon Number, Lepton Number, and Operator Dimension in the Standard Model}",
    eprint = "1604.05726",
    archivePrefix = "arXiv",
    primaryClass = "hep-ph",
    reportNumber = "PHYS.LETT.-B758-(2016)-455-457",
    doi = "10.1016/j.physletb.2016.05.050",
    journal = "Phys. Lett. B",
    volume = "758",
    pages = "455--457",
    year = "2016"
}

@article{Furry:1939qr,
    author = "Furry, W. H.",
    title = "{On transition probabilities in double beta-disintegration}",
    doi = "10.1103/PhysRev.56.1184",
    journal = "Phys. Rev.",
    volume = "56",
    pages = "1184--1193",
    year = "1939"
}

@article{Haxton:1984ggj,
    author = "Haxton, W. C. and Stephenson, G. J.",
    title = "{Double beta Decay}",
    doi = "10.1016/0146-6410(84)90006-1",
    journal = "Prog. Part. Nucl. Phys.",
    volume = "12",
    pages = "409--479",
    year = "1984"
}

@article{Doi:1985dx,
    author = "Doi, M. and Kotani, T. and Takasugi, E.",
    title = "{Double beta Decay and Majorana Neutrino}",
    reportNumber = "OS-GE-85-03",
    doi = "10.1143/PTPS.83.1",
    journal = "Prog. Theor. Phys. Suppl.",
    volume = "83",
    pages = "1",
    year = "1985"
}

@article{Simkovic:1999re,
    author = "Simkovic, F. and Pantis, G. and Vergados, J. D. and Faessler, Amand",
    title = "{Additional nucleon current contributions to neutrinoless double beta decay}",
    eprint = "hep-ph/9905509",
    archivePrefix = "arXiv",
    doi = "10.1103/PhysRevC.60.055502",
    journal = "Phys. Rev. C",
    volume = "60",
    pages = "055502",
    year = "1999"
}

@article{Cirigliano:2019vdj,
    author = "Cirigliano, V. and Dekens, W. and De Vries, J. and Graesser, M. L. and Mereghetti, E. and Pastore, S. and Piarulli, M. and Van Kolck, U. and Wiringa, R. B.",
    title = "{Renormalized approach to neutrinoless double- $\beta$ decay}",
    eprint = "1907.11254",
    archivePrefix = "arXiv",
    primaryClass = "nucl-th",
    doi = "10.1103/PhysRevC.100.055504",
    journal = "Phys. Rev. C",
    volume = "100",
    number = "5",
    pages = "055504",
    year = "2019"
}

@article{Faessler:2007nz,
    author = "Faessler, Amand and Gutsche, Thomas and Kovalenko, Sergey and Simkovic, Fedor",
    title = "{Pion dominance in RPV SUSY induced neutrinoless double beta decay}",
    eprint = "0710.3199",
    archivePrefix = "arXiv",
    primaryClass = "hep-ph",
    doi = "10.1103/PhysRevD.77.113012",
    journal = "Phys. Rev. D",
    volume = "77",
    pages = "113012",
    year = "2008"
}

@article{Pas:1999fc,
    author = "Pas, H. and Hirsch, M. and Klapdor-Kleingrothaus, H. V. and Kovalenko, S. G.",
    title = "{Towards a superformula for neutrinoless double beta decay}",
    doi = "10.1016/S0370-2693(99)00330-5",
    journal = "Phys. Lett. B",
    volume = "453",
    pages = "194--198",
    year = "1999"
}

@article{Pas:2000vn,
    author = "Pas, H. and Hirsch, M. and Klapdor-Kleingrothaus, H. V. and Kovalenko, S. G.",
    title = "{A Superformula for neutrinoless double beta decay. 2. The Short range part}",
    eprint = "hep-ph/0008182",
    archivePrefix = "arXiv",
    doi = "10.1016/S0370-2693(00)01359-9",
    journal = "Phys. Lett. B",
    volume = "498",
    pages = "35--39",
    year = "2001"
}

@article{Liao:2019gex,
    author = "Liao, Yi and Ma, Xiao-Dong and Wang, Hao-Lin",
    title = "{Effective field theory approach to lepton number violating decays $K^\pm\rightarrow \pi^\mp l^{\pm}l^{\pm}$: short-distance contribution}",
    eprint = "1909.06272",
    archivePrefix = "arXiv",
    primaryClass = "hep-ph",
    doi = "10.1007/JHEP01(2020)127",
    journal = "JHEP",
    volume = "01",
    pages = "127",
    year = "2020"
}

@article{Richardson:2021xiu,
    author = "Richardson, Thomas R. and Schindler, Matthias R. and Pastore, Saori and Springer, Roxanne P.",
    title = "{Large-$N_c$ analysis of two-nucleon neutrinoless double-$\beta$ decay and charge-independence-breaking contact terms}",
    eprint = "2102.02184",
    archivePrefix = "arXiv",
    primaryClass = "nucl-th",
    doi = "10.1103/PhysRevC.103.055501",
    journal = "Phys. Rev. C",
    volume = "103",
    number = "5",
    pages = "055501",
    year = "2021"
}

@article{Davoudi:2020gxs,
    author = "Davoudi, Zohreh and Kadam, Saurabh V.",
    title = "{Path from Lattice QCD to the Short-Distance Contribution to 0$\nu \beta \beta$ Decay with a Light Majorana Neutrino}",
    eprint = "2012.02083",
    archivePrefix = "arXiv",
    primaryClass = "hep-lat",
    reportNumber = "UMD-PP-020-10",
    doi = "10.1103/PhysRevLett.126.152003",
    journal = "Phys. Rev. Lett.",
    volume = "126",
    number = "15",
    pages = "152003",
    year = "2021"
}

@article{Amarasinghe:2021lqa,
    author = "Amarasinghe, Saman and Baghdadi, Riyadh and Davoudi, Zohreh and Detmold, William and Illa, Marc and Parreno, Assumpta and Pochinsky, Andrew V. and Shanahan, Phiala E. and Wagman, Michael L.",
    title = "{Variational study of two-nucleon systems with lattice QCD}",
    eprint = "2108.10835",
    archivePrefix = "arXiv",
    primaryClass = "hep-lat",
    reportNumber = "FERMILAB-PUB-21-354-T, MIT-CTP/5320, UMD-PP-021-06",
    doi = "10.1103/PhysRevD.107.094508",
    journal = "Phys. Rev. D",
    volume = "107",
    number = "9",
    pages = "094508",
    year = "2023",
    note = "[Erratum: Phys.Rev.D 110, 119904 (2024)]"
}

@article{Horz:2020zvv,
    author = {H\"orz, Ben and others},
    title = "{Two-nucleon S-wave interactions at the $SU(3)$ flavor-symmetric point with $m_{ud}\simeq m_s^{\rm phys}$: A first lattice QCD calculation with the stochastic Laplacian Heaviside method}",
    eprint = "2009.11825",
    archivePrefix = "arXiv",
    primaryClass = "hep-lat",
    reportNumber = "LLNL-JRNL-813871, RIKEN-iTHEMS-Report-20, MITP/20-055",
    doi = "10.1103/PhysRevC.103.014003",
    journal = "Phys. Rev. C",
    volume = "103",
    number = "1",
    pages = "014003",
    year = "2021"
}

@article{Lellouch:2000pv,
    author = "Lellouch, Laurent and Luscher, Martin",
    title = "{Weak transition matrix elements from finite volume correlation functions}",
    eprint = "hep-lat/0003023",
    archivePrefix = "arXiv",
    reportNumber = "CERN-TH-2000-091, CPT-2000-PE-3984, LAPTH-788-00",
    doi = "10.1007/s002200100410",
    journal = "Commun. Math. Phys.",
    volume = "219",
    pages = "31--44",
    year = "2001"
}

@article{Luscher:1985dn,
    author = "Luscher, M.",
    title = "{Volume Dependence of the Energy Spectrum in Massive Quantum Field Theories. 1. Stable Particle States}",
    reportNumber = "DESY-85-144",
    doi = "10.1007/BF01211589",
    journal = "Commun. Math. Phys.",
    volume = "104",
    pages = "177",
    year = "1986"
}

@article{Luscher:1986pf,
    author = "Luscher, M.",
    title = "{Volume Dependence of the Energy Spectrum in Massive Quantum Field Theories. 2. Scattering States}",
    reportNumber = "DESY-86-034",
    doi = "10.1007/BF01211097",
    journal = "Commun. Math. Phys.",
    volume = "105",
    pages = "153--188",
    year = "1986"
}

@article{Luscher:1990ux,
    author = "Luscher, Martin",
    title = "{Two particle states on a torus and their relation to the scattering matrix}",
    reportNumber = "DESY-90-131",
    doi = "10.1016/0550-3213(91)90366-6",
    journal = "Nucl. Phys. B",
    volume = "354",
    pages = "531--578",
    year = "1991"
}

@article{Drischler:2019xuo,
    author = "Drischler, Christian and Haxton, Wick and McElvain, Kenneth and Mereghetti, Emanuele and Nicholson, Amy and Vranas, Pavlos and Walker-Loud, Andr\'e",
    title = "{Towards grounding nuclear physics in QCD}",
    eprint = "1910.07961",
    archivePrefix = "arXiv",
    primaryClass = "nucl-th",
    reportNumber = "LLNL-JRNL-786701",
    doi = "10.1016/j.ppnp.2021.103888",
    journal = "Prog. Part. Nucl. Phys.",
    volume = "121",
    pages = "103888",
    year = "2021"
}

@article{KamLAND:2002uet,
    author = "Eguchi, K. and others",
    collaboration = "KamLAND",
    title = "{First results from KamLAND: Evidence for reactor anti-neutrino disappearance}",
    eprint = "hep-ex/0212021",
    archivePrefix = "arXiv",
    doi = "10.1103/PhysRevLett.90.021802",
    journal = "Phys. Rev. Lett.",
    volume = "90",
    pages = "021802",
    year = "2003"
}

@article{SNO:2001kpb,
    author = "Ahmad, Q. R. and others",
    collaboration = "SNO",
    title = "{Measurement of the rate of $\nu_e+d \to p+p+e^-$ interactions produced by $^8$B solar neutrinos at the Sudbury Neutrino Observatory}",
    eprint = "nucl-ex/0106015",
    archivePrefix = "arXiv",
    reportNumber = "UPR-0240E",
    doi = "10.1103/PhysRevLett.87.071301",
    journal = "Phys. Rev. Lett.",
    volume = "87",
    pages = "071301",
    year = "2001"
}

@article{Weinberg:1967tq,
    author = "Weinberg, Steven",
    title = "{A Model of Leptons}",
    doi = "10.1103/PhysRevLett.19.1264",
    journal = "Phys. Rev. Lett.",
    volume = "19",
    pages = "1264--1266",
    year = "1967"
}

@article{Glashow:1961tr,
    author = "Glashow, S. L.",
    title = "{Partial Symmetries of Weak Interactions}",
    doi = "10.1016/0029-5582(61)90469-2",
    journal = "Nucl. Phys.",
    volume = "22",
    pages = "579--588",
    year = "1961"
}

@article{Salam:1968rm,
    author = "Salam, Abdus",
    title = "{Weak and Electromagnetic Interactions}",
    doi = "10.1142/9789812795915_0034",
    journal = "Conf. Proc. C",
    volume = "680519",
    pages = "367--377",
    year = "1968"
}

@article{Gavela:1993ts,
      author         = "Gavela, M. B. and Hernandez, P. and Orloff, J. and Pene,
                        O.",
      title          = "{Standard model CP violation and baryon asymmetry}",
      journal        = "Mod. Phys. Lett.",
      volume         = "A9",
      year           = "1994",
      pages          = "795-810",
      doi            = "10.1142/S0217732394000629",
      eprint         = "hep-ph/9312215",
      archivePrefix  = "arXiv",
      primaryClass   = "hep-ph",
      reportNumber   = "CERN-TH-7081-93, LPTHE-ORSAY-93-48, HUTP-93-A036,
                        HD-THEP-93-45",
      SLACcitation   = "%%CITATION = HEP-PH/9312215;%%"
}

@article{Gavela:1994ds,
      author         = "Gavela, M. B. and Lozano, M. and Orloff, J. and Pene, O.",
      title          = "{Standard model CP violation and baryon asymmetry. Part
                        1: Zero temperature}",
      journal        = "Nucl. Phys.",
      volume         = "B430",
      year           = "1994",
      pages          = "345-381",
      doi            = "10.1016/0550-3213(94)00409-9",
      eprint         = "hep-ph/9406288",
      archivePrefix  = "arXiv",
      primaryClass   = "hep-ph",
      reportNumber   = "CERN-TH-7262-94, LPTHE-ORSAY-94-48, HD-THEP-94-19,
                        FAMNSE-12-94, NSF-ITP-94-64",
      SLACcitation   = "%%CITATION = HEP-PH/9406288;%%"
}

@article{Gavela:1994dt,
      author         = "Gavela, M. B. and Hernandez, P. and Orloff, J. and Pene,
                        O. and Quimbay, C.",
      title          = "{Standard model CP violation and baryon asymmetry. Part
                        2: Finite temperature}",
      journal        = "Nucl. Phys.",
      volume         = "B430",
      year           = "1994",
      pages          = "382-426",
      doi            = "10.1016/0550-3213(94)00410-2",
      eprint         = "hep-ph/9406289",
      archivePrefix  = "arXiv",
      primaryClass   = "hep-ph",
      reportNumber   = "CERN-TH-7263-94, LPTHE-ORSAY-94-49, HUTP-94-A015,
                        HD-THEP-94-20, FTUAM-94-14, NSF-ITP-94-65",
      SLACcitation   = "%%CITATION = HEP-PH/9406289;%%"
}

@article{Huet:1994jb,
      author         = "Huet, Patrick and Sather, Eric",
      title          = "{Electroweak baryogenesis and standard model CP
                        violation}",
      journal        = "Phys. Rev.",
      volume         = "D51",
      year           = "1995",
      pages          = "379-394",
      doi            = "10.1103/PhysRevD.51.379",
      eprint         = "hep-ph/9404302",
      archivePrefix  = "arXiv",
      primaryClass   = "hep-ph",
      reportNumber   = "SLAC-PUB-6479",
      SLACcitation   = "%%CITATION = HEP-PH/9404302;%%"
}

@article{Project8:2017nal,
    author = "Ashtari Esfahani, Ali and others",
    collaboration = "Project 8",
    title = "{Determining the neutrino mass with cyclotron radiation emission spectroscopy\textemdash{}Project 8}",
    eprint = "1703.02037",
    archivePrefix = "arXiv",
    primaryClass = "physics.ins-det",
    doi = "10.1088/1361-6471/aa5b4f",
    journal = "J. Phys. G",
    volume = "44",
    number = "5",
    pages = "054004",
    year = "2017"
}

@article{Majorana:1937vz,
    author = "Majorana, Ettore",
    title = "{Teoria simmetrica dell\textquoteright{}elettrone e del positrone}",
    reportNumber = "RX-888",
    doi = "10.1007/BF02961314",
    journal = "Nuovo Cim.",
    volume = "14",
    pages = "171--184",
    year = "1937"
}

@article{GERDA:2020xhi,
    author = "Agostini, M. and others",
    collaboration = "GERDA",
    title = "{Final Results of GERDA on the Search for Neutrinoless Double-$\beta$ Decay}",
    eprint = "2009.06079",
    archivePrefix = "arXiv",
    primaryClass = "nucl-ex",
    doi = "10.1103/PhysRevLett.125.252502",
    journal = "Phys. Rev. Lett.",
    volume = "125",
    number = "25",
    pages = "252502",
    year = "2020"
}

@article{Elliott:1987kp,
    author = "Elliott, S. R. and Hahn, A. A. and Moe, M. K.",
    title = "{Direct Evidence for Two Neutrino Double Beta Decay in $^{82}$Se}",
    doi = "10.1103/PhysRevLett.59.2020",
    journal = "Phys. Rev. Lett.",
    volume = "59",
    pages = "2020--2023",
    year = "1987"
}

@article{Gasser:1984gg,
    author = "Gasser, J. and Leutwyler, H.",
    title = "{Chiral Perturbation Theory: Expansions in the Mass of the Strange Quark}",
    reportNumber = "CERN-TH-3798",
    doi = "10.1016/0550-3213(85)90492-4",
    journal = "Nucl. Phys. B",
    volume = "250",
    pages = "465--516",
    year = "1985"
}

@article{Wirth:2021pij,
    author = "Wirth, R. and Yao, J. M. and Hergert, H.",
    title = "{Ab~Initio Calculation of the Contact Operator Contribution in the Standard Mechanism for Neutrinoless Double Beta Decay}",
    eprint = "2105.05415",
    archivePrefix = "arXiv",
    primaryClass = "nucl-th",
    doi = "10.1103/PhysRevLett.127.242502",
    journal = "Phys. Rev. Lett.",
    volume = "127",
    number = "24",
    pages = "242502",
    year = "2021"
}

@article{Pineda:1997ie,
    author = "Pineda, Antonio and Soto, Joan",
    title = "{The Lamb shift in dimensional regularization}",
    eprint = "hep-ph/9711292",
    archivePrefix = "arXiv",
    reportNumber = "UB-ECM-PF-97-33",
    doi = "10.1016/S0370-2693(97)01537-2",
    journal = "Phys. Lett. B",
    volume = "420",
    pages = "391--396",
    year = "1998"
}

@article{Hammer:2019poc,
    author = {Hammer, H. -W. and K\"onig, S. and van Kolck, U.},
    title = "{Nuclear effective field theory: status and perspectives}",
    eprint = "1906.12122",
    archivePrefix = "arXiv",
    primaryClass = "nucl-th",
    doi = "10.1103/RevModPhys.92.025004",
    journal = "Rev. Mod. Phys.",
    volume = "92",
    number = "2",
    pages = "025004",
    year = "2020"
}

@article{Menendez:2017fdf,
    author = "Men\'endez, J.",
    title = "{Neutrinoless $\beta\beta$ decay mediated by the exchange of light and heavy neutrinos: The role of nuclear structure correlations}",
    eprint = "1804.02105",
    archivePrefix = "arXiv",
    primaryClass = "nucl-th",
    doi = "10.1088/1361-6471/aa9bd4",
    journal = "J. Phys. G",
    volume = "45",
    number = "1",
    pages = "014003",
    year = "2018"
}

@article{Belley:2020ejd,
    author = "Belley, A. and Payne, C. G. and Stroberg, S. R. and Miyagi, T. and Holt, J. D.",
    title = "{$Ab Initio$ Neutrinoless Double-Beta Decay Matrix Elements for $^{48}$Ca , $^{76}$Ge , and $^{82}$Se}",
    eprint = "2008.06588",
    archivePrefix = "arXiv",
    primaryClass = "nucl-th",
    doi = "10.1103/PhysRevLett.126.042502",
    journal = "Phys. Rev. Lett.",
    volume = "126",
    number = "4",
    pages = "042502",
    year = "2021"
}

@article{Hagen:2022tqp,
    author = "Hagen, G. and Novario, S. J. and Sun, Z. H. and Papenbrock, T. and Jansen, G. R. and Lietz, J. G. and Duguet, T. and Tichai, A.",
    title = "{Angular-momentum projection in coupled-cluster theory: Structure of Mg34}",
    eprint = "2201.07298",
    archivePrefix = "arXiv",
    primaryClass = "nucl-th",
    doi = "10.1103/PhysRevC.105.064311",
    journal = "Phys. Rev. C",
    volume = "105",
    number = "6",
    pages = "064311",
    year = "2022"
}

@article{Hergert:2020am,
	author = {Hergert, Heiko},
	doi = {10.3389/fphy.2020.00379},
	issn = {2296-424X},
	journal = {Frontiers in Physics},
	pages = {379},
	title = {A Guided Tour of ab initio Nuclear Many-Body Theory},
	url = {https://www.frontiersin.org/article/10.3389/fphy.2020.00379},
	volume = {8},
	year = {2020}
}

@article{Stroberg:2019th,
    author = {Stroberg, S. Ragnar and Hergert, Heiko and Bogner, Scott K. and Holt, Jason D.},
      booktitle = {Annual Review of Nuclear and Particle Science},
      da = {2019/10/19},
      date = {2019/10/19},
      doi = {10.1146/annurev-nucl-101917-021120},
      isbn = {0163-8998},
      journal = {Annual Review of Nuclear and Particle Science},
      journal1 = {Annu. Rev. Nucl. Part. Sci.},
      m3 = {doi: 10.1146/annurev-nucl-101917-021120},
      month = {2019/10/22},
      number = {1},
      pages = {307--362},
      publisher = {Annual Reviews},
      title = {Nonempirical Interactions for the Nuclear Shell Model: An Update},
      ty = {JOUR},
      url = {https://doi.org/10.1146/annurev-nucl-101917-021120},
      volume = {69},
      year = {2019},
      year1 = {2019}
}

@article{Yao:2020mw,
      author = {Yao, J. M. and Bally, B. and Engel, J. and Wirth, R. and Rodr\'{\i}guez, T. R. and Hergert, H.},
      doi = {10.1103/PhysRevLett.124.232501},
      issue = {23},
      journal = {Phys. Rev. Lett.},
      month = {Jun},
      numpages = {6},
      pages = {232501},
      publisher = {American Physical Society},
      title = {Ab Initio Treatment of Collective Correlations and the Neutrinoless Double Beta Decay of $^{48}\mathrm{Ca}$},
      url = {https://link.aps.org/doi/10.1103/PhysRevLett.124.232501},
      volume = {124},
      year = {2020}
}

@article{NPLQCD:2020lxg,
    author = "Illa, Marc and others",
    collaboration = "NPLQCD",
    title = "{Low-energy scattering and effective interactions of two baryons at $m_{\pi}\sim 450$ MeV from lattice quantum chromodynamics}",
    eprint = "2009.12357",
    archivePrefix = "arXiv",
    primaryClass = "hep-lat",
    reportNumber = "ICCUB-20-020, UMD-PP-020-7, MIT-CTP/5238, INT-PUB-20-038, FERMILAB-PUB-20-498-T",
    doi = "10.1103/PhysRevD.103.054508",
    journal = "Phys. Rev. D",
    volume = "103",
    number = "5",
    pages = "054508",
    year = "2021"
}

@article{Wagman:2021spu,
    author = "Wagman, Michael L.",
    collaboration = "NPLQCD",
    title = "{Fifty ways to build a deuteron: a variational calculation of two-nucleon systems}",
    eprint = "2112.13474",
    archivePrefix = "arXiv",
    primaryClass = "hep-lat",
    reportNumber = "FERMILAB-CONF-21-679-T",
    doi = "10.22323/1.396.0419",
    journal = "PoS",
    volume = "LATTICE2021",
    pages = "419",
    year = "2022"
}

@article{Nicholson:2021zwi,
    author = "Nicholson, Amy and others",
    title = "{Toward a resolution of the NN controversy}",
    eprint = "2112.04569",
    archivePrefix = "arXiv",
    primaryClass = "hep-lat",
    reportNumber = "RIKEN-iTHEMS-Report-21",
    doi = "10.22323/1.396.0098",
    journal = "PoS",
    volume = "LATTICE2021",
    pages = "098",
    year = "2022"
}

@article{Briceno:2014uqa,
    author = "Brice\~no, Ra\'ul A. and Hansen, Maxwell T. and Walker-Loud, Andr\'e",
    title = "{Multichannel 1 $\rightarrow$ 2 transition amplitudes in a finite volume}",
    eprint = "1406.5965",
    archivePrefix = "arXiv",
    primaryClass = "hep-lat",
    reportNumber = "NT@WM-14-04, JLAB-THY-14-1909",
    doi = "10.1103/PhysRevD.91.034501",
    journal = "Phys. Rev. D",
    volume = "91",
    number = "3",
    pages = "034501",
    year = "2015"
}

@article{Briceno:2015csa,
    author = "Brice\~no, Ra\'ul A. and Hansen, Maxwell T.",
    title = "{Multichannel 0 $\to$ 2 and 1 $\to$ 2 transition amplitudes for arbitrary spin particles in a finite volume}",
    eprint = "1502.04314",
    archivePrefix = "arXiv",
    primaryClass = "hep-lat",
    reportNumber = "JLAB-THY-15-2009",
    doi = "10.1103/PhysRevD.92.074509",
    journal = "Phys. Rev. D",
    volume = "92",
    number = "7",
    pages = "074509",
    year = "2015"
}

@article{Briceno:2015tza,
    author = "Brice\~no, Ra\'ul A. and Hansen, Maxwell T.",
    title = "{Relativistic, model-independent, multichannel $2\to 2$ transition amplitudes in a finite volume}",
    eprint = "1509.08507",
    archivePrefix = "arXiv",
    primaryClass = "hep-lat",
    reportNumber = "JLAB-THY-15-2140",
    doi = "10.1103/PhysRevD.94.013008",
    journal = "Phys. Rev. D",
    volume = "94",
    number = "1",
    pages = "013008",
    year = "2016"
}

@article{Davoudi:2020xdv,
    author = "Davoudi, Zohreh and Kadam, Saurabh V.",
    title = "{Two-neutrino double-$\beta$ decay in pionless effective field theory from a Euclidean finite-volume correlation function}",
    eprint = "2007.15542",
    archivePrefix = "arXiv",
    primaryClass = "hep-lat",
    reportNumber = "UMD-PP-020-2",
    doi = "10.1103/PhysRevD.102.114521",
    journal = "Phys. Rev. D",
    volume = "102",
    number = "11",
    pages = "114521",
    year = "2020"
}

@article{Cirigliano:2022oqy,
    author = "Cirigliano, Vincenzo and others",
    title = "{Neutrinoless Double-Beta Decay: A Roadmap for Matching Theory to Experiment}",
    eprint = "2203.12169",
    archivePrefix = "arXiv",
    primaryClass = "hep-ph",
    reportNumber = "LA-UR-22-22587",
    month = "3",
    year = "2022"
}

@article{Gysbers:2019uyb,
    author = "Gysbers, P. and others",
    title = "{Discrepancy between experimental and theoretical $\beta$-decay rates resolved from first principles}",
    eprint = "1903.00047",
    archivePrefix = "arXiv",
    primaryClass = "nucl-th",
    doi = "10.1038/s41567-019-0450-7",
    journal = "Nature Phys.",
    volume = "15",
    number = "5",
    pages = "428--431",
    year = "2019"
}

@article{Weiss:2021rig,
    author = "Weiss, Ronen and Soriano, Pablo and Lovato, Alessandro and Menendez, Jaview and Wiringa, R. B.",
    title = "{Neutrinoless double-{\ensuremath{\beta}} decay: Combining quantum Monte Carlo and the nuclear shell model with the generalized contact formalism}",
    eprint = "2112.08146",
    archivePrefix = "arXiv",
    primaryClass = "nucl-th",
    reportNumber = "LA-UR-21-32144",
    doi = "10.1103/PhysRevC.106.065501",
    journal = "Phys. Rev. C",
    volume = "106",
    number = "6",
    pages = "065501",
    year = "2022"
}

@article{KATRIN:2021uub,
    author = "Aker, M. and others",
    collaboration = "KATRIN",
    title = "{Direct neutrino-mass measurement with sub-electronvolt sensitivity}",
    eprint = "2105.08533",
    archivePrefix = "arXiv",
    primaryClass = "hep-ex",
    doi = "10.1038/s41567-021-01463-1",
    journal = "Nature Phys.",
    volume = "18",
    number = "2",
    pages = "160--166",
    year = "2022"
}

@article{CUORE:2021mvw,
    author = "Adams, D. Q. and others",
    collaboration = "CUORE",
    title = "{Search for Majorana neutrinos exploiting millikelvin cryogenics with CUORE}",
    eprint = "2104.06906",
    archivePrefix = "arXiv",
    primaryClass = "nucl-ex",
    doi = "10.1038/s41586-022-04497-4",
    journal = "Nature",
    volume = "604",
    number = "7904",
    pages = "53--58",
    year = "2022"
}

@article{Davoudi:2021noh,
    author = "Davoudi, Zohreh and Kadam, Saurabh V.",
    title = "{Extraction of low-energy constants of single- and double-\ensuremath{\beta} decays from lattice QCD: A sensitivity analysis}",
    eprint = "2111.11599",
    archivePrefix = "arXiv",
    primaryClass = "hep-lat",
    reportNumber = "UMD-PP-021-07, INT-PUB-21-030",
    doi = "10.1103/PhysRevD.105.094502",
    journal = "Phys. Rev. D",
    volume = "105",
    number = "9",
    pages = "094502",
    year = "2022"
}

@article{Tuo:2022hft,
    author = "Tuo, Xin-Yu and Feng, Xu and Jin, Lu-Chang",
    title = "{Lattice QCD calculation of the light sterile neutrino contribution in 0{\ensuremath{\nu}}2{\ensuremath{\beta}} decay}",
    eprint = "2206.00879",
    archivePrefix = "arXiv",
    primaryClass = "hep-lat",
    doi = "10.1103/PhysRevD.106.074510",
    journal = "Phys. Rev. D",
    volume = "106",
    number = "7",
    pages = "074510",
    year = "2022"
}

@article{Cai:2017mow,
    author = "Cai, Yi and Han, Tao and Li, Tong and Ruiz, Richard",
    title = "{Lepton Number Violation: Seesaw Models and Their Collider Tests}",
    eprint = "1711.02180",
    archivePrefix = "arXiv",
    primaryClass = "hep-ph",
    reportNumber = "PITT-PACC-1712, IPPP-17-74, COEPP-MN-17-17",
    doi = "10.3389/fphy.2018.00040",
    journal = "Front. in Phys.",
    volume = "6",
    pages = "40",
    year = "2018"
}

@article{Deppisch:2015qwa,
    author = "Deppisch, Frank F. and Bhupal Dev, P. S. and Pilaftsis, Apostolos",
    title = "{Neutrinos and Collider Physics}",
    eprint = "1502.06541",
    archivePrefix = "arXiv",
    primaryClass = "hep-ph",
    reportNumber = "MAN-HEP-2014-15",
    doi = "10.1088/1367-2630/17/7/075019",
    journal = "New J. Phys.",
    volume = "17",
    number = "7",
    pages = "075019",
    year = "2015"
}

@article{Lindner:2016lpp,
    author = "Lindner, Manfred and Queiroz, Farinaldo S. and Rodejohann, Werner",
    title = "{Dilepton bounds on left\textendash{}right symmetry at the LHC run II and neutrinoless double beta decay}",
    eprint = "1604.07419",
    archivePrefix = "arXiv",
    primaryClass = "hep-ph",
    doi = "10.1016/j.physletb.2016.08.068",
    journal = "Phys. Lett. B",
    volume = "762",
    pages = "190--195",
    year = "2016"
}

@article{Graesser:2022nkv,
    author = "Graesser, Michael L. and Li, Gang and Ramsey-Musolf, Michael J. and Shen, Tianyang and Urrutia-Quiroga, Sebasti{\'a}n",
    title = "{Uncovering a chirally suppressed mechanism of 0{\ensuremath{\nu}}{\ensuremath{\beta}}{\ensuremath{\beta}} decay with LHC searches}",
    eprint = "2202.01237",
    archivePrefix = "arXiv",
    primaryClass = "hep-ph",
    reportNumber = "ACFI-T22-02, LA-UR-21-32454",
    doi = "10.1007/JHEP10(2022)034",
    journal = "JHEP",
    volume = "10",
    pages = "034",
    year = "2022"
}

@article{Agostini:2022zub,
    author = "Agostini, Matteo and Benato, Giovanni and Detwiler, Jason A. and Men{\'e}ndez, Javier and Vissani, Francesco",
    title = "{Toward the discovery of matter creation with neutrinoless {\ensuremath{\beta}}{\ensuremath{\beta}} decay}",
    eprint = "2202.01787",
    archivePrefix = "arXiv",
    primaryClass = "hep-ex",
    doi = "10.1103/RevModPhys.95.025002",
    journal = "Rev. Mod. Phys.",
    volume = "95",
    number = "2",
    pages = "025002",
    year = "2023"
}

@article{ParticleDataGroup:2024cfk,
    author = "Navas, S. and others",
    collaboration = "Particle Data Group",
    title = "{Review of particle physics}",
    doi = "10.1103/PhysRevD.110.030001",
    journal = "Phys. Rev. D",
    volume = "110",
    number = "3",
    pages = "030001",
    year = "2024"
}

@article{KATRIN:2024cdt,
    author = "Aker, Max and others",
    collaboration = "KATRIN",
    title = "{Direct neutrino-mass measurement based on 259 days of KATRIN data}",
    eprint = "2406.13516",
    archivePrefix = "arXiv",
    primaryClass = "nucl-ex",
    doi = "10.1126/science.adq9592",
    journal = "Science",
    volume = "388",
    number = "6743",
    pages = "adq9592",
    year = "2025"
}

@article{Majorana:2022udl,
    author = "Arnquist, I. J. and others",
    collaboration = "Majorana",
    title = "{Final Result of the Majorana Demonstrator{\textquoteright}s Search for Neutrinoless Double-{\ensuremath{\beta}} Decay in Ge76}",
    eprint = "2207.07638",
    archivePrefix = "arXiv",
    primaryClass = "nucl-ex",
    doi = "10.1103/PhysRevLett.130.062501",
    journal = "Phys. Rev. Lett.",
    volume = "130",
    number = "6",
    pages = "062501",
    year = "2023"
}

@article{Augier:2022znx,
    author = "Augier, C. and others",
    title = "{Final results on the $0\nu \beta \beta $ decay half-life limit of $^{100}$Mo from the CUPID-Mo experiment}",
    eprint = "2202.08716",
    archivePrefix = "arXiv",
    primaryClass = "nucl-ex",
    doi = "10.1140/epjc/s10052-022-10942-5",
    journal = "Eur. Phys. J. C",
    volume = "82",
    number = "11",
    pages = "1033",
    year = "2022"
}

@article{EXO-200:2019rkq,
    author = "Anton, G. and others",
    collaboration = "EXO-200",
    title = "{Search for Neutrinoless Double-$\beta$ Decay with the Complete EXO-200 Dataset}",
    eprint = "1906.02723",
    archivePrefix = "arXiv",
    primaryClass = "hep-ex",
    doi = "10.1103/PhysRevLett.123.161802",
    journal = "Phys. Rev. Lett.",
    volume = "123",
    number = "16",
    pages = "161802",
    year = "2019"
}

@article{KamLAND-Zen:2024eml,
    author = "Abe, S. and others",
    collaboration = "KamLAND-Zen",
    title = "{Search for Majorana Neutrinos with the Complete KamLAND-Zen Dataset}",
    eprint = "2406.11438",
    archivePrefix = "arXiv",
    primaryClass = "hep-ex",
    doi = "10.1103/jkf6-48j8",
    journal = "Phys. Rev. Lett.",
    volume = "135",
    number = "26",
    pages = "262501",
    year = "2025"
}

@article{LEGEND:2025jwu,
    author = "Acharya, H. and others",
    collaboration = "LEGEND, (LEGEND Collaboration){\textparagraph}",
    title = "{First Results on the Search for Lepton Number Violating Neutrinoless Double-{\ensuremath{\beta}} Decay with the LEGEND-200 Experiment}",
    eprint = "2505.10440",
    archivePrefix = "arXiv",
    primaryClass = "hep-ex",
    doi = "10.1103/25tk-nctn",
    journal = "Phys. Rev. Lett.",
    volume = "136",
    number = "2",
    pages = "022701",
    year = "2026"
}

@article{Babu:1989fg,
    author = "Babu, K. S. and Ma, Ernest",
    title = "{Radiative Mechanisms for Generating Quark and Lepton Masses: Some Recent Developments}",
    reportNumber = "MdDP-PP-89-193, UCRHEP-T37",
    doi = "10.1142/S0217732389002239",
    journal = "Mod. Phys. Lett. A",
    volume = "4",
    pages = "1975",
    year = "1989"
}

@article{Esteban:2024eli,
    author = "Esteban, Ivan and Gonzalez-Garcia, M. C. and Maltoni, Michele and Martinez-Soler, Ivan and Pinheiro, Jo{\~a}o Paulo and Schwetz, Thomas",
    title = "{NuFit-6.0: updated global analysis of three-flavor neutrino oscillations}",
    eprint = "2410.05380",
    archivePrefix = "arXiv",
    primaryClass = "hep-ph",
    reportNumber = "IFT-UAM/CSIC-24-140, YITP-SB-2024-24, IPPP/24/64, IPPP/24/64, IFT-UAM/CSIC-24-140, YITP-SB-2024-24",
    doi = "10.1007/JHEP12(2024)216",
    journal = "JHEP",
    volume = "12",
    pages = "216",
    year = "2024"
}

@article{Capozzi:2025wyn,
    author = "Capozzi, Francesco and Giar{\`e}, William and Lisi, Eligio and Marrone, Antonio and Melchiorri, Alessandro and Palazzo, Antonio",
    title = "{Neutrino masses and mixing: Entering the era of subpercent precision}",
    eprint = "2503.07752",
    archivePrefix = "arXiv",
    primaryClass = "hep-ph",
    doi = "10.1103/PhysRevD.111.093006",
    journal = "Phys. Rev. D",
    volume = "111",
    number = "9",
    pages = "093006",
    year = "2025"
}

@article{delAguila:2008ir,
    author = "del Aguila, Francisco and Bar-Shalom, Shaouly and Soni, Amarjit and Wudka, Jose",
    title = "{Heavy Majorana Neutrinos in the Effective Lagrangian Description: Application to Hadron Colliders}",
    eprint = "0806.0876",
    archivePrefix = "arXiv",
    primaryClass = "hep-ph",
    reportNumber = "UG-FT-230-08, CAFPE-100-08, UCI-TR-2008-21, BNL-HET-08-14",
    doi = "10.1016/j.physletb.2008.11.031",
    journal = "Phys. Lett. B",
    volume = "670",
    pages = "399--402",
    year = "2009"
}

@article{Scholer:2023bnn,
    author = "Scholer, Oliver and de Vries, Jordy and Gr{\'a}f, Luk{\'a}{\v{s}}",
    title = "{{\ensuremath{\nu}}DoBe {\textemdash} A Python tool for neutrinoless double beta decay}",
    eprint = "2304.05415",
    archivePrefix = "arXiv",
    primaryClass = "hep-ph",
    doi = "10.1007/JHEP08(2023)043",
    journal = "JHEP",
    volume = "08",
    pages = "043",
    year = "2023"
}

@article{Fridell:2023rtr,
    author = "Fridell, K{\r{a}}re and Gr{\'a}f, Luk{\'a}{\v{s}} and Harz, Julia and Hati, Chandan",
    title = "{Probing lepton number violation: a comprehensive survey of dimension-7 SMEFT}",
    eprint = "2306.08709",
    archivePrefix = "arXiv",
    primaryClass = "hep-ph",
    reportNumber = "KEK-TH-2486, N3AS-23-014, MITP-23-027, ULB-TH/23-06",
    doi = "10.1007/JHEP05(2024)154",
    journal = "JHEP",
    volume = "05",
    pages = "154",
    year = "2024"
}

@article{Esser:2026ehc,
    author = "Esser, Fabian and Gr{\'a}f, Luk{\'a}{\v{s}} and Hati, Chandan",
    title = "{Cartography of LNV dim-9 SMEFT: implications for radiative neutrino masses and 0{\ensuremath{\nu}}{\ensuremath{\beta}}{\ensuremath{\beta}}}",
    eprint = "2602.18395",
    archivePrefix = "arXiv",
    primaryClass = "hep-ph",
    doi = "10.1007/JHEP07(2026)206",
    journal = "JHEP",
    volume = "07",
    pages = "206",
    year = "2026"
}

@article{Fridell:2024pmw,
    author = "Fridell, K{\r{a}}re and Gr{\'a}f, Luk{\'a}{\v{s}} and Harz, Julia and Hati, Chandan",
    title = "{Radiative neutrino masses from dim-7 SMEFT: a simplified multi-scale approach}",
    eprint = "2412.14268",
    archivePrefix = "arXiv",
    primaryClass = "hep-ph",
    reportNumber = "KEK-TH-2673, MITP-24-090",
    doi = "10.1007/JHEP09(2025)050",
    journal = "JHEP",
    volume = "09",
    pages = "050",
    year = "2025"
}

@article{deVries:2022nyh,
    author = "de Vries, Jordy and Li, Gang and Ramsey-Musolf, Michael J. and Vasquez, Juan Carlos",
    title = "{Light sterile neutrinos, left-right symmetry, and 0{\ensuremath{\nu}}{\ensuremath{\beta}}{\ensuremath{\beta}} decay}",
    eprint = "2209.03031",
    archivePrefix = "arXiv",
    primaryClass = "hep-ph",
    reportNumber = "ACFI-T22-08",
    doi = "10.1007/JHEP11(2022)056",
    journal = "JHEP",
    volume = "11",
    pages = "056",
    year = "2022"
}

@article{Chambers-Wall:2025zfw,
    author = "Chambers-Wall, Graham and Lieffers, Justin and King, Garrett B. and Mereghetti, Emanuele and Pastore, Saori and Piarulli, Maria and Wiringa, Robert B.",
    title = "{Three-nucleon lepton-number-violating potentials in chiral effective field theory and their matrix elements in light nuclei}",
    eprint = "2510.21564",
    archivePrefix = "arXiv",
    primaryClass = "nucl-th",
    reportNumber = "LA-UR-25-30400",
    doi = "10.1103/8ftq-p8nc",
    journal = "Phys. Rev. C",
    volume = "113",
    number = "2",
    pages = "025502",
    year = "2026"
}

@book{Scherer:2012xha,
    author = "Scherer, Stefan and Schindler, Matthias R.",
    title = "{A Primer for Chiral Perturbation Theory}",
    doi = "10.1007/978-3-642-19254-8",
    isbn = "978-3-642-19253-1",
    volume = "830",
    year = "2012"
}

@article{Boyle:2025vwt,
    author = "Boyle, Peter and Erben, Felix and Feng, Xu and Flynn, Jonathan M. and Garron, Nicolas and Izubuchi, Taku and Jin, Luchang and Mukherjee, Rajnandini and Tsang, J. Tobias and Tuo, Xin-Yu",
    title = "{Lattice calculation of short-range contributions to neutrinoless double-beta decay {\ensuremath{\pi}}-{\textrightarrow}{\ensuremath{\pi}}+ee at physical pion mass}",
    eprint = "2508.01900",
    archivePrefix = "arXiv",
    primaryClass = "hep-lat",
    reportNumber = "CERN-TH-2025-132",
    doi = "10.1103/pf3g-kmcr",
    journal = "Phys. Rev. D",
    volume = "113",
    number = "5",
    pages = "054504",
    year = "2026"
}

@article{Detmold:2022jwu,
    author = "Detmold, William and Jay, William I. and Murphy, David J. and Oare, Patrick R. and Shanahan, Phiala E.",
    title = "{Neutrinoless double beta decay from lattice QCD: The short-distance {\ensuremath{\pi}}-{\textrightarrow}{\ensuremath{\pi}}+e-e- amplitude}",
    eprint = "2208.05322",
    archivePrefix = "arXiv",
    primaryClass = "hep-lat",
    reportNumber = "MIT-CTP/5414",
    doi = "10.1103/PhysRevD.107.094501",
    journal = "Phys. Rev. D",
    volume = "107",
    number = "9",
    pages = "094501",
    year = "2023"
}

@article{Liao:2020roy,
    author = "Liao, Yi and Ma, Xiao-Dong and Wang, Hao-Lin",
    title = "{Effective field theory approach to lepton number violating decays $K^\pm\rightarrow \pi^\mp l^{\pm}_\alpha l^{\pm}_\beta$: long-distance contribution}",
    eprint = "2001.07378",
    archivePrefix = "arXiv",
    primaryClass = "hep-ph",
    doi = "10.1007/JHEP03(2020)120",
    journal = "JHEP",
    volume = "03",
    pages = "120",
    year = "2020"
}

@article{Zhao:2026klv,
    author = "Zhao, Zi-Ying and Liang, Ze-Rui and Guo, Feng-Kun and He, Li-Ping and Yao, De-Liang",
    title = "{Neutrinoless double beta decays of hyperons in covariant chiral perturbation theory}",
    eprint = "2602.08453",
    archivePrefix = "arXiv",
    primaryClass = "hep-ph",
    doi = "10.1007/JHEP09(2026)185",
    journal = "JHEP",
    volume = "09",
    pages = "185",
    year = "2026"
}

@article{He:2026ylu,
    author = "He, Li-Ping and Guo, Feng-Kun and Mei{\ss}ner, Ulf-G. and Yao, De-Liang and Zhang, Xiao-Yu and Zhang, Zhen-Hua",
    title = "{Neutrinoless double-beta decay of the $\Delta^-$ resonance}",
    eprint = "2604.12535",
    archivePrefix = "arXiv",
    primaryClass = "hep-ph",
    month = "4",
    year = "2026"
}

@article{Yang:2025tdw,
    author = "Yang, Y. L. and Zhao, P. W.",
    title = "{Next-to-Leading-Order Prediction for the Neutrinoless Double-Beta Decay}",
    eprint = "2505.24121",
    archivePrefix = "arXiv",
    primaryClass = "nucl-th",
    doi = "10.1103/fjy4-wzzq",
    journal = "Phys. Rev. Lett.",
    volume = "134",
    number = "24",
    pages = "242502",
    year = "2025"
}

@article{Yang:2023ynp,
    author = "Yang, Yilong and Zhao, Pengwei",
    title = "{Relativistic model-free prediction for neutrinoless double beta decay at leading order}",
    eprint = "2308.03356",
    archivePrefix = "arXiv",
    primaryClass = "nucl-th",
    doi = "10.1016/j.physletb.2024.138782",
    journal = "Phys. Lett. B",
    volume = "855",
    pages = "138782",
    year = "2024"
}

@article{BaryonScattering:2025ziz,
    author = "Bulava, John and others",
    collaboration = "Baryon Scattering",
    title = "{Di-nucleons do not form bound states at heavy pion mass}",
    eprint = "2505.05547",
    archivePrefix = "arXiv",
    primaryClass = "hep-lat",
    reportNumber = "LLNL-JRNL-2005660",
    doi = "10.1103/d2hg-h6d4",
    journal = "Phys. Rev. C",
    volume = "113",
    number = "2",
    pages = "024002",
    year = "2026"
}

@article{Detmold:2026vjx,
    author = "Detmold, William and Grebe, Anthony V. and Hackett, Daniel C. and Illa, Marc and Perry, Robert J. and Shanahan, Phiala E. and Wagman, Michael L.",
    collaboration = "NPLQCD",
    title = "{Excited-state uncertainties in lattice-QCD calculations of multi-hadron systems}",
    eprint = "2601.22272",
    archivePrefix = "arXiv",
    primaryClass = "hep-lat",
    reportNumber = "FERMILAB-PUB-25-0667-T, MIT-CTP/5985",
    month = "1",
    year = "2026"
}

@article{Melendez:2019izc,
    author = "Melendez, J. A. and Furnstahl, R. J. and Phillips, D. R. and Pratola, M. T. and Wesolowski, S.",
    title = "{Quantifying Correlated Truncation Errors in Effective Field Theory}",
    eprint = "1904.10581",
    archivePrefix = "arXiv",
    primaryClass = "nucl-th",
    doi = "10.1103/PhysRevC.100.044001",
    journal = "Phys. Rev. C",
    volume = "100",
    number = "4",
    pages = "044001",
    year = "2019"
}

@article{Barrett:2013nh,
    author = "Barrett, Bruce R. and Navratil, Petr and Vary, James P.",
    title = "{Ab initio no core shell model}",
    doi = "10.1016/j.ppnp.2012.10.003",
    journal = "Prog. Part. Nucl. Phys.",
    volume = "69",
    pages = "131--181",
    year = "2013"
}

@article{Shickele:2026fbg,
    author = "Shickele, T. and Jokiniemi, L. and Belley, A. and Holt, J. D.",
    title = "{Global ab~initio neutrino mass limits from neutrinoless double-beta decay}",
    eprint = "2606.09288",
    archivePrefix = "arXiv",
    primaryClass = "nucl-th",
    doi = "10.1103/rsw5-57fz",
    journal = "Phys. Rev. D",
    volume = "114",
    number = "1",
    pages = "013007",
    year = "2026"
}

@article{LEGEND:2021bnm,
    author = "Abgrall, N. and others",
    collaboration = "LEGEND",
    title = "{The Large Enriched Germanium Experiment for Neutrinoless $\beta\beta$ Decay}: {LEGEND-1000 Preconceptual Design Report}",
    eprint = "2107.11462",
    archivePrefix = "arXiv",
    primaryClass = "physics.ins-det",
    month = "7",
    year = "2021"
}

@article{Trotta:2024cfl,
    author = "Trotta, Davide",
    collaboration = "CUPID",
    title = "{The CUPID neutrinoless double-beta decay experiment}",
    doi = "10.1016/j.nima.2024.169657",
    journal = "Nucl. Instrum. Meth. A",
    volume = "1066",
    pages = "169657",
    year = "2024"
}

@article{AMoRE:2024tjb,
    author = "Agrawal, A. and others",
    collaboration = "AMoRE",
    title = "{Projected background and sensitivity of AMoRE-II}",
    eprint = "2406.09698",
    archivePrefix = "arXiv",
    primaryClass = "physics.ins-det",
    doi = "10.1140/epjc/s10052-024-13516-9",
    journal = "Eur. Phys. J. C",
    volume = "85",
    number = "1",
    pages = "9",
    year = "2025"
}

@article{SNO:2021xpa,
    author = "Albanese, V. and others",
    collaboration = "SNO+",
    title = "{The SNO+ experiment}",
    eprint = "2104.11687",
    archivePrefix = "arXiv",
    primaryClass = "physics.ins-det",
    doi = "10.1088/1748-0221/16/08/P08059",
    journal = "JINST",
    volume = "16",
    number = "08",
    pages = "P08059",
    year = "2021"
}

@article{nEXO:2021ujk,
    author = "Adhikari, G. and others",
    collaboration = "nEXO",
    title = "{nEXO: neutrinoless double beta decay search beyond 10$^{28}$ year half-life sensitivity}",
    eprint = "2106.16243",
    archivePrefix = "arXiv",
    primaryClass = "nucl-ex",
    doi = "10.1088/1361-6471/ac3631",
    journal = "J. Phys. G",
    volume = "49",
    number = "1",
    pages = "015104",
    year = "2022"
}

@article{NEXT:2020amj,
    author = "Adams, C. and others",
    collaboration = "NEXT",
    title = "{Sensitivity of a tonne-scale NEXT detector for neutrinoless double beta decay searches}",
    eprint = "2005.06467",
    archivePrefix = "arXiv",
    primaryClass = "physics.ins-det",
    doi = "10.1007/JHEP08(2021)164",
    journal = "JHEP",
    volume = "2021",
    number = "08",
    pages = "164",
    year = "2021"
}

@article{PANDA-X:2024dlo,
    author = "Abdukerim, Abdusalam and others",
    collaboration = "PANDA-X, PandaX",
    title = "{PandaX-xT{\textemdash}A deep underground multi-ten-tonne liquid xenon observatory}",
    eprint = "2402.03596",
    archivePrefix = "arXiv",
    primaryClass = "hep-ex",
    doi = "10.1007/s11433-024-2539-y",
    journal = "Sci. China Phys. Mech. Astron.",
    volume = "68",
    number = "2",
    pages = "221011",
    year = "2025"
}

@article{DARWIN:2020jme,
    author = "Agostini, F. and others",
    collaboration = "DARWIN",
    title = "{Sensitivity of the DARWIN observatory to the neutrinoless double beta decay of $^{136}$Xe}",
    eprint = "2003.13407",
    archivePrefix = "arXiv",
    primaryClass = "physics.ins-det",
    doi = "10.1140/epjc/s10052-020-8196-z",
    journal = "Eur. Phys. J. C",
    volume = "80",
    number = "9",
    pages = "808",
    year = "2020",
    note = "[Erratum: Eur.Phys.J.C 83, 996 (2023)]"
}

@article{XLZD:2024pdv,
    author = "Aalbers, J. and others",
    collaboration = "XLZD",
    title = "{Neutrinoless double beta decay sensitivity of the XLZD rare event observatory}",
    eprint = "2410.19016",
    archivePrefix = "arXiv",
    primaryClass = "physics.ins-det",
    doi = "10.1088/1361-6471/adb900",
    journal = "J. Phys. G",
    volume = "52",
    number = "4",
    pages = "045102",
    year = "2025"
}

@article{Kauppinen:2025odt,
    author = "Kauppinen, Elina and Kotila, Jenni",
    title = "{Leading-order short-range nuclear matrix elements in double-{\ensuremath{\beta}} decay using the microscopic interacting boson model}",
    doi = "10.1103/6y3v-5fww",
    journal = "Phys. Rev. C",
    volume = "112",
    number = "3",
    pages = "034329",
    year = "2025"
}

@article{Jokiniemi:2021qqv,
    author = "Jokiniemi, Lotta and Soriano, Pablo and Men{\'e}ndez, Javier",
    title = "{Impact of the leading-order short-range nuclear matrix element on the neutrinoless double-beta decay of medium-mass and heavy nuclei}",
    eprint = "2107.13354",
    archivePrefix = "arXiv",
    primaryClass = "nucl-th",
    doi = "10.1016/j.physletb.2021.136720",
    journal = "Phys. Lett. B",
    volume = "823",
    pages = "136720",
    year = "2021"
}

@article{Jokiniemi:2023ll,
	author = {Jokiniemi, Lotta and Romeo, Beatriz and Soriano, Pablo and Men\'endez, Javier},
	doi = {10.1103/PhysRevC.107.044305},
	issue = {4},
	journal = {Phys. Rev. C},
	month = {Apr},
	numpages = {11},
	pages = {044305},
	publisher = {American Physical Society},
	title = {Neutrinoless $\ensuremath{\beta}\ensuremath{\beta}$-decay nuclear matrix elements from two-neutrino $\ensuremath{\beta}\ensuremath{\beta}$-decay data},
	url = {https://link.aps.org/doi/10.1103/PhysRevC.107.044305},
	volume = {107},
	year = {2023}
}

@article{Ding:2023dnl,
    author = "Ding, C. R. and Zhang, X. and Yao, J. M. and Ring, P. and Meng, J.",
    title = "{Impact of isovector pairing fluctuations on neutrinoless double-{\ensuremath{\beta}} decay in multireference covariant density functional theory}",
    eprint = "2305.00742",
    archivePrefix = "arXiv",
    primaryClass = "nucl-th",
    doi = "10.1103/PhysRevC.108.054304",
    journal = "Phys. Rev. C",
    volume = "108",
    number = "5",
    pages = "054304",
    year = "2023"
}

@article{Belley:2023lec,
    author = "Belley, A. and others",
    title = "{Ab~initio Uncertainty Quantification of Neutrinoless Double-Beta Decay in Ge76}",
    eprint = "2308.15634",
    archivePrefix = "arXiv",
    primaryClass = "nucl-th",
    doi = "10.1103/PhysRevLett.132.182502",
    journal = "Phys. Rev. Lett.",
    volume = "132",
    number = "18",
    pages = "182502",
    year = "2024"
}

@article{Belley:2023btr,
    author = "Belley, A. and Miyagi, T. and Stroberg, S. R. and Holt, J. D.",
    title = "{Ab initio calculations of neutrinoless $\beta \beta$ decay refine neutrino mass limits}",
    eprint = "2307.15156",
    archivePrefix = "arXiv",
    primaryClass = "nucl-th",
    month = "7",
    year = "2023"
}

@article{Hyper-Kamiokande:2025fci,
    author = "Abe, K. and others",
    collaboration = "Hyper-Kamiokande",
    title = "{Sensitivity of the Hyper-Kamiokande experiment to neutrino oscillation parameters using accelerator neutrinos}",
    eprint = "2505.15019",
    archivePrefix = "arXiv",
    primaryClass = "hep-ex",
    doi = "10.1140/epjc/s10052-025-14938-9",
    journal = "Eur. Phys. J. C",
    volume = "86",
    number = "2",
    pages = "170",
    year = "2026"
}

@article{JUNO:2024jaw,
    author = "Abusleme, Angel and others",
    collaboration = "JUNO",
    title = "{Potential to identify neutrino mass ordering with reactor antineutrinos at JUNO}",
    eprint = "2405.18008",
    archivePrefix = "arXiv",
    primaryClass = "hep-ex",
    doi = "10.1088/1674-1137/ad7f3e",
    journal = "Chin. Phys. C",
    volume = "49",
    number = "3",
    pages = "033104",
    year = "2025"
}

@article{DUNE:2020jqi,
    author = "Abi, B. and others",
    collaboration = "DUNE",
    title = "{Long-baseline neutrino oscillation physics potential of the DUNE experiment}",
    eprint = "2006.16043",
    archivePrefix = "arXiv",
    primaryClass = "hep-ex",
    reportNumber = "FERMILAB-PUB-20-251-E-LBNF-ND-PIP2-SCD, PUB-20-251-E-LBNF-ND-PIP2-SCD",
    doi = "10.1140/epjc/s10052-020-08456-z",
    journal = "Eur. Phys. J. C",
    volume = "80",
    number = "10",
    pages = "978",
    year = "2020"
}

@article{DESI:2016fyo,
    author = "Aghamousa, Amir and others",
    collaboration = "DESI",
    title = "{The DESI Experiment Part I: Science,Targeting, and Survey Design}",
    eprint = "1611.00036",
    archivePrefix = "arXiv",
    primaryClass = "astro-ph.IM",
    reportNumber = "FERMILAB-PUB-16-517-AE",
    month = "10",
    year = "2016"
}

@article{SimonsObservatory:2018koc,
    author = "Ade, Peter and others",
    collaboration = "Simons Observatory",
    title = "{The Simons Observatory: Science goals and forecasts}",
    eprint = "1808.07445",
    archivePrefix = "arXiv",
    primaryClass = "astro-ph.CO",
    doi = "10.1088/1475-7516/2019/02/056",
    journal = "JCAP",
    volume = "02",
    pages = "056",
    year = "2019"
}

@article{Euclid:2024imf,
    author = "Archidiacono, M. and others",
    collaboration = "Euclid",
    title = "{Euclid preparation - LIV. Sensitivity to neutrino parameters}",
    eprint = "2405.06047",
    archivePrefix = "arXiv",
    primaryClass = "astro-ph.CO",
    reportNumber = "TTK-24-17",
    doi = "10.1051/0004-6361/202450859",
    journal = "Astron. Astrophys.",
    volume = "693",
    pages = "A58",
    year = "2025"
}

@article{Bertolez-Martinez:2024wez,
    author = "Bert{\'o}lez-Mart{\'\i}nez, Toni and Esteban, Ivan and Hajjar, Rasmi and Mena, Olga and Salvado, Jordi",
    title = "{Origin of cosmological neutrino mass bounds: background versus perturbations}",
    eprint = "2411.14524",
    archivePrefix = "arXiv",
    primaryClass = "astro-ph.CO",
    doi = "10.1088/1475-7516/2025/06/058",
    journal = "JCAP",
    volume = "06",
    pages = "058",
    year = "2025"
}

@article{Sirunyan:2018wl,
	author = {Sirunyan, A. M. and others},
    collaboration = "CMS",
	date = {2018/08/21},
	doi = {10.1007/JHEP08(2018)130},
	id = {Sirunyan2018},
	isbn = {1029-8479},
	journal = {Journal of High Energy Physics},
	number = {8},
	pages = {130},
	title = {Search for narrow and broad dijet resonances in proton-proton collisions at {\$}{\$} {$\backslash$}sqrt{\{}s{\}}=13 {\$}{\$}TeV and constraints on dark matter mediators and other new particles},
	url = {https://doi.org/10.1007/JHEP08(2018)130},
	volume = {2018},
	year = {2018}}

@article{ATLAS:2017eqx,
    author = "Aaboud, Morad and others",
    collaboration = "ATLAS",
    title = "{Search for new phenomena in dijet events using 37 fb$^{-1}$ of $pp$ collision data collected at $\sqrt{s}=$13 TeV with the ATLAS detector}",
    eprint = "1703.09127",
    archivePrefix = "arXiv",
    primaryClass = "hep-ex",
    reportNumber = "CERN-EP-2017-042",
    doi = "10.1103/PhysRevD.96.052004",
    journal = "Phys. Rev. D",
    volume = "96",
    number = "5",
    pages = "052004",
    year = "2017"
}

@article{ATLAS:2015gtp,
    author = "Aad, Georges and others",
    collaboration = "ATLAS",
    title = "{Search for heavy Majorana neutrinos with the ATLAS detector in pp collisions at $ \sqrt{s}=8 $ TeV}",
    eprint = "1506.06020",
    archivePrefix = "arXiv",
    primaryClass = "hep-ex",
    reportNumber = "CERN-PH-EP-2015-070",
    doi = "10.1007/JHEP07(2015)162",
    journal = "JHEP",
    volume = "07",
    pages = "162",
    year = "2015"
}

@article{CMS:2017pet,
    collaboration = "CMS",
    title = "{A search for doubly-charged Higgs boson production in three and four lepton final states at $\sqrt{s}=13~\mathrm{TeV}$}",
    reportNumber = "CMS-PAS-HIG-16-036",
    year = "2017"
}

@article{ATLAS:2017xqs,
    author = "Aaboud, Morad and others",
    collaboration = "ATLAS",
    title = "{Search for doubly charged Higgs boson production in multi-lepton final states with the ATLAS detector using proton{\textendash}proton collisions at $\sqrt{s}=13\,\text {TeV}$}",
    eprint = "1710.09748",
    archivePrefix = "arXiv",
    primaryClass = "hep-ex",
    reportNumber = "CERN-EP-2017-198",
    doi = "10.1140/epjc/s10052-018-5661-z",
    journal = "Eur. Phys. J. C",
    volume = "78",
    number = "3",
    pages = "199",
    year = "2018"
}

@article{DESI:2025zgx,
    author = "Abdul Karim, M. and others",
    collaboration = "DESI",
    title = "{DESI DR2 results. II. Measurements of baryon acoustic oscillations and cosmological constraints}",
    eprint = "2503.14738",
    archivePrefix = "arXiv",
    primaryClass = "astro-ph.CO",
    reportNumber = "FERMILAB-PUB-25-0169-PPD",
    doi = "10.1103/tr6y-kpc6",
    journal = "Phys. Rev. D",
    volume = "112",
    number = "8",
    pages = "083515",
    year = "2025"
}

@article{Adams:2022jwx,
    author = "Adams, C. and others",
    title = "{Neutrinoless Double Beta Decay}",
    eprint = "2212.11099",
    archivePrefix = "arXiv",
    primaryClass = "nucl-ex",
    reportNumber = "FERMILAB-CONF-22-962-ND",
    month = "12",
    year = "2022"
}

@article{Goldhaber:1958nb,
    author = "Goldhaber, M. and Grodzins, L. and Sunyar, A. W.",
    title = "{Helicity of Neutrinos}",
    doi = "10.1103/PhysRev.109.1015",
    journal = "Phys. Rev.",
    volume = "109",
    pages = "1015--1017",
    year = "1958"
}

@article{Yang:2021vxa,
    author = {Yang, C. -J. and Ekstr{\"o}m, A. and Forss{\'e}n, C. and Hagen, G. and Rupak, G. and van Kolck, U.},
    title = "{The importance of few-nucleon forces in chiral effective field theory}",
    eprint = "2109.13303",
    archivePrefix = "arXiv",
    primaryClass = "nucl-th",
    doi = "10.1140/epja/s10050-023-01149-7",
    journal = "Eur. Phys. J. A",
    volume = "59",
    number = "10",
    pages = "233",
    year = "2023"
}

@article{Detwiler:2026oup,
    author = "Detwiler, Jason and Han, Ke and Li, Tao",
    title = "{Statistical sensitivity of neutrinoless double-beta decay exchange mechanism discrimination by tracking experiments}",
    eprint = "2605.21315",
    archivePrefix = "arXiv",
    primaryClass = "hep-ph",
    month = "5",
    year = "2026"
}

@article{Li:2024djp,
    author = "Li, Gang and Ramsey-Musolf, Michael J. and Urrutia Quiroga, Sebasti{\'a}n and Vasquez, Juan Carlos",
    title = "{Dissecting lepton number violating interactions in the left-right symmetric model: 0{\ensuremath{\nu}}{\ensuremath{\beta}}{\ensuremath{\beta}} decay, M{\o}ller scattering, and collider searches}",
    eprint = "2408.06306",
    archivePrefix = "arXiv",
    primaryClass = "hep-ph",
    reportNumber = "ACFI-T24-06, INT-PUB-24-045, INT-PUB-24-040",
    doi = "10.1016/j.physletb.2025.140137",
    journal = "Phys. Lett. B",
    volume = "872",
    pages = "140137",
    year = "2026"
}

@article{deVries:2024mla,
    author = {de Vries, Jordy and Dreiner, Herbi K. and Groot, Jelle and G{\"u}nther, Julian Y. and Wang, Zeren Simon},
    title = "{Probing light sterile neutrinos in left-right symmetric models with displaced vertices and neutrinoless double beta decay}",
    eprint = "2406.15091",
    archivePrefix = "arXiv",
    primaryClass = "hep-ph",
    doi = "10.1007/JHEP04(2025)007",
    journal = "JHEP",
    volume = "04",
    pages = "007",
    year = "2025"
}

@article{Braat:2026wgm,
    author = {Braat, Pieter and de Vries, Jordy and Groot, Jelle and G{\"u}nther, Julian Y. and Klari{\'c}, Juraj},
    title = "{Big Bang nucleosynthesis and the neutrino-extended Standard Model Effective Field Theory}",
    eprint = "2602.12745",
    archivePrefix = "arXiv",
    primaryClass = "hep-ph",
    doi = "10.1007/JHEP10(2026)103",
    journal = "JHEP",
    volume = "10",
    pages = "103",
    year = "2026"
}

@article{UrrutiaQuiroga:2026yee,
    author = "Urrutia Quiroga, Sebasti{\'a}n and Cirigliano, Vincenzo and Dekens, Wouter and Fuyuto, Kaori and Mereghetti, Emanuele",
    title = "{Flavorful lepton number violation at the EIC}",
    eprint = "2602.22355",
    archivePrefix = "arXiv",
    primaryClass = "hep-ph",
    reportNumber = "INT-PUB-26-006, KEK-TH-2808",
    doi = "10.1007/JHEP10(2026)066",
    journal = "JHEP",
    volume = "10",
    pages = "066",
    year = "2026"
}

@article{Batell:2022ogj,
    author = "Batell, Brian and Ghosh, Tathagata and Han, Tao and Xie, Keping",
    title = "{Heavy neutral leptons at the Electron-Ion Collider}",
    eprint = "2210.09287",
    archivePrefix = "arXiv",
    primaryClass = "hep-ph",
    reportNumber = "HRI-RECAPP-2022-006, PITT-PACC-2107",
    doi = "10.1007/JHEP03(2023)020",
    journal = "JHEP",
    volume = "03",
    pages = "020",
    year = "2023"
}

@article{Ruiz:2017nip,
    author = "Ruiz, Richard",
    title = "{Lepton Number Violation at Colliders from Kinematically Inaccessible Gauge Bosons}",
    eprint = "1703.04669",
    archivePrefix = "arXiv",
    primaryClass = "hep-ph",
    reportNumber = "IPPP-17-21",
    doi = "10.1140/epjc/s10052-017-4950-2",
    journal = "Eur. Phys. J. C",
    volume = "77",
    number = "6",
    pages = "375",
    year = "2017"
}

@article{Brase:2022,
  title = {Neutrinoless double-$\ensuremath{\beta}$ decay from an effective field theory for heavy nuclei},
  author = {Brase, C. and Men{\'e}ndez, J. and Coello P{\'e}rez, E. A. and Schwenk, A.},
  journal = {Phys. Rev. C},
  volume = {106},
  issue = {3},
  pages = {034309},
  numpages = {13},
  year = {2022},
  month = {Sep},
  publisher = {American Physical Society},
  doi = {10.1103/PhysRevC.106.034309},
  url = {https://link.aps.org/doi/10.1103/PhysRevC.106.034309}
}

@article{Kohn:1965wu,
	author = {Kohn, W. and Sham, L. J.},
	doi = {10.1103/PhysRev.140.A1133},
	issue = {4A},
	journal = {Phys. Rev.},
	month = {Nov},
	numpages = {0},
	pages = {A1133--A1138},
	publisher = {American Physical Society},
	title = {Self-Consistent Equations Including Exchange and Correlation Effects},
	url = {http://link.aps.org/doi/10.1103/PhysRev.140.A1133},
	volume = {140},
	year = {1965}
}

@article{Bogner:2010pq,
	archiveprefix = {arXiv},
	author = {Bogner, S. K. and Furnstahl, R. J. and Schwenk, A.},
	doi = {10.1016/j.ppnp.2010.03.001},
	eprint = {0912.3688},
	journal = {Prog. Part. Nucl. Phys.},
	pages = {94-147},
	primaryclass = {nucl-th},
	slaccitation = {%%CITATION = 0912.3688;%%},
	title = {From low-momentum interactions to nuclear structure},
	volume = {65},
	year = {2010}
}

@article{Hjorth-Jensen:1995ys,
	author = {M. Hjorth-Jensen and T. T. S. Kuo and E. Osnes},
	doi = {http://dx.doi.org/10.1016/0370-1573(95)00012-6},
	issn = {0370-1573},
	journal = {Phys. Rept.},
	number = {3--4},
	pages = {125 - 270},
	title = {Realistic effective interactions for nuclear systems},
	url = {http://www.sciencedirect.com/science/article/pii/0370157395000126},
	volume = {261},
	year = {1995}
}

@article{Sun:2018ul,
	author = {Sun, Z. H. and Morris, T. D. and Hagen, G. and Jansen, G. R. and Papenbrock, T.},
	doi = {10.1103/PhysRevC.98.054320},
	issue = {5},
	journal = {Phys. Rev. C},
	month = {Nov},
	numpages = {12},
	pages = {054320},
	publisher = {American Physical Society},
	title = {Shell-model coupled-cluster method for open-shell nuclei},
	url = {https://link.aps.org/doi/10.1103/PhysRevC.98.054320},
	volume = {98},
	year = {2018}
}

@article{He:2024vl,
	author = {He, B. C. and Stroberg, S. R.},
	doi = {10.1103/PhysRevC.110.044317},
	issue = {4},
	journal = {Phys. Rev. C},
	month = {Oct},
	numpages = {16},
	pages = {044317},
	publisher = {American Physical Society},
	title = {Factorized approximation to the in-medium similarity renormalization group IMSRG(3)},
	url = {https://link.aps.org/doi/10.1103/PhysRevC.110.044317},
	volume = {110},
	year = {2024}
}

@inbook{Friman:2012pm,
	address = {Berlin, Heidelberg},
	author = {Friman, Bengt and Hebeler, Kai and Schwenk, Achim},
	booktitle = {Renormalization Group and Effective Field Theory Approaches to Many-Body Systems},
	date = {2012//},
	doi = {10.1007/978-3-642-27320-9{\_}5},
	id = {Friman2012},
	isbn = {978-3-642-27320-9},
    chapter = {5},
	pages = {245--285},
	publisher = {Springer Berlin Heidelberg},
	title = {Renormalization Group and Fermi Liquid Theory for Many-Nucleon Systems},
	url = {https://doi.org/10.1007/978-3-642-27320-9{\_}5},
	year = {2012}
}

@inbook{Furnstahl:2012fu,
	address = {Berlin, Heidelberg},
	author = {Furnstahl, R. J.},
	booktitle = {Renormalization Group and Effective Field Theory Approaches to Many-Body Systems},
	da = {2012//},
	doi = {10.1007/978-3-642-27320-9{\_}3},
	id = {Furnstahl2012},
	isbn = {978-3-642-27320-9},
    chapter = {3},
	pages = {133--191},
	publisher = {Springer Berlin Heidelberg},
	title = {EFT for DFT},
	ty = {CHAP},
	url = {https://doi.org/10.1007/978-3-642-27320-9{\_}3},
	year = {2012}
}

@article{Suzuki:1980dq,
	author = {Suzuki, Kenji and Lee, Shyh Yuan},
	doi = {10.1143/PTP.64.2091},
	eprint = {http://ptp.oxfordjournals.org/content/64/6/2091.full.pdf+html},
	journal = {Prog. Theor. Phys.},
	number = {6},
	pages = {2091-2106},
	title = {Convergent Theory for Effective Interaction in Nuclei},
	url = {http://ptp.oxfordjournals.org/content/64/6/2091.abstract},
	volume = {64},
	year = {1980}
}

@article{Okubo:1954sy,
	author = {{\^O}kubo, Susumu},
	doi = {10.1143/PTP.12.603},
	isbn = {0033-068X},
	journal = {Prog. Theor. Phys.},
	month = {10/22/2026},
	number = {5},
	pages = {603--622},
	title = {Diagonalization of Hamiltonian and Tamm-Dancoff Equation},
	url = {https://doi.org/10.1143/PTP.12.603},
	volume = {12},
	year = {1954}
}

@article{Todd:2026gy,
	author = {Todd, A. and Shickele, T. and Belley, A. and Jokiniemi, L. and Holt, J. D.},
	doi = {10.1103/d2n7-n2c7},
	issue = {9},
	journal = {Phys. Rev. Lett.},
	month = {Aug},
	numpages = {8},
	pages = {092501},
	publisher = {American Physical Society},
	title = {Ab Initio Short-Range Nuclear Matrix Elements for Neutrinoless Double-Beta Decay},
	url = {https://link.aps.org/doi/10.1103/d2n7-n2c7},
	volume = {137},
	year = {2026}
}

@article{Cirigliano:2024pr,
	author = {Cirigliano, Vincenzo and Dekens, Wouter and de Vries, Jordy and Gandolfi, Stefano and Hoferichter, Martin and Mereghetti, Emanuele},
	doi = {10.1103/PhysRevC.110.055502},
	issue = {5},
	journal = {Phys. Rev. C},
	month = {Nov},
	numpages = {38},
	pages = {055502},
	publisher = {American Physical Society},
	title = {Ab initio electroweak corrections to superallowed $\ensuremath{\beta}$ decays and their impact on ${V}_{ud}$},
	url = {https://link.aps.org/doi/10.1103/PhysRevC.110.055502},
	volume = {110},
	year = {2024}
}

@article{King:2026fm,
	author = {King, Garrett B. and Carlson, Joseph and Flores, Abraham R. and Gandolfi, Stefano and Mereghetti, Emanuele and Pastore, Saori and Piarulli, Maria and Wiringa, R. B.},
	doi = {10.1103/l863-z5rj},
	issue = {1},
	journal = {Phys. Rev. C},
	month = {Jul},
	numpages = {17},
	pages = {015501},
	publisher = {American Physical Society},
	title = {Quantum Monte Carlo calculation of ${\ensuremath{\delta}}_{\text{NS}}$ in $^{10}\mathrm{C}$ using an effective field theory approach},
	url = {https://link.aps.org/doi/10.1103/l863-z5rj},
	volume = {114},
	year = {2026}
}

@article{Gennari:2025vf,
	author = {Gennari, Michael and Drissi, Mehdi and Gorchtein, Mikhail and Navr\'atil, Petr and Seng, Chien-Yeah},
	doi = {10.1103/PhysRevLett.134.012501},
	issue = {1},
	journal = {Phys. Rev. Lett.},
	month = {Jan},
	numpages = {6},
	pages = {012501},
	publisher = {American Physical Society},
	title = {Ab Initio Strategy for Taming the Nuclear-Structure Dependence of ${V}_{ud}$ Extractions: The $^{10}\mathrm{C}\ensuremath{\rightarrow}^{10}\mathrm{B}$ Superallowed Transition},
	url = {https://link.aps.org/doi/10.1103/PhysRevLett.134.012501},
	volume = {134},
	year = {2025}
}

@article{Seng:2024zy,
	author = {Seng, Chien-Yeah and Gorchtein, Mikhail},
	doi = {10.1103/PhysRevC.109.044302},
	issue = {4},
	journal = {Phys. Rev. C},
	month = {Apr},
	numpages = {9},
	pages = {044302},
	publisher = {American Physical Society},
	title = {Toward ab-initio nuclear theory calculations of ${\ensuremath{\delta}}_{C}$},
	url = {https://link.aps.org/doi/10.1103/PhysRevC.109.044302},
	volume = {109},
	year = {2024}
}

@misc{BaccaENP,
   author = {Bacca, Sonia and Marino, Franceso and Porro, Andrea},
   year = {2026},
   howpublished = {This volume.}
}

@misc{CoelloENP,
   author = {Coello Perez, Eduardo Antonio},
   year = {2026},
   howpublished = {This volume.}
}

@misc{FossezENP,
   author = {Fossez, K\'evin and Hergert, Heiko},
   year = {2026},
   howpublished = {This volume.}
}

@misc{HeinzENP,
   author = {Heinz, Matthias},
   year = {2026},
   howpublished = {This volume.}
}

@misc{HergertENP,
   author = {Hergert, Heiko},
   year = {2026},
   howpublished = {This volume.}
}

@misc{KingENP,
   author = {King, Garrett B.},
   year = {2026},
   howpublished = {This volume.}
}

@misc{McCoyENP,
   author = {McCoy, Anna},
   year = {2026},
   howpublished = {This volume.}
}

\end{document}